%% file: main.tex
\documentclass[a4paper,11pt]{article}
\usepackage[export]{adjustbox} 
\usepackage{graphicx}
\usepackage[dvipsnames]{xcolor}
\usepackage[most]{tcolorbox}
\usepackage[compatibility=false]{caption}
\usepackage{jheppub}
\usepackage[T1]{fontenc}
\usepackage{lmodern,amsthm,mathtools,booktabs,tabularx,microtype,tikz}
\usepackage{subcaption}
\usepackage{placeins}
\usepackage{tikz-3dplot}
\usepackage{soul}
\usetikzlibrary{positioning,calc}
\usepackage{graphbox}
\allowdisplaybreaks[2]
\theoremstyle{remark}

\newcommand{\hO}{O}

\newcommand{\tT}{\widetilde T}
\newcommand{\hT}{\widehat T}
\newcommand{\hG}{\widehat G}

\newcommand{\tG}{\widetilde G}
\newcommand{\tH}{\widetilde H}
\newcommand{\bb}{\textit{b}}
\newcommand{\uu}{\textit{u}}
\newcommand{\Adj}{\operatorname{Adj}}
\newcommand{\diag}{\operatorname{diag}}

\newcommand{\dd}{\mathrm d}
\newcommand{\la}{\langle}
\newcommand{\ra}{\rangle}

\graphicspath{{figures/}}
\definecolor{oldblue}{RGB}{32,89,140}
\definecolor{auxred}{RGB}{150,63,45}
\definecolor{tubeblue}{RGB}{0,114,178}
\definecolor{tubeteal}{RGB}{0,140,105}
\definecolor{tubepurple}{RGB}{145,90,155}
\tikzset{site/.style={circle,draw,fill=white,minimum size=6mm,inner sep=1pt,font=\small},
 xy/.style={site,draw=oldblue,text=oldblue},
 aux/.style={rectangle,draw=auxred,text=auxred,fill=white,minimum size=5mm,inner sep=1pt,font=\scriptsize},
 tube/.style={rounded corners=5pt,line width=.8pt,draw=tubeblue},
 fulltube/.style={rounded corners=7pt,dashed,draw=black!65,line width=.8pt},
 tubebox/.style={draw=tubeblue,rounded corners=3pt,fill=tubeblue!5,
   minimum width=27mm,minimum height=7mm,font=\small,inner sep=3pt}}
\input{figures/section4_figures}
\input{figures/loop_diagram_styles}
\input{figures/lp-examples}
\input{figures/talk-diagrams}
\input{figures/section2_bubble_tubes}

\title{Laurent Phenomenon Algebras for Cosmology}
\author[]{Mattia Capuano,}\emailAdd{m.capuano@herts.ac.uk}
\author[]{Livia Ferro,}\emailAdd{l.ferro@herts.ac.uk}
\author[]{Tomasz \L ukowski,}\emailAdd{t.lukowski@herts.ac.uk}
\author[]{Alessandro Palazio}\emailAdd{a.palazio@herts.ac.uk}
\author[]{and Yao-Qi Zhang}\emailAdd{y.zhang59@herts.ac.uk}

\affiliation[]{Department of Physics, Astronomy and Mathematics, \\ University of Hertfordshire, \\  Hatfield, Hertfordshire, AL10 9AB, United Kingdom}

\abstract{We study symbol alphabets of cosmological wavefunction coefficients of conformally coupled scalars in power-law Friedmann--Robertson--Walker cosmologies and establish their relation to graph Laurent phenomenon (LP) algebras, a generalisation of cluster algebras. For wavefunctions associated with general graphs, the symbol letters are energy variables associated with tubes on the extended graph, and their compatibility structure constrains the allowed words in the symbol. We show that maximal compatible collections of tubes can be mapped to clusters of a graph LP algebra constructed on the double extended graph. Moreover, the clusters lie on the vertices of the graph associahedron of the line graph of the extended graph. We then construct a kinematic specialisation that maps LP cluster variables to physical symbol letters and LP exchange relations to quadratic identities among them. This provides an algebraic interpretation of total compatibility for general cosmological wavefunctions. The construction yields a rank-$(2n+2L-3)$ LP algebra for any $n$-site $L$-loop graph, recovering the $A_{2n-3}$ cluster algebra structure for an $n$-site chain and the $B_{2n-1}$ cluster algebra structure for an $n$-gon diagram. 
}

\begin{document}
\maketitle

\section{Introduction}

The study of scattering amplitudes has shown how analytic constraints can guide the reconstruction of functions that are difficult to obtain by direct integration. Often a deeper understanding of such constraints has come from mathematical frameworks that have found realisation in physics after years or decades of their development. Cluster algebras are one of the main examples of this phenomenon. In planar $\mathcal N=4$ supersymmetric Yang--Mills (SYM) theory, cluster algebras~\cite{FZ,Fomin_2003} determine the symbol alphabets of known six- and seven-particle amplitudes~\cite{Goncharov:2010jf,Dixon:2011pw,Golden:2013xva,Dixon:2016nkn,Caron-Huot:2020bkp,Dixon:2023kop,He:2025tyv,Dixon:2026sjg}, and the principle of cluster adjacency requires consecutive symbol entries to belong to a common cluster~\cite{Drummond:2017ssj,Drummond:2018dfd}.

Applying methods for scattering amplitudes to cosmology has led to new ways of computing wavefunction coefficients~\cite{Benincasa:2020aoj,Arkani-Hamed:2023kig,Arkani-Hamed:2023bsv,De:2023xue,He:2024olr,De:2024zic,Capuano:2025ehm,Baumann:2025qjx,McLeod:2026jpz,Baumann:2026atn,Chowdhury:2026dwm,McLeod:2026kpo,Larkin:2026ayy} (see~\cite{Albayrak:2026auu} for a review). Cluster algebra methods have also been applied to cosmology, specifically to conformally coupled scalars in power-law Friedmann--Robertson--Walker (FRW) backgrounds, including conformally coupled $\phi^3$ interactions in four-dimensional de Sitter ($\mathrm{dS}_4$). For chain graphs in dS$_4$, the symbol letters admit a description in terms of type-$A$ cluster variables~\cite{Capuano:2025myy,Mazloumi:2025pmx,Capuano:2026GCA,Glazer:2026whh}. Meanwhile, the symbol alphabet of the $n$-gon corresponds to the $B_{2n-1}$ cluster algebra~\cite{Paranjape:2026htn,Glazer:2026whh}. The symbols for both chain and $n$-gon graphs satisfy cluster adjacency in their respective cluster algebras~\cite{Paranjape:2026htn}. They also satisfy the stronger condition of total cluster compatibility~\cite{Capuano:2026GCA}: all letters in each symbol word belong to a single cluster. Based on this condition, wavefunctions for general $n$-site chains and $n$-gons in conformally coupled $\phi^3$ theory in de Sitter space~\cite{Ferro:2026oph,Ferro:2026rrf} can be written in terms of quadrangular polylogarithms~\cite{rudenko2023goncharov,matveiakin2022cluster} via a closed formula. In this paper, we begin the study of generalisations of these results to generic graphs, starting from the identification of the correct generalisation of cluster algebras that is suitable for the letters of the associated wavefunction coefficients. 

Importantly, total compatibility already has a combinatorial formulation that extends beyond chain and $n$-gon graphs. The letters for a general graph can be associated with \bb-tubes on its extended graph, each carrying an energy variable, and letters in the same symbol word correspond to compatible tubes. This structure is closely related to graph associahedra~\cite{Postnikov2009permutohedra,Capuano:2026GCA,Glazer:2026whh,McLeod:2026egr}. Although the combinatorial description identifies which tube variables can coexist in a word, it does not by itself relate mutation between tubes to the quadratic identities obeyed by their energy variables. Extending the picture developed for chains and $n$-gons therefore calls for an algebraic description that accounts for both compatibility and these kinematic relations.

We find that a solution to this problem is given by Laurent phenomenon (LP) algebras, introduced by Lam and Pylyavskyy~\cite{Lam:2012LP}. LP algebras generalise cluster algebras by allowing exchange polynomials beyond binomials. As for cluster algebras, the LP-algebra variables are also grouped into clusters related by mutation. Lam and Pylyavskyy also proved that these algebras retain a crucial property of cluster algebras, {{\it i.e.}} the \emph{Laurent phenomenon}: every cluster variable is a Laurent polynomial in the variables of any cluster~\cite{Lam:2012LP}.

The relevant class of LP algebras for cosmology consists of the so-called \textit{graph LP algebras}: algebras seeded by linear exchange polynomials determined by a particular graph~\cite{Lam:2012LinearLP}. Importantly, the variables of graph LP algebras are associated with the tubes of the graph. Moreover, graph LP algebras come with a frozen version whose exchange graph is the vertex-edge graph of graph associahedron. Its vertices are labelled by maximal compatible collections of \uu-tubes\footnote{These are maximal \uu-tubings, also called maximal nested collections in the mathematical literature.}~\cite{Carr:2004GA, Postnikov2009permutohedra}, and its edges represent mutations. Although graph LP algebras have not yet found a more direct application to amplitudes, they provide the correct algebraic structure for cosmological symbol alphabets. In this paper, we will provide an explicit realisation of this structure, in which the LP-algebra cluster variables and exchange relations are mapped to the symbol letters and their kinematic relations.

In particular, we construct a kinematic embedding that expresses LP cluster variables in terms of the physical symbol letters. In this embedding, the known combinatorial total compatibility condition for symbols of cosmological wavefunction coefficients becomes total \emph{LP-cluster} compatibility: the LP variables associated with all letters in each symbol word belong to a common \emph{LP cluster}. The construction recovers the $A_{2n-3}$ description for $n$-site chains~\cite{Capuano:2026GCA} as well as the $B_{2n-1}$ structure behind $n$-gons~\cite{Paranjape:2026htn}, and extends to general graphs. 

This paper is organised as follows. In Section \ref{sec:alphabet} we review conformally coupled scalar wavefunction coefficients and the total compatibility of symbols in terms of tubes on the extended graph. In Section~\ref{sec:graph-lp} we give a general introduction to LP algebras and define the frozen graph LP algebras. Then, in Section~\ref{sec:physical-realization} we map symbol letters of wavefunction coefficients of any graph to the variables of a frozen graph LP algebra. We also provide a web application, \href{https://yao-qizhang.github.io/LP_algebra/}{LPalgebra}, for computing LP mutations on any graph. Mathematica files with the same functionality are provided as ancillary files.

\section{Symbol Alphabets for Wavefunction Coefficients}\label{sec:alphabet}
\input{figures/section2_figures}

In this section we review the physical context relevant for this paper and collect the basic ingredients entering the construction of wavefunction coefficients associated with a generic graph $G$. We then discuss how their symbol alphabet can be constructed combinatorially via \bb-tubes on the \textit{extended graph} $\widetilde{G}$, and how maximal \bb-tubings provide a natural grouping of letters into compatible clusters that determine which words are allowed in the symbol through the principle of \textit{total compatibility}. Finally, we review how this principle can be understood for chain graphs in terms of \textit{cluster} compatibility in a type-$A$ cluster algebra.
\FloatBarrier

\subsection{Overview of Cosmology}
We consider a conformally coupled scalar field $\phi$ with non-conformal polynomial self-interactions in a four-dimensional power-law FRW background:
\begin{equation}
S=-\int d^4x\sqrt{-g}\left(\frac12(\partial_\mu\phi)^2+\frac1{12}R\,\phi^2 +\sum_{k>2}\frac{\lambda_k}{k!}\phi^k\right),
\end{equation}
where $R$ is the Ricci scalar and the scale factor evolves as a power of conformal time $a(\eta)=(\eta/\eta_0)^{-(1+\varepsilon)}$.
The cosmological parameter $\varepsilon$ characterises the background, with $\varepsilon=0$ for de Sitter space, $\varepsilon=-1$ for flat space, and $\varepsilon\sim0$ for an inflationary universe.

Correlation functions at fixed conformal time $\eta_*=0$ in this theory are computed as functional integrals of the wavefunction of the universe $\Psi[\phi]$
\begin{equation}
    \la\phi(\vec{x}_1)\,\cdots \, \phi(\vec{x}_N)\ra = \int\mathcal{D}\phi\; \phi(\vec{x}_1)\,\cdots \,\phi(\vec{x}_N)\, |\Psi[\phi]|^2 \,,
\end{equation}
where $\phi(\vec x)\equiv\phi(0,\vec x)$ is the boundary value of the field. The logarithm of the wavefunction can be further expanded in Fourier space as
\begin{equation}
\Psi[\phi]=\exp\left[-\sum_{n=2}^\infty \int \left(\prod_{a=1}^n\frac{\dd^3 k_a}{(2\pi)^3}\phi_{\mathbf{k}_a}\right)\psi_n(\mathbf{k}_1,\ldots,\mathbf{k}_n) (2\pi)^3 \delta^3(\mathbf{k}_1+\ldots +\mathbf{k}_n)\right] ,
\end{equation}
where the wavefunction coefficients $\psi_n$ are functions of the spatial $3$-momenta $\vec{k}_a$. They can be computed from Feynman-like rules on graphs with $n$ external points.

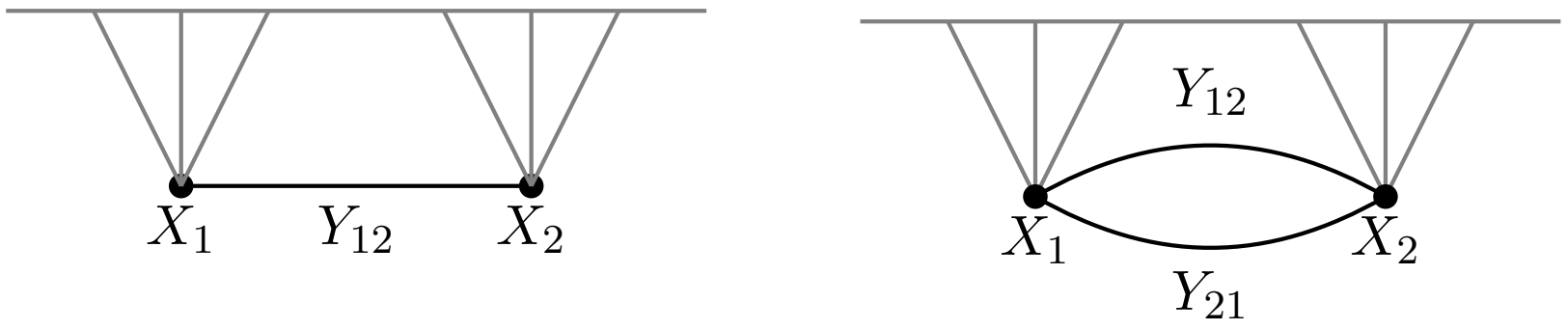
\begin{figure}[tbp]
\begin{center}
{\input{figures/Feynman1.tex}} \qquad \raisebox{-0.449cm}{\input{figures/Feynman2.tex}}
\end{center}
\caption{Two examples of Feynman graphs $\mathcal{G}$ for wavefunction coefficients at tree and loop level. In bold, we highlight the reduced bulk-to-bulk graph $G$.}\label{fig:feynman}
\end{figure}

Importantly, for a given Feynman graph $\mathcal{G}$, the contribution to the wavefunction coefficient $\psi_n$ depends only on the sum of the energies $|\mathbf{k}_a|$ entering each vertex $v$ of $\mathcal{G}$, which we shall call $X_v$, and on the energy associated with each bulk-to-bulk edge of the graph $\mathcal{G}$, which we shall call $Y_e$. Because of this dependence, we will always restrict to the amputated graph $G$ of $\mathcal{G}$ ({\it i.e.} the subgraph of $\mathcal{G}$ with bulk-to-boundary edges removed), with this assignment of variables to its vertices and edges, as shown in Fig. \ref{fig:feynman}.

\subsection{Tubes and Tubings}\label{sec: tubes and Tubings}
We recall the notions of \uu-tubes and \bb-tubes, with their compatibility rules, which allow one to efficiently construct the integrands and symbol alphabets for wavefunction coefficients~\cite{Arkani-Hamed:2023kig,Arkani-Hamed:2023bsv,Baumann:2024mvm}. Let $G$ be a graph with vertex set $V_G$ and edge set $E_G$. 

A \emph{\uu-tube} $T$ on $G$ is a connected subgraph induced by a subset of vertices of $G$; the \uu-tube given by $G$ itself is called the \emph{root}, while \textit{singlets} are the \uu-tubes induced by single vertices. A \emph{\uu-tubing} $\tau=\{T_i\}_{i=1,\dots,p}$ on $G$ is a collection of {compatible} \uu-tubes, where $T_i$ and $T_j$ are said to be compatible if either one is contained in the other, or they are disjoint and not adjacent, {\it i.e.} the vertex set $V_{T_i}\cup V_{T_j}$ does not induce a connected subgraph of $G$. A \emph{maximal \uu-tubing} is a maximal set of compatible \uu-tubes. 
The letter $u$ in $u$-tubing stands for \emph{unary} since in a maximal $u$-tubing $\tau$ of a graph with $n$ vertices, there are exactly $n$ tubes and each of them can be associated uniquely to a vertex of $G$: the bijection $\phi_\tau:\tau\to V_G$ maps a tube $T\in\tau$ to the vertex $v=\phi_\tau(T)$ such that $T$ is the smallest \uu-tube in $\tau$ containing $v$. Fig.~\ref{fig:ordering on tubes} illustrates the bijection $\phi_\tau$ for the maximal \uu-tubing $\tau=\{\{1\},\{3\},\{5\},\{1,2,3\},\{1,2,3,4,5\}\}$ on the 5-site chain graph. For example, $\phi_{\tau}(\{1,2,3\})=2$  since $\{1,2,3\}$ is the smallest tube in $\tau$ that contains vertex $2$.

\begin{figure}[htbp]
    \centering
    \input{figures/section3_vertex_order}
    \caption{A maximal \uu-tubing $\tau$ on the five-site chain graph. The table on the RHS shows the bijection $\phi_\tau$ between vertices and \uu-tubes.}
    \label{fig:ordering on tubes}
\end{figure}

A \emph{\bb-tube} $T$ on $G$ is a connected subgraph of $G$, specified by a subset of vertices and edges\footnote{For trees, the definitions of \bb- and \uu-tubes are equivalent. For general graphs, \uu-tubes form a subset of \bb-tubes.}. A \emph{\bb-tubing} is a set of compatible \bb-tubes, where each pair of tubes $T_i$ and $T_j$ is compatible if either one is contained in the other, or they are disjoint, {\it i.e.} $T_i \cap T_j=\emptyset$. This notion of compatibility is weaker than the one for \uu-tubing: in this case we do not require non-nested compatible tubes to be non-adjacent. A \emph{maximal \bb-tubing} is a maximal collection of compatible \bb-tubes. A maximal \bb-tubing always contains the root and all singlets. The letter $b$ in \bb-tubing stands for \emph{binary} since, in a maximal \bb-tubing of a tree graph, every \bb-tube other than a singlet has exactly two maximal sub-tubes.

\begin{figure}[htbp]
\centering
\input{figures/section2_uvsb}
\caption{Examples of tubings on the three-site chain graph. Fig.s (a) and (b) show a \uu-tubing and a maximal \uu-tubing that contains it. Fig.s (c) and (d) show a \bb-tubing and its maximal extension. The root is the outer red contour in every figure.}
\label{fig:maximal-tubings}
\end{figure}
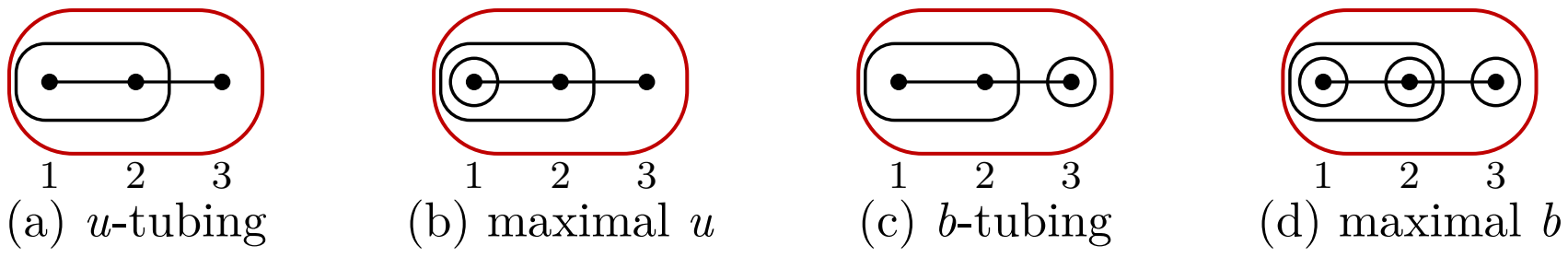
In Fig. \ref{fig:maximal-tubings} we illustrate \uu- and \bb-tubings on a three-site chain graph.  We also summarise their definitions and compare their properties in Table~\ref{tab:tube-compatibility}.

\begin{table}[htbp]
\centering
\begin{tabular}{@{}lcc@{}}
\toprule
Single tube
& \bb-tube
& \uu-tube\\
\midrule
Definition
& Connected subgraph
& Connected induced subgraph\\
Specified by
& $(V_T,E_T)$
& $V_T$\\
Included edges
& Specified by $E_T$
& All those induced by $V_T$\\
\midrule
Pair of tubes
& \bb-compatible
& \uu-compatible\\
\midrule
Nested
& Allowed & Allowed\\
Disjoint and non-adjacent
& Allowed & Allowed\\
Disjoint and adjacent
& Allowed & Not allowed\\
Overlapping and non-nested
& Not allowed & Not allowed\\
\bottomrule
\end{tabular}
\caption{Definitions of \bb- and \uu-tubes
and their compatibility rules.}
\label{tab:tube-compatibility}
\end{table}

\subsection{From Tubes to Symbol Alphabets}
The general structure of a wavefunction coefficient in any FRW cosmology associated with a graph $G$ containing $n$ vertices is
\begin{equation}\label{eq: generic WFC}
    \psi_{G}(X_v,Y_e)=\int_0^{+\infty} \prod_{v=1}^{n}x_v^{\alpha_v}\,\psi_{\rm flat}(X_v+x_v,Y_e)\dd x_1\wedge\dots\wedge\dd x_n,
\end{equation}
where the flat spacetime wavefunction coefficient, $\psi_{\rm flat}(X_v,Y_e)$, is a rational function and for each vertex $v\in\{1,\dots,n\}$, $\alpha_v=(4-p_v)(1+\varepsilon)-1$ is a parameter depending on the valency $p_v$ of the vertex $v$. Here, $\psi_{\rm flat}$ can be computed via suitable Feynman rules for wavefunction coefficients or by a number of equivalent combinatorial constructions on $G$, including via \uu- and \bb-tubings \cite{Arkani-Hamed:2023kig,Glew:2025otn,Glew:2025ugf}. In the following, we focus on the integrals of type \eqref{eq: generic WFC} with all parameters $\alpha_v$ equal to 0, including the interesting physical case of cubic interactions in $\mathrm{dS}_4$ ($p_v=3$ and $\varepsilon=0$). We focus on this case for two reasons. First, for $\alpha_v=0$ the integrals \eqref{eq: generic WFC} evaluate to multiple polylogarithms (MPLs), and one can associate a symbol $\mathcal{S}(\psi_G)$ to each such integral; see \cite{Arkani-Hamed:2017fdk,Hillman:2019wgh} for details. Second, the letters of the symbol are not specific to de Sitter space. In particular, the coefficients of the expansion around $\varepsilon=0$, which describe the quasi-de Sitter backgrounds relevant for inflation, can be obtained from differential equations \cite{Arkani-Hamed:2023kig,Baumann:2024mvm,He:2024olr} whose letters coincide with those found for $\varepsilon=0$. The case $\alpha_v=0$ is therefore the simplest setting in which to determine the alphabet relevant for general FRW cosmologies. Recall that the symbol is a linear combination of words, each of which is a tensor product of letters. The collection of all letters in a given symbol is called the symbol alphabet of $\psi_G$. Several methods allow one to compute the symbol explicitly and efficiently, for instance from the discontinuity structure of $\psi_G$ \cite{Hillman:2019wgh}. 

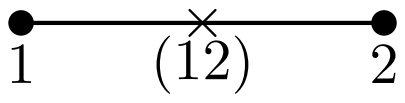
\begin{figure}
\begin{center}
{\input{figures/extend2.tex}}
\end{center}
\caption{The extended graph of the two-site chain graph.}\label{fig:extend_P2}
\end{figure}

As illustrated in \cite{Arkani-Hamed:2023kig,Arkani-Hamed:2023bsv,Baumann:2024mvm,Baumann:2025qjx}, the symbol alphabet for the wavefunction coefficient $\psi_G$ associated with a given graph $G$ can be mapped to the \bb-tubes on the extended graph $\tG$ of $G$, that is the graph obtained by adding a vertex at each edge of $G$\footnote{In the mathematical literature, this operation is known as \emph{graph subdivision}.}. We will label the original vertices of $G$ by $\bullet$ and the additional vertices by $\times$. An immediate implication of this definition is that the extended graph $\tG$ of $G$ has $|V_{\tG}|=|V_G|+|E_G|$ vertices. For example, for the extended graph of a tree graph with $n$ vertices one gets $|V_{\tG}|=2|V_G|-1=2n-1$. An example of an extended graph is shown in Fig. \ref{fig:extend_P2}.  

Then, to any \bb-tube $\tT$ on $\tG$, one can associate a letter $\tH_{\tT}$ of the symbol alphabet of the wavefunction coefficient $\psi_G$ as follows: to each singlet tube we associate the letter $\tH_{i \in \{\bullet, \times\}}$ defined by
\begin{equation}\label{eq: singlet map}
    \begin{cases}
    \tH_{\bullet}=X_{\bullet}+\sum_{\times \text{ connected to }\bullet}Y_{\times}\\
    \tH_{\times}=-2Y_{\times}
    \end{cases} \,,
\end{equation}
and to each non-singlet \bb-tube $\tT$ on $\tG$, we associate
\begin{equation}\label{eq: map tube to letter}
\tH_{\tT}=\sum_{i\in V_{\tT}} \tH_i \,,
\end{equation}
where the sum runs over all vertices contained in the \bb-tube $\tT$.
With this definition, the root is associated with the total energy $\tH_{\tG}=\sum_{i=1}^{|V_{\tG}|} \tH_i=\sum_{v=1}^n X_v\,$. 

As an example, we now provide the complete alphabet of the two-site chain graph. 
The letters associated with singlets are
\begin{equation}
\begin{tabular}{lll}
\hspace{-0.15cm}\raisebox{-0.14cm}{\input{figures/extend21}}=$X_1+Y_{12}$,
\;&\raisebox{-0.14cm}{\input{figures/extend23}}=$-2Y_{12}$,
\;&\hspace{-0.2cm}\raisebox{-0.14cm}{\input{figures/extend22}}=$X_2+Y_{12}$,
\end{tabular}
\end{equation}
while all the other letters are
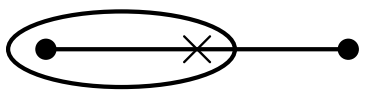
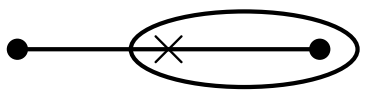
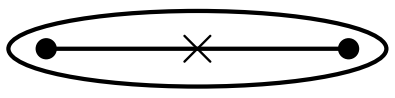
\begin{equation}
\begin{tabular}{lll}
\hspace{-0.15cm}\raisebox{-0.17cm}{\input{figures/extend213}}=$X_1-Y_{12}$,
\,&\raisebox{-0.17cm}{\input{figures/extend223}}=$X_2-Y_{12}$,
\,&\hspace{-0.2cm}\raisebox{-0.18cm}{\input{figures/extend2123}}=$X_1+X_2$.
\end{tabular}
\end{equation}
The letters associated with singlet tubes containing a $\times$ vertex in Eq. \eqref{eq: singlet map} do not actually appear in the symbol alphabet of wavefunction coefficients of conformally coupled scalars, and therefore we refer to them as \textit{spurious letters}. However, they appear in the symbol alphabet for massive theories \cite{Baumann:2026atn}.

In preparation for the following sections, we note that for a general chain graph $G=P_n$, the extended graph is also a chain graph. More precisely, $\tG =\widetilde{P_n}=P_{2n-1}$, with vertices labelled $1,\dots,2n-1$, so that a \bb-tube is an interval $\tT_{[i,j]}=\{i,i+1,i+2,\ldots,j\}$. In this case, each letter is of the form
\begin{equation}
X^{\pm\pm}_{i,i+k}=\sum_{j=i}^{i+k}X_j\pm Y_{i-1,i}\pm Y_{i+k,i+k+1} \qquad {\rm or} \qquad -2Y_{i,i+1}\,,
\end{equation}
with $Y_{0,1}=Y_{n,n+1}=0$.

For a general graph with loops, all \bb-tubes $\tT$ with $V_{\tT}=V_{\tG}$ also give the total energy letter. Consider the two-site bubble diagram as an example. The extended graph of the bubble graph is a 4-gon $C_4$. Among the 17 different \bb-tubes on $C_4$, $13=3\times4+1$ of them are connected subgraphs induced by its vertices
\begin{equation}
    \begin{aligned}
        &\Bu1\,{=}\,X_1{+}Y_{12}{+}Y_{21}\,, \quad
        \Bu2\,{=}\,{-}2Y_{12}\,, \quad
        \Bu3\,{=}\,X_2{+}Y_{12}{+}Y_{21}\,, \\
        &\Bu4\,{=}\,{-}2Y_{21}\,, \quad
        \Bu12\,{=}\,X_1{-}Y_{12}{+}Y_{21}\,, \quad
        \Bu23\,{=}\,X_2{-}Y_{12}{+}Y_{21}\,, \\
        &\Bu34\,{=}\,X_2{+}Y_{12}{-}Y_{21}\,, \quad
        \Bu41\,{=}\,X_1{+}Y_{12}{-}Y_{21}\,,\quad
        \Bu123\,{=}\,X_1{+}X_2{+}2Y_{21}\,, \\
        &\Bu234\,{=}\,X_2{-}Y_{12}{-}Y_{21}\,, \quad
        \Bu341\,{=}\,X_1{+}X_2{+}2Y_{12}\,, \quad
        \Bu412\,{=}\,X_1{-}Y_{12}{-}Y_{21}\,, \\
        &\Bu1234\,{=}\,X_1{+}X_2\,.
    \end{aligned}
\end{equation}

\begin{figure}[htbp]
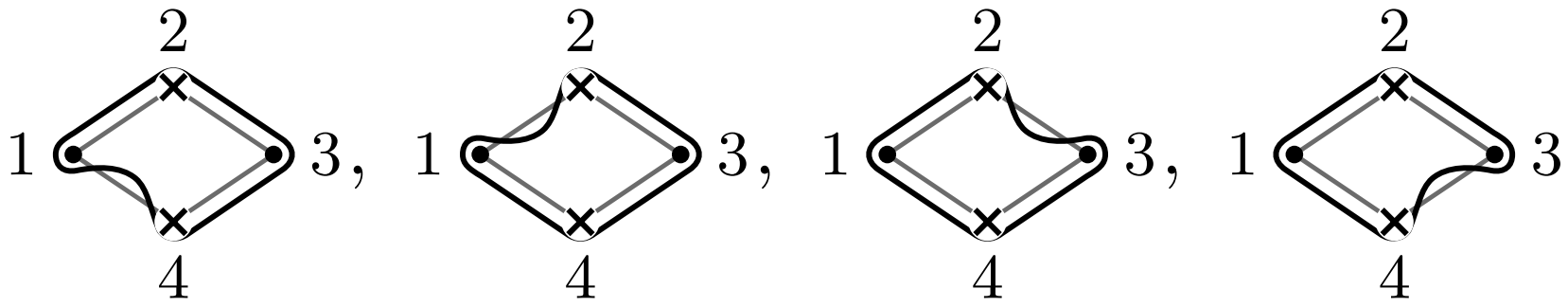

    \centering
    \scalebox{1.4}{\BuPaths}
    \caption{Four spanning paths of the extended graph of the two-site bubble graph. All of them give the total energy letter $X_1+X_2$.}
    \label{fig:spC4}
\end{figure}

The remaining $4$ \bb-tubes are the spanning paths of $C_4$, where one of the edges is removed, which is shown in Fig.~\ref{fig:spC4}. These four paths are not \bb-compatible because they are overlapping. However, since they cover all vertices, they all give the total energy letter~\eqref{eq: map tube to letter}.

\subsection{Total Compatibility and Cluster Algebra}\label{sec:total_compatibility}
Having determined the symbol alphabet of the wavefunction coefficient \eqref{eq: generic WFC}, a natural next question is which letters can appear together within a single word of the symbol $\mathcal{S}(\psi_G)$. For planar $\mathcal{N}=4$ SYM amplitudes, this question has been answered through adjacency conditions. The Steinmann relations \cite{Steinmann:1960soa, Steinmann:1960sob} and their extensions \cite{Caron-Huot:2019bsq}, which forbid certain pairs of adjacent letters, were generalised to constraints on all pairs of adjacent letters by the principle of \textit{cluster adjacency}: a symbol satisfies cluster adjacency with respect to a cluster algebra $\mathcal{A}$ if all of its letters are cluster variables of $\mathcal{A}$, and every pair of adjacent letters in a word is compatible, {\it i.e.} the two letters appear together in at least one cluster of $\mathcal{A}$.

For wavefunction coefficients, Steinmann-like relations were studied in \cite{Benincasa:2020aoj}, and subsequently led to cluster adjacency for chain and polygonal graphs in \cite{Capuano:2026GCA,Paranjape:2026htn}. In previous work \cite{Capuano:2026GCA} we proved that, for all graphs, the letters of the symbol obey constraints that go beyond these familiar adjacency conditions: all letters in the symbol $\mathcal{S}(\psi_G)$ correspond to \bb-tubes on the extended graph, and all letters within a word of the symbol are mutually compatible, {\it i.e.} there exists a maximal \bb-tubing containing all of them.
We refer to this property as \textit{total compatibility}. We also found additional constraints on the order in which letters can appear in the symbol. Note that, by the properties of \bb-tubings, the letters $\widetilde{H}_\bullet$ \eqref{eq: singlet map} associated with singlets and the total energy letter are compatible with every other letter, and therefore can appear in any word of the symbol.   

In addition to this, for chain graphs $P_n$, in \cite{Capuano:2025myy} a map was established from the alphabet of $\mathcal{S}(\psi_{P_n})$ to the cluster variables of $A$-type cluster algebras. In this setting, total compatibility becomes a stronger form of cluster adjacency: \emph{all letters in a given word of $\mathcal{S}(\psi_{P_n})$ must belong to a single cluster of the cluster algebra $A_{2n-3}$}. In the remainder of this section, we briefly recall how the symbol letters of chain-graph wavefunction coefficients embed into type-$A$ cluster algebras.
The proof has two steps: first, one recognises that for chain graphs the combinatorics of \bb-tubing compatibility is equivalent to that of non-crossing diagonals in a polygon; second, the identities satisfied by the letters are equivalent to the mutation relations of type-$A$ cluster algebras.

Let us consider a chain graph $P_n$. There exists a natural bijection between the tubes of $\widetilde{P}_n= P_{2n-1}$ and the edges and diagonals of a $2n$-gon with vertices $1,\dots,2n$,
\begin{equation}
\widetilde T_{[i,j]}\;\longleftrightarrow\; d_{i,j+1}\,,
\end{equation}
under which two \bb-tubes are compatible if and only if the corresponding diagonals do not cross.
Of the $n(2n-1)$ tubes, the $2n-1$ tubes containing a single vertex of $\widetilde{P_n}$, together with the root, correspond to the $2n$ edges of the polygon and are the \emph{frozen} variables; the remaining $n(2n-3)$ tubes are the diagonals of the $2n$-gon and correspond to the \emph{mutable} cluster variables of the cluster algebra $A_{2n-3}$ \cite{Capuano:2026GCA}. For two non-overlapping \bb-tubes $\widetilde A,\widetilde B$, additivity~\eqref{eq: map tube to letter} gives the union relation
\begin{equation}\label{eq:add}
    \widetilde H_{\widetilde A\cup \widetilde{B}}=\widetilde H_{\widetilde A}+\widetilde H_{\widetilde{B}}.
\end{equation}
If we extend the definition of $\widetilde H_S$ to arbitrary subsets of vertices, not necessarily connected, by
\begin{equation}
    \widetilde H_S=\sum_{v\in S}\widetilde H_v,
\qquad \widetilde H_\varnothing=0\,,
\end{equation}
then the following identity holds for any pair of incompatible tubes $\tT_1,\tT_2$:
\begin{equation}\label{eq:quaH}
\tH_{\tT_1}\tH_{\tT_2}
=\tH_{\tT_1\cup\tT_2}\,\tH_{\tT_1\cap\tT_2}
+\tH_{\tT_1\setminus\tT_2}\,\tH_{\tT_2\setminus\tT_1}\,,
\end{equation}
which is the expected Ptolemy mutation relation satisfied by type-$A$ cluster variables. For example, for $P_2$, the relevant algebra is the $A_1$ cluster algebra; the only incompatible letters are $X_1-Y_{12}$ and $X_2-Y_{12}$, and their mutation relation reads:
\begin{equation}\label{eq:XY2}
\begin{aligned}
&(X_1-Y_{12})(X_2-Y_{12})=(X_1+Y_{12})(X_2+Y_{12})+(-2Y_{12})(X_1+X_2)\,. \\
&\hspace{1.5cm}\adjustimage{valign=c,scale=1.2}{A11.pdf} \qquad\longleftrightarrow\qquad\adjustimage{valign=c,scale=1.2}{A12.pdf} 
\end{aligned}
\end{equation}

It is worth noting that the quadratic relation~\eqref{eq:quaH} comes from the additivity of tube variables~\eqref{eq: map tube to letter} and therefore is valid for general graphs. The exchange graph of $A_{2n-3}$ is the vertex-edge graph of the associahedron, whose vertices correspond to maximal \bb-tubings on $\widetilde{P}_n$ and two vertices are connected only when they differ by a tube mutation. This polytope picture generalizes to any graph, giving the graph associahedra. In the next section, this connection will naturally lead us to the frozen graph \emph{Laurent phenomenon algebras}, a generalisation of cluster algebras whose exchange graphs are the vertex-edge graphs of graph associahedra. The identities \eqref{eq:quaH} can then be understood as mutations in these algebras. This generalisation will allow us to interpret the symbol constraints in terms of LP algebra clusters for any graph.

\FloatBarrier

\section{Laurent Phenomenon Algebras}\label{sec:graph-lp}

In this section we introduce Laurent phenomenon (LP) algebras. We begin by giving a general review, highlighting how they generalise cluster algebras and how they differ from them. After a brief presentation of the general definition, we focus on graph LP algebras, a particular type of finite LP algebra whose exchange graph is the vertex-edge graph of the graph associahedron. This type of LP algebra will be the one relevant for cosmology. Details on the mathematical definitions are left to Appendix \ref{app: LP definitions} and to the original papers \cite{Lam:2012LP,Lam:2012LinearLP}.

\subsection{From Cluster Algebra to Laurent Phenomenon Algebra}

Laurent phenomenon algebras were introduced by T. Lam and P. Pylyavskyy \cite{Lam:2012LP} as a generalisation of cluster algebras, invented by S. Fomin and A. Zelevinsky \cite{FZ}. Informally, a cluster algebra is an algebra generated by variables organised into sets called \textit{clusters}, which are related by transformations called \textit{mutations} allowing one to exchange a single variable $a_k$ in a cluster $\{a_1,\dots,a_k,\dots,a_r\}$ with the variable $a'_k$ in the cluster $\{a_1,\dots,a_k',\dots,a_r\}$. Mutations are of the form
\begin{equation}
    a_ka_k'=\prod_{i\neq k}a_i^{b_{ik}}+\prod_{i\neq k}a_i^{b_{ki}},
\end{equation}
where the integers $b_{ij}$ can be read off from the cluster, which is represented as a quiver. The binomial on the right is the \textit{exchange polynomial}; it depends on all variables of the cluster that are not being mutated. Each variable in each distinct cluster has its own exchange polynomial.

All cluster algebras defined in this way satisfy the \textit{Laurent phenomenon}: any cluster variable can be expressed in terms of the variables of any given cluster as a Laurent polynomial. In addition, all coefficients in the Laurent polynomials are positive. This is a fundamental property in the theory of cluster algebras, and it stems from one of the motivations of Fomin and Zelevinsky to formulate cluster algebras. It was conjectured by them in their original work and proven, in the most general case, in \cite{gross2016canonicalbasesclusteralgebras}.

Inspired by the fact that the Laurent phenomenon had been also observed in more general contexts than cluster algebras, Lam and Pylyavskyy extended the definition of cluster algebras to exchange polynomials beyond binomials. Informally, every variable $a_k$ in a cluster comes with its own Laurent polynomial $F_k$ that defines an exchange relation. Then, mutation in direction $k$ replaces the cluster variable $a_k$ with $a_k'$ using its Laurent polynomial $F_k$
\begin{equation}\label{eq: general mutation}
    a_ka_k'=F_k(a_1,\dots,\hat{a}_k,\dots,a_r)\,,
\end{equation}
and after any such mutation a universal rule amends the exchange polynomials to new polynomials. We leave the precise definitions and examples of the general LP algebra to Appendix \ref{app: LP definitions}.
However, let us summarise here the similarities and the differences between LP algebras and cluster algebras:
\begin{enumerate}
    \item The exchange relations in both constructions have the same form \eqref{eq: general mutation}, but the RHS is restricted to be a binomial for cluster algebras;
    \item Both types of algebras satisfy the Laurent phenomenon. The positivity of coefficients is proved for cluster algebras, whereas it is only understood in special cases for LP algebras \cite{glew2026positivitygraphlaurentphenomenon,glew2026cyclepoppingpositivitylinear};
    \item There is no counterpart of cluster $\mathcal{X}$-coordinates, or other alternative variables, for LP algebras;
    \item There is no classification of finite-type LP algebras beyond rank 2.
\end{enumerate}

As explained in greater detail in the next section, in this work we restrict to \textit{Graph LP algebras}~\cite{Lam:2012LinearLP}, a special case of \textit{Linear LP algebras}, a finite type of LP algebra~\cite{daisey2026linearlaurentphenomenonalgebras}.
Graph LP algebras are finite, positive \cite{glew2026positivitygraphlaurentphenomenon,glew2026cyclepoppingpositivitylinear} and admit a combinatorial description in terms of subgraphs of an undirected graph $\Gamma$\footnote{The same construction works for general directed graphs~\cite{Lam:2012LinearLP}, but in this paper we focus on undirected graphs.}. In particular, each of them contains a subalgebra, obtained by freezing a subset of the LP algebra variables, where each of the mutable variables can be associated with a \uu-tube of $\Gamma$. Moreover, the exchange graph of such a subalgebra is the vertex-edge graph of the graph associahedron $\mathrm{Asso}(\Gamma)$ of $\Gamma$ \cite{Carr:2004GA}. This will naturally lead us to an identification of the variables of these LP algebras with the singularities of wavefunction coefficients, as we will show in Section~\ref{sec:physical-realization}.  

\FloatBarrier

\subsection{Frozen Graph LP Algebras}\label{sec: frozen graph LP algebra}
Let us now discuss frozen graph LP algebras, which are the class of LP algebras relevant for cosmology. We restrict here to the frozen case relevant for undirected graphs, and a more general definition can be found in Appendix \ref{app:graph-lp}.
Let $\Gamma$ be a connected undirected graph with $N$ vertices. The frozen graph LP algebra $\mathcal{A}_\Gamma'$ is a finite LP algebra of rank $N-1$, containing variables $O_T$, each of which is associated with a \uu-tube $T$ of $\Gamma$, for which each cluster $\{O_{T_i}\}_{i=1}^N$ corresponds to a maximal \uu-tubing $\{T_i\}_{i=1}^N$. We require that the cluster variable associated with the graph itself (the root tube), $O_\Gamma$, is frozen, {\it i.e.} is never mutated\footnote{Note that the authors of \cite{Lam:2012LinearLP} define $\mathcal{A}'_\Gamma$ as the subalgebra of the rank $N$ algebra $\mathcal{A}_{\Gamma}$ obtained by freezing the root.}.  Importantly, in what follows we will focus on connected undirected graphs only.

In the general case, exchange relations for a frozen graph LP algebra $\mathcal{A}_\Gamma'$ can be understood graphically as exchange of tubes without referring to the abstract exchange polynomials $F_i$. Given a cluster $\{O_{T_1},\dots,O_{T_N}\}$ associated with the maximal \uu-tubing $\tau=\{{T_1},\dots,{T_N}\}$, a mutation in direction $T\in\tau$ exchanges $O_{T}$ with $O_{T^\prime}$, where $T^\prime$ is the unique tube distinct from $T$ that completes the \uu-tubing $\tau\setminus \{T\}$ to a maximal \uu-tubing. An explicit construction of $T'$ is left to the appendix, following \cite{Lam:2012LinearLP}.
By definition, it follows that the exchange graph of $\mathcal{A}_\Gamma'$ is the vertex-edge graph of the graph associahedron $\operatorname{Asso}(\Gamma)$: each vertex is a maximal \uu-tubing and an edge connects tubings that differ by one tube only. In general, its codimension-$d$ faces are labelled by sets of $d$ mutually compatible \uu-tubes. A collection of faces meets when their associated set of tubes are \uu-compatible with each other.

\begin{figure}[htbp]
    \centering
    \input{figures/section3_tree_graph_example}
    \caption{Double star graph $\Gamma_{DS}$ (left) with the maximal \uu-tubings $\tau=\{1,3,5,36,346;123456\}$ (centre) and $\tau'=\{1,3,5,36,12356;123456\}$ (right). The root tube is omitted. The two tubes related by the exchange rule are highlighted in red.}  
    \label{fig:LP_example}
\end{figure}
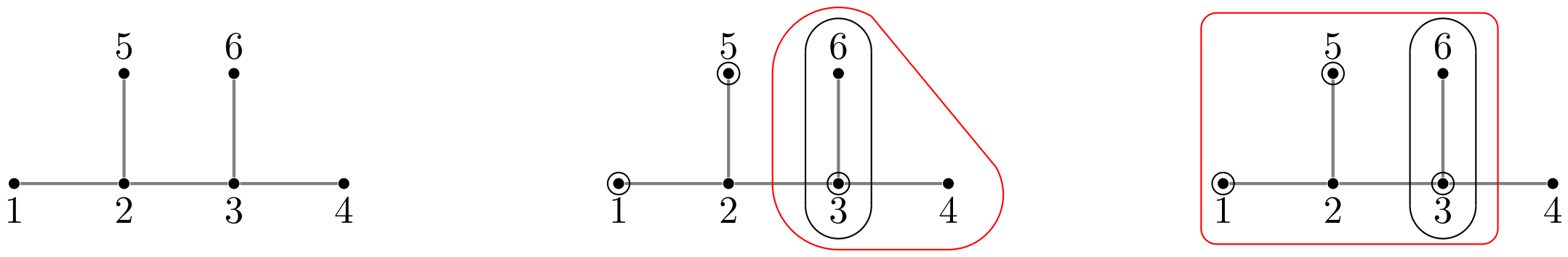

To illustrate the definition of the frozen graph LP algebras, and their properties, we consider as an example the double star graph $\Gamma_{DS}$ in Fig. \ref{fig:LP_example}. Furthermore, we consider a particular maximal $u$-tubing on  $\Gamma_{DS}$\footnote{For simplicity, we express a \uu-tube as the string of vertices that induces it.}:
\begin{equation}
    \tau=\{1,3,5,36,346,\Gamma_{DS}\},
\end{equation}
with the corresponding cluster
\begin{equation}\label{eq: cluster example}
    \chi_\tau=\{O_1,O_3,O_{5},O_{36},O_{346};O_{\Gamma_{DS}}\},
\end{equation}
where the semicolon separates the mutable and frozen variables. As already pointed out, all maximal \uu-tubings include the root tube $T=\Gamma_{DS}$. The corresponding variable $O_{\Gamma_{DS}}$ is frozen, and it enters the exchange relations as a coefficient. Therefore, a maximal \uu-tubing $\tau$ on $\Gamma_{DS}$ is given by 6 tubes, 5 of which correspond to mutable variables. 

\begin{figure}[htbp]
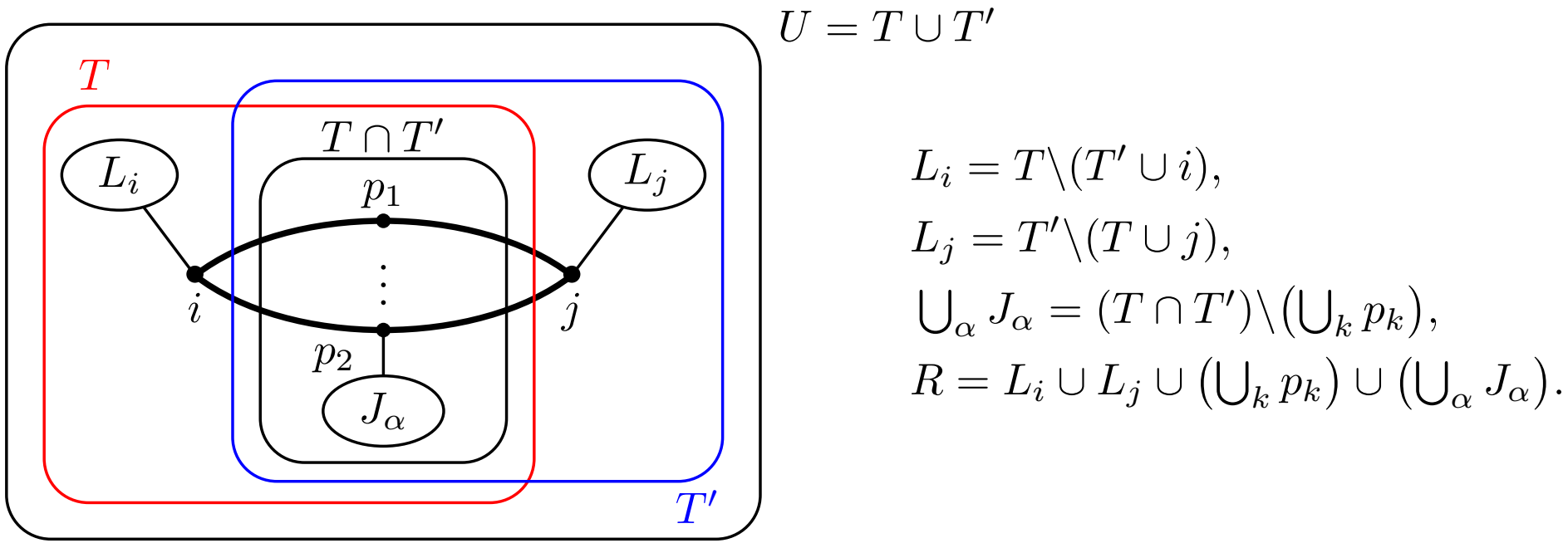

    \centering
    \LoopMutationDiagram
    \caption{The tubes involved in the exchange relation \eqref{eq:graph-lp-exchange}. After removing paths $p_k\in \mathcal{P}_{ij}$, $T\setminus (\cup_k p_k\cup i)$ becomes disconnected, including the path-independent component $L_i=T\setminus(T^\prime\cup i)$ and the component $(T\cap T^\prime)\setminus (\cup_k p_k)$.}
    \label{fig:lpg}
\end{figure}

Given the bijection $\phi_\tau$ defined in Section \ref{sec: tubes and Tubings}, let $i=\phi_\tau(T)$, $j=\phi_{\tau^\prime}(T^\prime)$. For a connected graph $\Gamma$, let $\mathcal P_{ij}$ be the set of simple paths $p$ connecting $i$ and $j$ whose internal vertices all lie in $T\cap T^\prime$.  It is easy to show that for connected undirected graphs, the exchange relation between $O_T$ and $O_{T^\prime}$ in~\cite{Lam:2012LinearLP} reduces to the following
\begin{equation}
\boxed{\begin{aligned}
 O_TO_{T'}&=O_{T\cup T'}O_{T\cap T'}
 +\left(\sum_{p\in\mathcal P_{ij}}O_{T\setminus (p\cup i)}\right)
   \left(\sum_{p\in\mathcal P_{ij}}O_{T'\setminus (p\cup j)}\right)\\
   &=O_{T\cup T'}O_{T\cap T'}
 +O_{T\setminus( T^\prime \cup i)}O_{T^\prime\setminus(T\cup j)}\left(\sum_{p\in\mathcal{P}_{ij}}O_{(T \cap T')\setminus p}\right)^2.
 \end{aligned}}
 \label{eq:graph-lp-exchange}
\end{equation}
Each part of the mutation relation \eqref{eq:graph-lp-exchange} is depicted in Fig. \ref{fig:lpg}. After removing $p\cup i$ from $T$, we get disconnected components including $L_i=T\setminus (T^\prime\cup i)$ and $J=(T\cap T^\prime)\setminus p$, whose contribution becomes a product. And similarly for $T'\setminus(p\cup j)$. Therefore the second term becomes $O_{T\setminus( T^\prime \cup i)}O_{T^\prime\setminus(T\cup j)}$ times the square factor $\left(\sum_{p\in\mathcal{P}_{ij}}O_{(T \cap T')\setminus p}\right)^2$ contributed from both tubes $T$ and $T'$. When any tube on the RHS of \eqref{eq:graph-lp-exchange} is disconnected, we set $O_{A\cup B}=O_AO_B$. In general, for any subgraph $S$ of $\Gamma$, we define $O_S$ as
\begin{equation}\label{eq:dispro}
O_{S}=\prod_{C\in\operatorname{Conn}(S)} O_{C},\quad O_{\emptyset}=1\,,
\end{equation}
where $\operatorname{Conn}(S)$ denotes the set of connected components of $S$. We leave the proof of~\eqref{eq:graph-lp-exchange} to Appendix~\ref{app: LP definitions}.

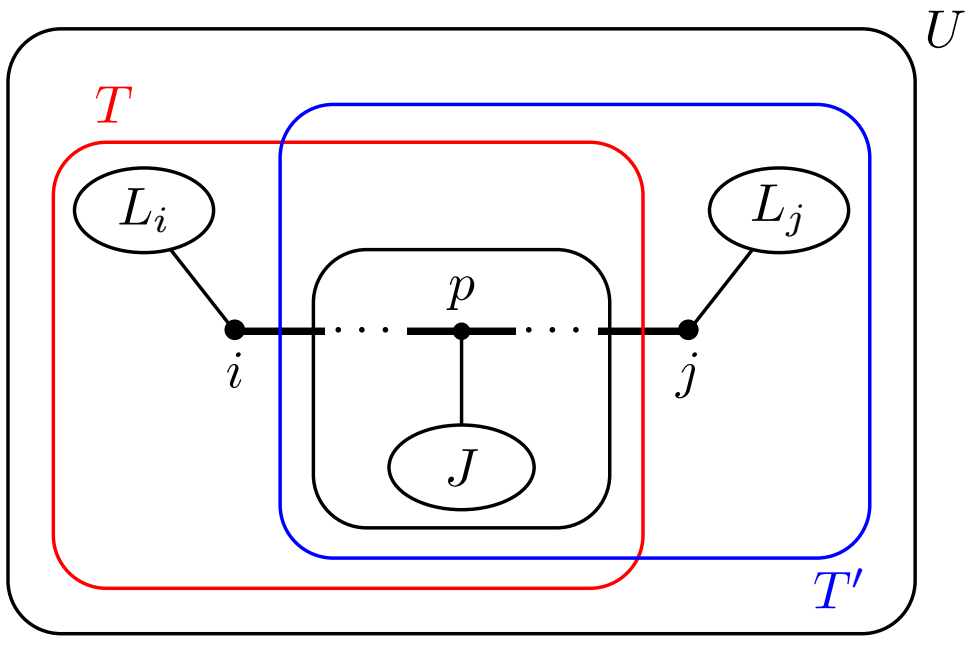
\begin{figure}[htbp]
    \centering
    \input{figures/app_proofLP}
    \caption{The tubes involved in the exchange relation \eqref{eq:lptree}.}
    \label{fig: LP mutation proof}
\end{figure}

In particular, when $\Gamma$ is a tree graph, as shown in Fig.~\ref{fig: LP mutation proof}, there exists a unique simple path $p$ connecting $i$ and $j$, and~\eqref{eq:graph-lp-exchange} further degenerates to
\begin{equation}\label{eq:lptree}
\boxed{\begin{aligned}
    O_{T}O_{T^\prime}&=O_{T \cup T^\prime}O_{T\cap T^\prime} + O_{T\setminus(p\cup i)}O_{T^\prime\setminus(p\cup j)} \\
    &=O_{T \cup T^\prime}O_{{T\cap T^\prime}}+O_{T\setminus( T^\prime \cup i)}O_{T^\prime\setminus(T\cup j)}O^2_{(T \cap T')\setminus p}.
\end{aligned}}
\end{equation}
It is interesting to note that the LP exchange relation~\eqref{eq:graph-lp-exchange} and the quadratic identity~\eqref{eq:quaH} among letters share almost the same three-term form. The difference lies in the second term on the RHS, which we call the \emph{remainder}. While the first two variables in the remainder are identical with the ones shown in the quadratic relation, except for the presence of $i$ and $j$, the third one is new. In the next section, we will see how after introducing auxiliary vertices on the extended graph $\widetilde G$ and specialising their singlet tubes to the appropriate values, consistent with the mutation relations, equations \eqref{eq:graph-lp-exchange} and \eqref{eq:quaH} coincide for general tree graphs and when the mutation involves one cycle,~\eqref{eq:graph-lp-exchange} degenerates to the square of union relation~\eqref{eq:add}.

To illustrate the LP mutation relations, we continue with our example of the double star graph $\Gamma_{DS}$ in Fig. \ref{fig:LP_example}. Considering the cluster $\chi_\tau$ in~\eqref{eq: cluster example}, we can mutate, for example, the variable $O_{346}$. The partial \uu-tubing $\tau\setminus\{\{3,4,6\}\}$ can be uniquely completed to a distinct maximal \uu-tubing $\tau'$ by adding the tube $T'=\{1,2,3,5,6\}$. Hence the cluster that we obtain when mutating in the direction of the tube $T=\{{3,4,6}\}$ is 
\begin{equation}
    \chi_{\tau'}=\{O_1,O_3,O_{5},O_{36},O_{346}^\prime=O_{12356};O_{\Gamma_{DS}}\}.
\end{equation}
To obtain the explicit exchange relation for this example, we note that $i=\phi_{\tau}(T)=4,j=\phi_{\tau^\prime}(T^\prime)=2$, and the path connecting $i$ and $j$ is a singlet $p=\{3\}$. Furthermore, $O_{T\setminus(i\cup T')}=O_{\emptyset}=1$, and $O_{T'\setminus(j\cup T)}=O_{15}=O_1O_5$. Therefore, the exchange relation~\eqref{eq:lptree} reads
\begin{equation}\label{eq: LP mutation example}
    O_{12356}O_{346}=O_\Gamma O_{36}+O_1O_5O_6^2\,.
\end{equation}
The RHS of \eqref{eq: LP mutation example} is not yet the exchange polynomial of $O_{346}$, since it contains the variable $O_6$, which does not belong to the initial cluster $\chi_\tau$. Therefore, we need to expand $O_6$ in terms of the variables of $\chi_\tau$. After doing that, it becomes manifest that the RHS is not actually a binomial; thus the resulting exchange relation cannot be the one for cluster algebras, clearly demonstrating that we need to move to more general algebraic structures, namely the LP algebras. Expanding $O_{6}$ can be done efficiently without using any mutation via the method of principal minors, as introduced in \cite{Lam:2012LinearLP} and explained below. 

Given a connected graph $\Gamma$ with $N$ vertices, any cluster variable $O_T$ can be calculated through the principal minor of the $N\times N$ singlet matrix $\mathfrak{Y}_{\Gamma}$
\begin{equation}\label{eq:Odet}
    O_T=\det(\mathfrak{Y}_T),
\end{equation}
where the principal minor $\mathrm{det}(\mathfrak{Y}_{T})$ is the minor whose rows and columns are indexed by $V_{T}$, and $\mathfrak{Y}_{\Gamma}$ is defined as
\begin{equation}\label{eq:Dmat}
    (\mathfrak{Y}_\Gamma)_{ij}=
    \begin{cases}
    O_{i},&\text{if }i=j,\\
    -1,&\text{if there is an edge }i- j\text{ in }\Gamma,\\
    0,&\text{otherwise}.
    \end{cases}
\end{equation}
Equivalently, the singlet matrix $\mathfrak{Y}$ is the diagonal matrix $\mathrm{diag}(O_1,O_2,\ldots, O_N)$ minus the adjacency matrix of $\Gamma$. Therefore,~\eqref{eq:Odet} expresses all cluster variables $O_T$ in terms of a polynomial of $O_i$, and the mutation relation~\eqref{eq:graph-lp-exchange} can be understood as the \textit{Dodgson condensation relations} for the matrix $\mathfrak{Y}_{\Gamma}$~\cite{Lam:2012LinearLP}.

Returning to the LP algebra generated by the graph $\Gamma_{DS}$ in Fig. \ref{fig:LP_example}, the matrix $\mathfrak{Y}_{\Gamma_{DS}}$ reads
\begin{equation}
    \mathfrak{Y}_{\Gamma_{DS}}=\begin{pmatrix}
        O_1 & -1&0&0&0&0\\
        -1 & O_2&-1&0&-1&0\\
        0 & -1&O_3&-1&0&-1\\
        0 & 0&-1&O_4&0&0\\
        0 & -1&0&0&O_5&0\\
        0 & 0&-1&0&0&O_6
    \end{pmatrix}.
\end{equation}
By evaluating all minors associated with $u$-tubes of $\Gamma_{DS}$, and inverting the relation \eqref{eq:Odet}, it is possible to express the variables associated with singlet tubes $O_i$ in terms of the variables of any cluster, {\it i.e.}~any $u$-tubing on $\Gamma_{DS}$. By doing so, it is in particular possible to explicitly check that the Laurent phenomenon holds in this case, and that all coefficients in the Laurent expansion are positive. When applying this method to the cluster \eqref{eq: cluster example}, we find that 
\begin{equation}
    O_6=\frac{1+O_{36}}{O_3},
\end{equation}
and the exchange relation \eqref{eq: LP mutation example} in terms of the variables of $\chi_\tau$ becomes
\begin{equation}
O_{12356}O_{346}=\frac{O_3^2O_\Gamma O_{36}+O_1O_5(1+O_{36})^2}{O_3^2},
\end{equation}
where the RHS is explicitly a Laurent polynomial in terms of the variables of $\chi_\tau$, with positive coefficients.

\subsection{Chain and Polygon}
We conclude this section by providing relationships between particular frozen graph LP algebras and cluster algebras, considering chain graphs and polygonal graphs with $N$ vertices, as already discussed in \cite{Lam:2012LinearLP}.

\begin{figure}[htbp]
    \centering
    \begingroup
    \tikzset{every picture/.style={scale=0.8}}
    \input{figures/section3_P3_example}
    \endgroup
    \caption{The exchange graph of $\mathcal{A}_{P_3}^\prime$ is a pentagon, which is the two-dimensional associahedron.}
    \label{fig: P3 example}
\end{figure}
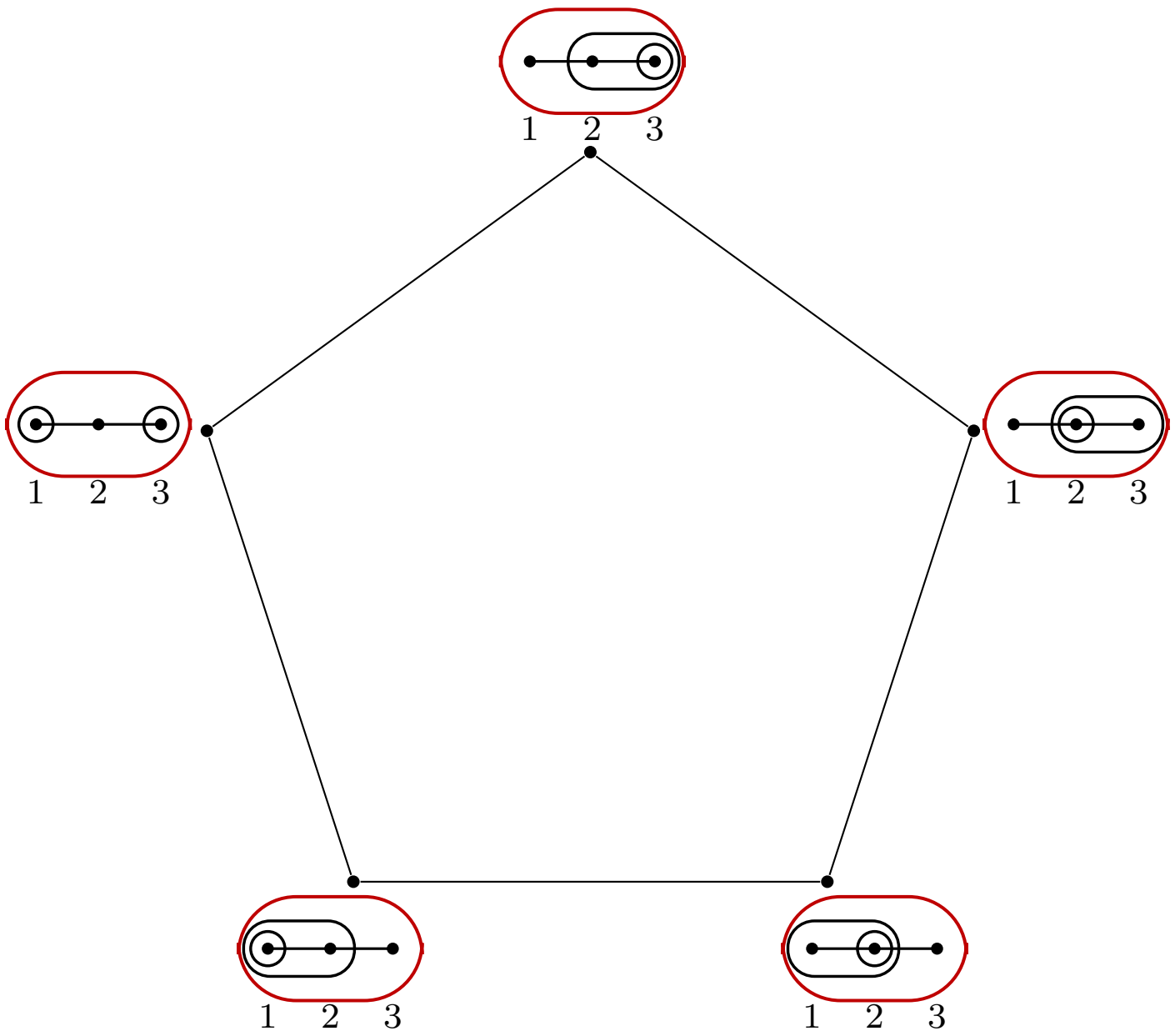

For an $N$-site chain graph $P_N$, the graph Laurent Phenomenon algebra $\mathcal{A}_{P_N}^\prime$ is the $A$-type cluster algebra $A_{N-1}$, whose exchange graph is the vertex-edge graph of the $(N-1)$-dimensional associahedron. We illustrate it by providing a particular example of the chain with three vertices, $P_3$, and include a more general discussion in Section \ref{sec:chain embedding}. The exchange graph built from the \uu-tubings of $P_3$ forms the two-dimensional associahedron, as in Fig. \ref{fig: P3 example}. This is the same exchange graph of the cluster algebra $A_2$. Let us take the seed $\{O_2,O_{12};O_{123}\}$, corresponding to a maximal $u$-tubing on $P_3$. Mutation of $O_{12}$ exchanges it with $O_{23}$ with mutation
\begin{equation}
    O_{12}O_{23}=O_{123}O_{2}+1,
\end{equation}
setting the coefficient $O_{123}$ to 1 we find the standard $A_2$ mutation relation. Similar exchange relations can be found for all mutable tubes in any maximal $u$-tubing of $P_3$.

For an $N$-gon graph $C_N$, the exchange graph of the frozen graph Laurent Phenomenon algebra $\mathcal{A}'_{C_N}$ is the vertex-edge graph of $(N-1)$-dimensional cyclohedron, which is the same as $B_{N-1}$ cluster algebra. Although the two algebras have the same exchange graph, their exchange relations are different. Let us illustrate this through an example.
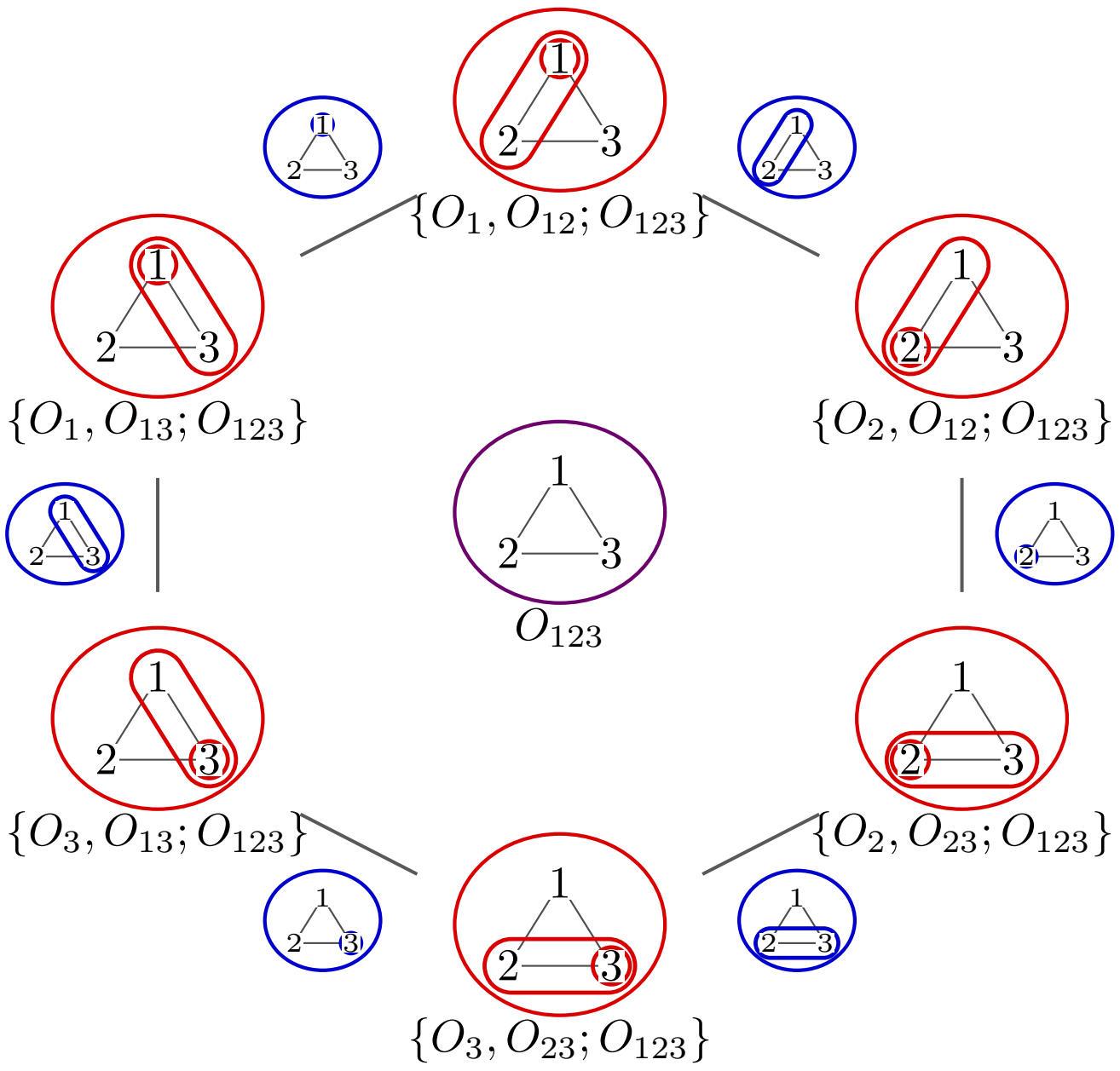
\begin{figure}[htbp]
 \centering
 \input{figures/triangle_cluster_hexagon}
 \caption{The exchange graph of $\mathcal{A}_{C_3}^\prime$ is a hexagon, which is the two- dimensional cyclohedron. However, $\mathcal{A}_{C_3}^\prime$ is not equivalent to the $B_2$ cluster algebra in general.}
 \label{fig:c3-clusters}
\end{figure}

Consider the triangle graph and its \textit{u}-tubings as shown in Fig.~\ref{fig:c3-clusters} and the two possible mutation directions of the cluster $\tau=\{\{2\},\{1,2\},\{1,2,3\}\}$. Mutation at $\{2\}$ gives the new cluster $\tau^\prime=\{\{1\},\{1,2\},\{1,2,3\}\}$, that is the unique completion of $\{\{1,2\},\{1,2,3\}\}$ to a distinct maximal tubing. The associated vertices to $T=\{2\}$ and $T'=\{1\}$ are $i=\phi_\tau(T)=2$ and $j=\phi_{\tau^\prime}(T^\prime)=1$. Since $T\cap T'=\varnothing$, the path $p$ is still unique. The exchange relation is similar to the one in the tree graph case,
\begin{equation}
 O_1O_2=O_{12}+1.
 \label{eq:c3-singlet-exchange}
\end{equation}

The mutation of $\tau$ in the direction of $T=\{1,2\}$ gives the new cluster $\tau^\prime=\{\{2\},\{2,3\},\{1,2,3\}\}$, the unique way to complete $\{\{2\},\{1,2,3\}\}$ to a maximal tubing. The associated vertices are $i=1$ and $j=3$, and $U=\{1,2,3\}$. There are two paths in $T\cap T^\prime=\{2\}$: $p=\emptyset$ or $p=\{2\}$. Their contribution in the mutation relation is
\begin{equation}
 \sum_{p\in\mathcal P_{13}}O_{T\setminus (p\cup i)}
 =\sum_{p\in\mathcal P_{13}}O_{T'\setminus (p\cup j)}
 =O_2+1.
 \label{eq:c3-path-sum}
\end{equation}
Then~\eqref{eq:graph-lp-exchange} gives
\begin{equation}
 O_{12}O_{23}=O_{123} O_2+(O_2+1)^2,
 \label{eq:c3-pair-exchange}
\end{equation}
where the RHS is a 4-term polynomial instead of a binomial. Therefore, it cannot be identified with a $B$-type cluster algebra. However, as the bubble example in the next section illustrates and as Appendix~\ref{app:ngon-btype} proves in general, after applying the embedding map, the graph LP algebra degenerates to a $B$-type cluster algebra.

\FloatBarrier

\section{Symbol Alphabets and LP Algebras}\label{sec:physical-realization}

The previous two sections reveal similarities between the 
symbol alphabet of $\psi_G$ \eqref{eq: generic WFC} and graph LP cluster variables at both the
combinatorial and algebraic levels. Combinatorially, both are organised by tubes and their compatibility. For a graph LP algebra $\mathcal{A}_\Gamma'$, compatible cluster variables correspond to \uu-tubes in a common maximal \uu-tubing on $\Gamma$. For a general graph $G$, the letters in a word of $\mathcal S(\psi_G)$ correspond to \bb-tubes in a common maximal \bb-tubing on the extended graph $\tG$. We would like to identify an LP cluster whose variables represent all the letters in that word. 
Algebraically, the quadratic identity~\eqref{eq:quaH} for the letters and the LP exchange relation~\eqref{eq:graph-lp-exchange} share a similar three-term structure, and both contain the product associated with the union and intersection of the two tubes. In~\eqref{eq:quaH} the remainder is the product associated with their two set differences. In~\eqref{eq:graph-lp-exchange} it depends on the paths between the vertices associated with the exchanged tubes. More explicitly, any part of their intersection off this path contributes a squared factor.

In this section, we establish this correspondence for a general graph $G$. We first subdivide each edge of the extended graph $\tG$ once more so that compatible \bb-tubes on $\tG$ lift to compatible \uu-tubes on the \emph{double extended graph} $\hG$. Then we construct a kinematic embedding that expresses the LP cluster variables in terms
of symbol letters $\tH_{\tT}$ and maps the exchange relations to the quadratic identities among letters. We use the chain graphs, the four-site star graph, and the two-site bubble as examples. Chain graphs recover the known type-$A$ description~\cite{Capuano:2025myy,Mazloumi:2025pmx,Capuano:2026GCA} and the two-site bubble recovers the $B$-type cluster algebra structure~\cite{Paranjape:2026htn}, while the four-site star illustrates how the same map correctly reproduces the extra factor arising from the presence of a trivalent vertex in this graph.

The correspondence with LP clusters therefore lifts the total compatibility condition, described in Section \ref{sec:total_compatibility}, to total \textbf{\emph{cluster}} compatibility in the LP algebra: the LP variables associated with all letters in each word belong to the same LP cluster.

\subsection{Double Extension: Lifting \bb-tubings to \uu-tubings}
Let us first establish a combinatorial correspondence between \bb- and \uu-tubings. This is the first step towards the kinematic embedding that maps LP cluster variables $\mathcal{A}_G'$ to symbol letters of $\psi_G$. We achieve this by introducing additional vertices on each edge of the extended graph $\widetilde{G}$; we denote the resulting graph $\hG$. The extra edges separate pairs of adjacent tubes, thus translating \bb-tubing compatibility to \uu-tubing compatibility. This operation maps all \bb-tubings of $\tG$ to a subset of \uu-tubings of $\hG$. We show that these maximal \uu-tubings lie on the vertices of a face of the graph associahedron of $\hG$ isomorphic to the graph associahedron of the line graph of $\tG$.   

\begin{figure}[htbp]
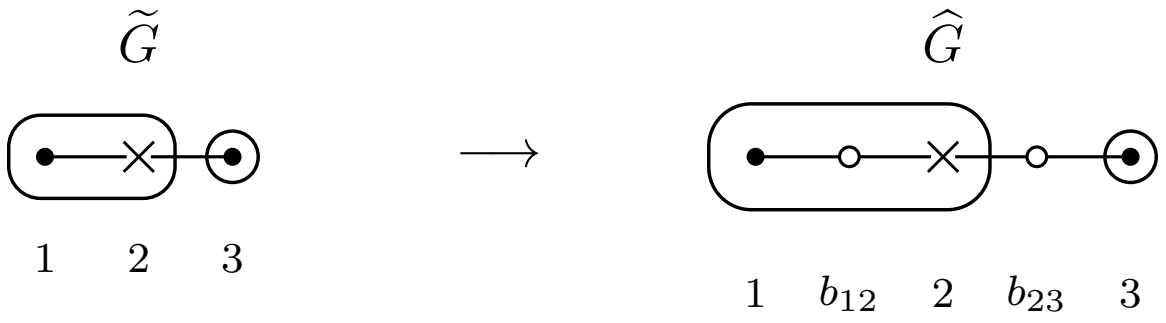

\centering
\SecTwoLift
\caption{The extended and double extended graphs of the two-site chain. After the lift operation, the images of the adjacent \bb-tubes $\widetilde T_{12}$ and $\widetilde T_3$ are the \uu-compatible tubes $\hT_{1,b_{12},2}$ and $\hT_{3}$, respectively.}
\label{fig:lift}
\end{figure}

For a general graph $G$ with $n$ sites and $L$ loops which has $m=n+L-1$ internal edges, we call the $X$ and $Y$ vertices of $\tG$ its \emph{XY vertices}. The \emph{double extended graph} $\hG$ is obtained by inserting an auxiliary vertex $b_e$ into each edge $e=u-v$ of $\tG$, replacing it by $u-b_e-v$.
\begin{equation}
 |V_{\hG}|=|V_{\tG}|+|E_{\tG}|=(n+m)+2m=4n+3L-3,
 \label{eq:double-extended-count}
\end{equation}
including $2m=2n+2L-2$ auxiliary vertices.
Given a \bb-tube $\tT=(V_{\tT},E_{\tT})$ on $\tG$,\footnote{For a connected subgraph of a tree, the edge set $E_{\tT}$ is fixed by its vertices $V_{\tT}$.} we define its \emph{lift} $\hT$ to be the \uu-tube on $\hG$ induced by
\begin{equation}
 V_{\hT}=V_{\tT}\cup\{b_e:e\in E_{\tT}\}.
 \label{eq:lift}
\end{equation}
Thus $\hT$ contains the auxiliary vertices on the internal edges of $\tT$, and its leaves are XY vertices. Importantly, the lift preserves containment. For disjoint \bb-tubes joined by an edge $e$, the vertex $b_e$ separates their lifts and results in \uu-compatible tubes.
As we show below, the lift maps every maximal \bb-tubing on $\widetilde G$ to a maximal \uu-tubing on $\widehat G$. In particular, the lift gives the one-to-one correspondence
\begin{equation}\label{eq:tubing-lift}
 \boxed{\begin{gathered}
 \left\{\begin{gathered}\text{maximal \bb-tubings}\\[-2pt]\text{on }\tG\end{gathered}\right\}
 \ \longleftrightarrow\ 
 \left\{\begin{gathered}\text{maximal \uu-tubings on }\hG\\[-2pt]
 \text{containing every singlet tube }\widehat{T}_{v},\ v\in V_{\tG}\end{gathered}\right\}
 \end{gathered}\,.}
\end{equation}
The reason is as follows. The lifted \uu-tubing must contain all the XY singlets since they appear in the maximal \bb-tubing on $\tG$ and remain unchanged under the lift. The \uu-tubing is also maximal because we can define a bijection between its \uu-tubes and the vertices of $\hG$: each XY vertex $v\in V_{\hG}\cap V_{\tG}$ corresponds to the singlet tube $\hT_{v}$, while an auxiliary vertex $b_e$ separating two adjacent tubes $\hT_L,\hT_R$ corresponds to the \uu-tube $\hT_L\cup\{b_e\}\cup \hT_R$. For a general graph with loops, one of $\hT_L$ and $\hT_R$ can be empty.

In the following, we will identify the maximal \uu-tubings on the RHS of \eqref{eq:tubing-lift} with the clusters of a certain graph LP algebra.
Since they do not coincide with the whole set of maximal \uu-tubings of $\widehat{G}$, the exchange graph turns out to be just the vertex-edge graph of a particular face of the graph associahedron of $\widehat{G}$, which we call $\mathcal{P}_G$. We will now show that $\mathcal{P}_G$ can be regarded as the graph associahedron of the line graph of $\widetilde{G}$, consistently with previous findings~\cite{Arkani-Hamed:2024jbp,Ardila-Mantilla:2026cbo,He:2026rpw}\footnote{See also Lemma 3.17 in~\cite{ward2021masseyproductsgraphhomology}, and also Proposition A.4 in~\cite{Balduf:2023tls}.}.

\begin{figure}[htbp]
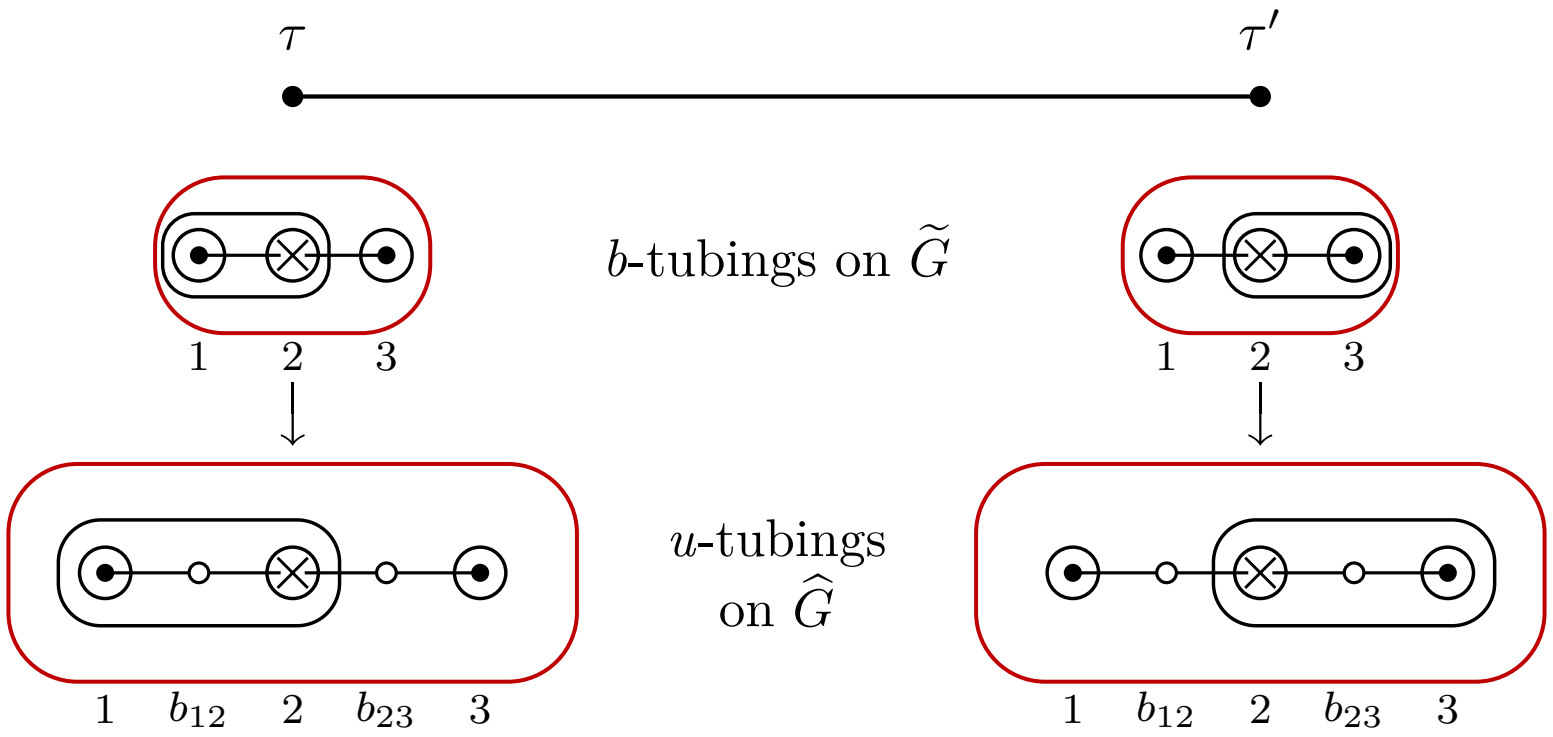

\centering
\SecTwoInterval
\caption{The one-dimensional face of $\operatorname{Asso}(P_5)$. Each endpoint is labelled by a maximal \bb-tubing on $\widetilde G=P_3$ and its lifted maximal \uu-tubing on $\widehat G=P_5$. Moving along the interval corresponds to mutation between \uu-tubes $\{1,b_{12},2\}$ and $\{2,b_{23},3\}$.}
\label{fig:two-associahedron}
\end{figure}

Let us first consider an example of our construction, the two-site chain in Fig.~\ref{fig:lift}. On its extended graph $\tG=P_3$, the disjoint tubes $\{1,2\}$ and $\{3\}$ are joined by the edge $2-3$. Subdividing the two edges of $P_3$ gives the double extended graph $\hG=1-b_{12}-2-b_{23}-3$. The tube $\{1,2\}$ lifts to $\{1,b_{12},2\}$, and the singlet $\{3\}$ lifts to itself. The vertex $b_{23}$ lies between the two lifts and belongs to neither, so the lifts are \uu-compatible on $\hG$. Fig. \ref{fig:two-associahedron} shows the two maximal \bb-tubings on the extended 2-chain and the two lifted maximal \uu-tubings on the double extension $\hG$. By the map \eqref{eq:tubing-lift}, this is the subset of the maximal \uu-tubings on $\hG$ with tubes on the XY singlets fixed. In this case, after fixing all XY singlets, the exchange graph becomes a two-chain, which is the graph associahedron of the two-site chain $b_{12}-b_{23}$.

In general, consider the graph associahedron of $\hG$, $\operatorname{Asso}(\hG)$; fixing a \uu-tube $\hT$ in every cluster selects a face $F_{\hT}$ of $\operatorname{Asso}(\hG)$, which can be regarded as a product of graph associahedra~\cite{Carr:2004GA} 
\begin{equation}
F_{\hT}=\operatorname{Asso}(\hT)\times\operatorname{Asso}(\hT^C),
 \label{eq:graph-associahedron-facet-product}
\end{equation}
where $\operatorname{Asso}(\hT)$ is the graph associahedron of $\hT$ considered as a graph on its own and $\operatorname{Asso}(\hT^C)$ is the graph associahedron of the \emph{reconnected complement} on $V_{\hG}\setminus V_{\hT}$. It is the graph with vertices $V_{\hG}\setminus V_{\hT}$ that are joined if they are either adjacent in $\hG$ or connected by a path whose internal vertices all lie in $\widehat{T}$. 

In our case, requiring all XY singlets to appear in the maximal \uu-tubings selects the intersection of their facets, which we denote by $\mathcal{P}_G$.
By \eqref{eq:graph-associahedron-facet-product}, this is the product of $2n+L-1$ points, which are the graph associahedra of the XY singlets, and the reconnected complement of all XY vertices. By definition, this is the graph obtained by removing the XY vertices from $\widehat{G}$ and reconnecting their neighbours $b_{e}$ which are associated with the edges of $\widetilde{G}$. The resulting graph is, by definition, the line graph of $\tG$, denoted as $\mathcal{L}(\tG)$. Consequently,
\begin{equation}
 \mathcal P_G\equiv\bigcap_{v\in V_{\widetilde G}}F_v
 =\operatorname{Asso}(\mathcal{L}(\tG))\subset \operatorname{Asso}(\widehat G),
 \label{eq:physical-face}
\end{equation}
which means the intersection of all $F_v$ is still a graph associahedron\footnote{An equivalent but slightly more complicated connection between symbol alphabet and LP algebra can be built on $\mathcal{L}(\tG)$. It leads to a weighted graph LP algebra on a graph with cycles even when $G$ is a tree, where the frozen nodes appear as coefficients in~\eqref{eq:pathpoly} and~\eqref{eq:general-correspondence-map}. This construction was first pointed out by Claude Opus and further explored with the assistance of OpenAI Astra 6.
}, whose vertices correspond one-to-one with the maximal \bb-tubings of $\tG$.

Finally, the graph associahedron $\operatorname{Asso}(\hG)$ has dimension $|V_{\tG}|+|E_{\tG}|-1$, while $\mathcal P_{G}$ has dimension $\dim\mathcal P_G=|E_{\tG}|-1$. For an $n$-site physical graph $G$ with $L$ loops, this gives
\begin{equation}
\boxed{
 \dim\mathcal P_G=(4n+3L-4)-(2n+L-1)=2n+2L-3.}
 \label{eq:physical-face-dimension}
\end{equation}
For the chain graph $P_n$, $\mathcal P_G$ is the $(2n-3)$-dimensional associahedron~\cite{Capuano:2026GCA}. For the $n$-gon diagram, $\mathcal{P}_G$ is the $(2n-1)$-dimensional cyclohedron~\cite{Paranjape:2026htn}.

\FloatBarrier

\subsection{Kinematic Embedding: from Symbol Letters to LP Cluster Variables}
Having found a map from \bb-tubings to \uu-tubings, we will now construct a graph LP algebra on $\hG$ that provides the symbol alphabet of $\psi_G$. We define a function $\Phi$ that maps the cluster variables associated with the lifted \bb-tubes on $\hG$ to their respective kinematic variables, up to a sign, in a way consistent with the mutation relations. Under the action of $\Phi$, the mutation relations of the LP algebra are mapped to the quadratic identities \eqref{eq:quaH} and the union identity~\eqref{eq:add}. This shows that the symbol alphabet, together with its identities and compatibility constraints, can be repackaged into the variables, mutations and clusters of a suitable graph LP algebra. 

Let us consider the graph LP algebra on $\hG$ and denote its cluster variables by $O_{\widehat{T}}$, where $\widehat{T}$ is a \uu-tube obtained by the lifting \eqref{eq:lift}. Based on the bijection~\eqref{eq:tubing-lift}, we are interested in clusters that are represented by maximal \uu-tubings containing the root and all XY singlets, which are kept as frozen variables
\begin{equation}\label{eq: frozen variables}
 \mathcal F=\bigl\{\hO_{\hG}\bigr\}
 \cup\bigl\{\hO_{v}:v\in V_{\tG}\bigr\}.
\end{equation}
We denote the rank-$(2n+2L-3)$ frozen LP algebra by $\mathcal{A}_{\hG}^{\mathcal F}\subset \mathcal{A}_{\hG}^\prime$. Every cluster of $\mathcal{A}_{\hG}^{\mathcal F}$ has $2n+2L-3$ mutable cluster variables $\hO_{\hT}$, which are associated with \uu-tubes $\hT$ of $\hat{G}$ that are compatible with all XY singlets, as well as $2n+L$ frozen variables \eqref{eq: frozen variables}.

From~\eqref{eq:Odet}, all cluster variables which satisfy the exchange relation~\eqref{eq:graph-lp-exchange} can be determined using singlet variables. Therefore, to construct the embedding map $\Phi$ from LP cluster variables to symbol letters, it is sufficient to specify its action on the singlet variables $O_v$, where $v\in V_{\widehat G}$. The most natural way to do that is to associate the cluster variable $O_v$ to the singlet letter $H_v$ when $v$ is an XY vertex
\begin{equation}
    \Phi(O_v)=\tH_v, \text{ if }v\in V_{\tG}\,.
\end{equation}
When $v=b_e$ is an auxiliary vertex, the cluster variable would map to 0
\begin{equation}
    \Phi(O_{b_e})=0, \text{ if }v=b_e\in V_{\hG}\setminus V_{\tG}\,,
\end{equation}
since the preimage of the lift of tube $\{b_e\}$ is an empty set and $H_{\emptyset}=0$. Therefore the singlet embedding matrix $\mathfrak{Y}^\Phi$ reads
\begin{equation}\label{eq:d-kinematic-matrix}
 \mathfrak{Y}^{\Phi}
 = \begin{pmatrix}
     D_{\widetilde H} & 0 \\
     0 & 0_{2m}
   \end{pmatrix}
   - \Adj(\hG),
 \qquad
 D_{\widetilde H}
 = \diag\bigl(\widetilde H_v : v\in V_{\tG}\bigr)\,.
\end{equation}
The diagonal block $D_{\widetilde H}$ contains the $n+m=2n+L-1$ XY singlet variables, and $\Adj(\hG)$ is the adjacency matrix of $\hG$, with the $n+m$ XY
vertices listed before the $2m$ auxiliary vertices. The full matrix has size $(4n+3L-3)\times(4n+3L-3)$. 

Following~\eqref{eq:Odet}, the cluster variables $\hO_{\hT}$ can be computed from principal minors
\begin{equation}\label{eq:PhiOdet}
    \boxed{\Phi(O_{\hT})=\det \mathfrak{Y}^{\Phi}_{\hT}\,,}
\end{equation}
which directly gives $\tH_{\tT}$ or zero
\begin{equation}\label{eq:kinematic-embedding}
\Phi(\hO_{\hT})=
\begin{cases}
    (-1)^{|V_{\tT}|-1}\tH_{\tT},& \hT\text{ is a tree,}\\
    0,& \hT\text{ contains a cycle,}\\
\end{cases}
\end{equation}
where $\tT=\hT\cap V_{\tG}$ and $|V_{\tT}|$ counts vertices in $\tT$. Then the kinematic variables $\tH_{\tT}$ are identified with the LP-cluster variables, and the map is compatible with the LP-algebra mutations. In particular, when $\widehat T$ contains a cycle, the corresponding minor vanishes, and therefore no additional symbol letter is obtained. We will illustrate this by considering the bubble diagram in Section~\ref{sec:bub}.

Since the exchange relations~\eqref{eq:graph-lp-exchange} among the variables $\hO_{\hT}$ of $\mathcal{A}_{\hG}^{\mathcal{F}}$ also involve cluster variables of $\mathcal{A}_{\hG}^\prime$ outside the frozen algebra, it is useful to extend the map $\Phi$ to also include these variables. These variables are associated with tubes $S$ that take the form $S=\hT\cup\{b_{e_i},i=1,2,\ldots,r\}$, {\it i.e.} consisting of the lift $\hT$ of a non-empty \bb-tube $\tT$ on $\tG$, together with $r$ single auxiliary vertices $b_e$ attached as leaves. We find that \eqref{eq:PhiOdet} implies that the image of $\hO_{S}$ must be
\begin{equation}\label{eq:r1Phi}
    \Phi(\hO_{S})=
    \begin{cases}
        (-1)^{|V_{\tT}|},\quad &r=1 \text{ and } S \text{ is a tree,}\\
        0,\quad &r\geq2\text{ or }S\text{ contains a cycle},
    \end{cases}
\end{equation}
so that $\hO_S$ is assigned to $\pm 1$ and does not carry kinematic information. In summary, the explicit embedding map $\Phi$ can be obtained from~\eqref{eq:PhiOdet}
\begin{equation}
 \boxed{\Phi(\hO_S)=\det \mathfrak{Y}^{\Phi}_S=
 \begin{cases}
 ({-}1)^{|V_{\widetilde T}|-1}\widetilde H_{\tT},&r=0\text{ and } S\text{ is a tree},\\[2pt]
 ({-}1)^{|V_{\widetilde T}|},&r=1\text{ and }S\text{ is a tree},\\[2pt]
 0,&r\geq2\text{ or }S\text{ contains a cycle}.
 \end{cases}}
 \label{eq:general-correspondence-map}
\end{equation}
We leave the proof in Appendix~\ref{app:minor-values}. Following from~\cite{Lam:2012LinearLP}, the embedding map must satisfy all the exchange relations in $\mathcal{A}_{\hG}^{\mathcal F}$ since it comes from the singlet matrix~\eqref{eq:d-kinematic-matrix}. For disconnected $S$, we multiply the images of its connected components and set $\Phi(\hO_\varnothing)=1$. 

We can finally restate the total compatibility condition as a total \emph{LP-cluster} compatibility:

\begin{quote}
    For any graph $G$, all letters in the symbol $\mathcal{S}(\psi_G)$ can be represented as images of LP cluster variables under $\Phi$,  and all letters in a word of the symbol are mutually compatible, {\it i.e.} there exists an LP cluster that contains all of them.
\end{quote}

In the following, we illustrate how~\eqref{eq:general-correspondence-map} translates the exchange relation~\eqref{eq:graph-lp-exchange} in $\mathcal{A}_{\hG}^{\mathcal F}$ to relations~\eqref{eq:add} and~\eqref{eq:quaH} among letters by studying the chain, four-site star and the two-site bubble examples. We leave the general proof, including the appearance of signs in~\eqref{eq:general-correspondence-map} to Appendix~\ref{app:embedding-proof}. 

\subsubsection{Chain Graphs}\label{sec:chain embedding}
We now show, as an example, how for chain graphs the mutation relation for LP algebras \eqref{eq:lptree} is mapped to the tube identity \eqref{eq:quaH} via the kinematic embedding \eqref{eq:general-correspondence-map}. We will see that for this simple case, all mutations involve only tubes with $r=0$.

Let us start by considering the simplest example, the two-site chain $G=P_2$. The extended graph is $\tG=P_3$ and its \bb-tubes are just intervals. Their lifts are also intervals on the double extended graph $\hG=P_5$. The $5\times5$ singlet embedding matrix is 
\begin{equation}
\mathfrak{Y}^{\Phi}=
\begin{pmatrix}
\tH_1&0&0&-1&0\\
0&\tH_2&0&-1&-1\\
0&0&\tH_3&0&-1\\
-1&-1&0&\Phi(O_{b_{12}})&0\\
0&-1&-1&0&\Phi(O_{b_{23}})
\end{pmatrix},
\label{eq:d-two-site-matrix}
\end{equation}
where we keep $\Phi(O_{b_e})$ unevaluated temporarily. Then the image of $O_{1,b_{12},2}$ can be read off from the principal minor on $\{1,b_{12},2\}$
\begin{equation}
\Phi(O_{1b_{12}2})=\mathrm{det}\mathfrak{Y}^{\Phi}_{\{1,b_{12},2\}}=\tH_1\Phi(O_{b_{12}}) \tH_2-(\tH_{1}+\tH_2)\,.
\end{equation}
One can see that to get a physical letter, which is a sum over singlet letters $\tH_i$, we have to set $\Phi(O_{b_{12}})=0$ and $\Phi(O_{1,b_{12},2})$ becomes $-\tH_{12}$. Similarly the minors on $\{1,b_{12}\}$ and $\{b_{12},2,b_{23}\}$ are respectively $-1$ and $0$ after setting $\Phi(O_{b_e})=0$. They illustrate the $r=1,2$ cases, where the last case disappears after freezing~\eqref {eq: frozen variables}.

The rank-1 algebra is shown in Fig.~\ref{fig:two-associahedron}. The only mutation exchanges $\hT=\widehat{\{1,2\}}=\{1,b_{12},2\}$ with $\hT^\prime=\widehat{\{2,3\}}=\{2,b_{23},3\}$. The vertices associated with these \uu-tubes in the two maximal \uu-tubings are $i=\phi_\tau(\hT)=b_{12}$ and $j=\phi_{\tau^\prime}(\hT^\prime)=b_{23}$. The internal path in~\eqref{eq:lptree} is $\widehat p=\{2\}=\hT\cap\hT^\prime$. The  remainder $\hT\setminus(\{i\}\cup\hT^\prime)$ and $\hT^\prime\setminus(\{j\}\cup\hT)$ are $\{1\}$ and $\{3\}$, respectively. Then~\eqref{eq:lptree} gives
\begin{equation}
    \hO_{1b_{12}2}\hO_{2b_{23}3}=\hO_{2}\hO_{1b_{12}2b_{23}3}+\hO_{1}\hO_{3}\,.
    \label{eq:two-site-lp-exchange}
\end{equation}
Under~\eqref{eq:general-correspondence-map}, the images of the cluster variables are
\begin{equation}
\begin{aligned}
    &\Phi(\hO_{1b_{12}2})=-\tH_{12}=-(X_1-Y_{12}),\quad \Phi(\hO_{2b_{23}3})=-\tH_{23}=-(X_2-Y_{12}),\\
    &\Phi(\hO_{2})=\tH_{2}=-2Y_{12},\quad \Phi(\hO_{1b_{12}2b_{23}3})=\tH_{123}=X_1+X_2,\\
    &\Phi(\hO_{1})=\tH_{1}=X_1+Y_{12},\quad \Phi(\hO_{3})=\tH_{3}=X_2+Y_{12}.
\end{aligned}
\end{equation}
Therefore, the exchange relation~\eqref{eq:two-site-lp-exchange} becomes
\begin{equation}
 \widetilde H_{12}\widetilde H_{23}
 =\widetilde H_{2}\widetilde H_{123}+\widetilde H_{1}\widetilde H_{3}\,,
 \label{eq:two-site-ptolemy}
\end{equation}
which is the quadratic relation~\eqref{eq:quaH} among symbol letters and reproduces the exchange relation in the $A_1$ cluster algebra~\cite{Capuano:2026GCA}.

\begin{figure}[htbp]
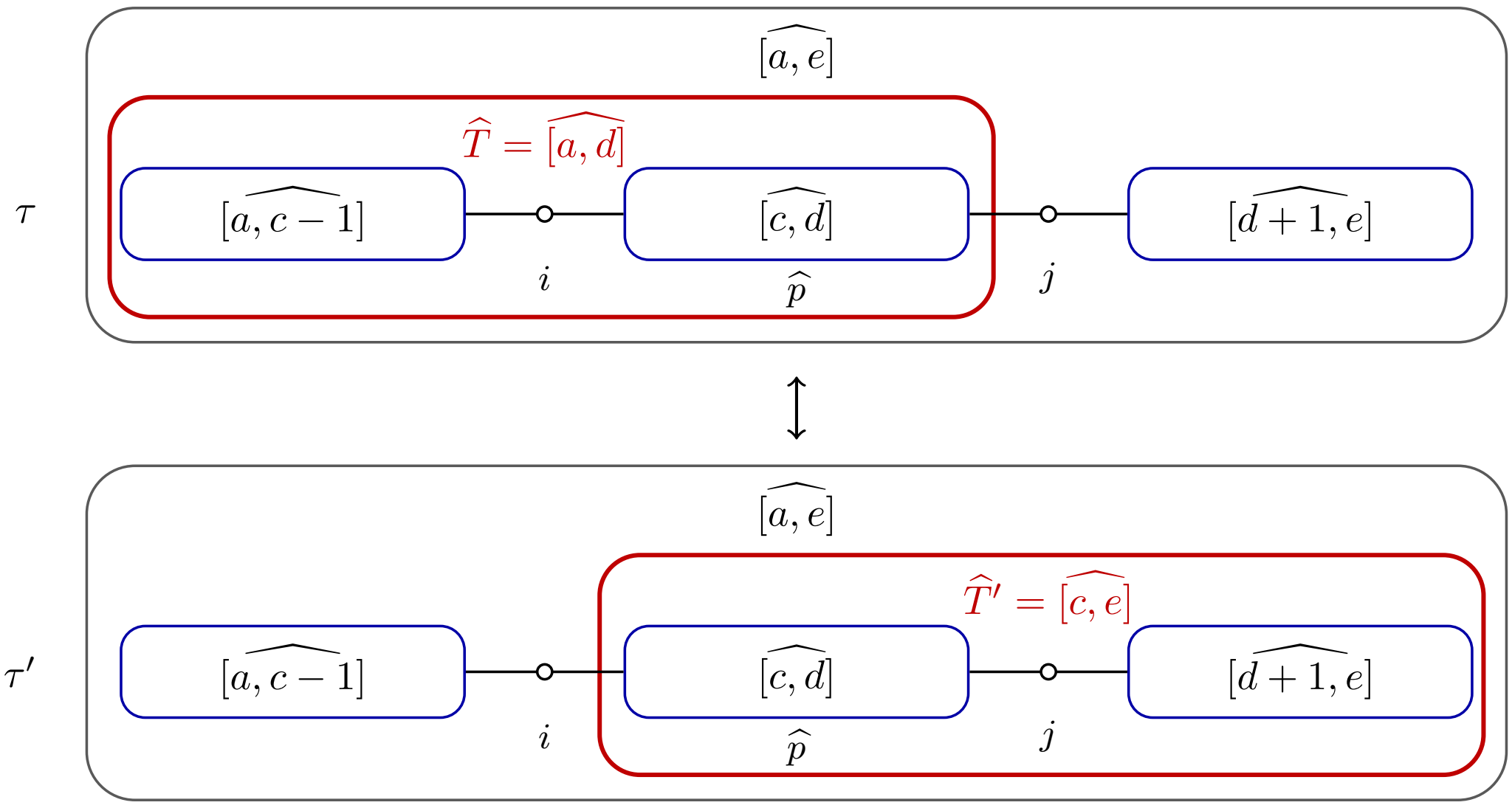

\centering
\resizebox{.9\columnwidth}{!}{\SecFourChainRemainders}
\caption{Mutation between $\widetilde T=[a,d]$ and $\widetilde T^\prime=[c,e]$ on an $n$-site chain, where $a<c\leq d<e$.}
\label{fig:chain-path-deletion}
\end{figure}

For an $n$-site chain graph $G=P_n$, the extended graph is $\tG=P_{2n-1}$ and we label its vertices consecutively by $1,2,\ldots,2n-1$. The \bb-tubes on $\tG$ are just intervals, and their lifts are still intervals on the double extended graph $\hG=P_{4n-3}$. Let $\tau$ be a maximal \uu-tubing of $\hG$ and let us consider the mutation of the tube $\widehat T=\widehat{[a,d]}$, and the lifts of $[a,c-1]$, $[c,d]$, $[d+1,e]$, and $[a,e]$, with $a<c\leq d<e$ as in Fig.~\ref{fig:chain-path-deletion}. The lift of $\widetilde T^\prime=[c,e]$ is compatible with every \uu-tube in $\tau$ except $\widehat T$. It is therefore the unique other completion of $\tau\setminus\{\widehat T\}$ to a maximal \uu-tubing. The mutation of $O_{\widehat T}$ exchanges it with $O_{\widehat T^\prime}$ according to the rules explained in Section \ref{sec: frozen graph LP algebra}.
One can see from Fig.~\ref{fig:chain-path-deletion} that $\phi_{\tau}(\hT)=b_{c-1,c}=i$ and $\phi_{\tau'}(\hT')=b_{d,d+1}=j$. The internal path between $i$ and $j$ is $\widehat p=\widehat{[c,d]}=\widehat T\cap\widehat T^\prime$, so $(\widehat T\cap\widehat T^\prime)\setminus\widehat p=\emptyset$. Hence~\eqref{eq:lptree} gives
\begin{equation}
 \begin{split}
 O_{\widehat{[a,d]}}O_{\widehat{[c,e]}}
 ={}&O_{\widehat{[c,d]}}O_{\widehat{[a,e]}}+O_{\widehat{[a,c-1]}}O_{\widehat{[d+1,e]}}\,.
 \end{split}
 \label{eq:chain-lp-exchange}
\end{equation}
Every variable in~\eqref{eq:chain-lp-exchange} corresponds to the $r=0$ case. Under the embedding map $\Phi$, all three products have the same sign and we arrive at
\begin{equation}
 \widetilde H_{[a,d]}\widetilde H_{[c,e]}
 =\widetilde H_{[c,d]}\widetilde H_{[a,e]}+\widetilde H_{[a,c-1]}\widetilde H_{[d+1,e]}\,.
 \label{eq:chain-physical-exchange}
\end{equation}
This exchange relation recovers the known type-$A_{2n-3}$ description~\cite{Lam:2012LinearLP,Capuano:2026GCA}, which is consistent with the fact that the graph LP algebra of a chain graph is the $A$-type cluster algebra~\cite{Lam:2012LinearLP}.

\subsubsection{Four-Site Star}
We move on to consider the four-site star graph. On all branching trees, such as star graphs, the $r=1$ tubes appear in the remainder of exchange relations. Thus, this is the simplest example in which one can see the full formalism in action. 

\begin{figure}[htbp]
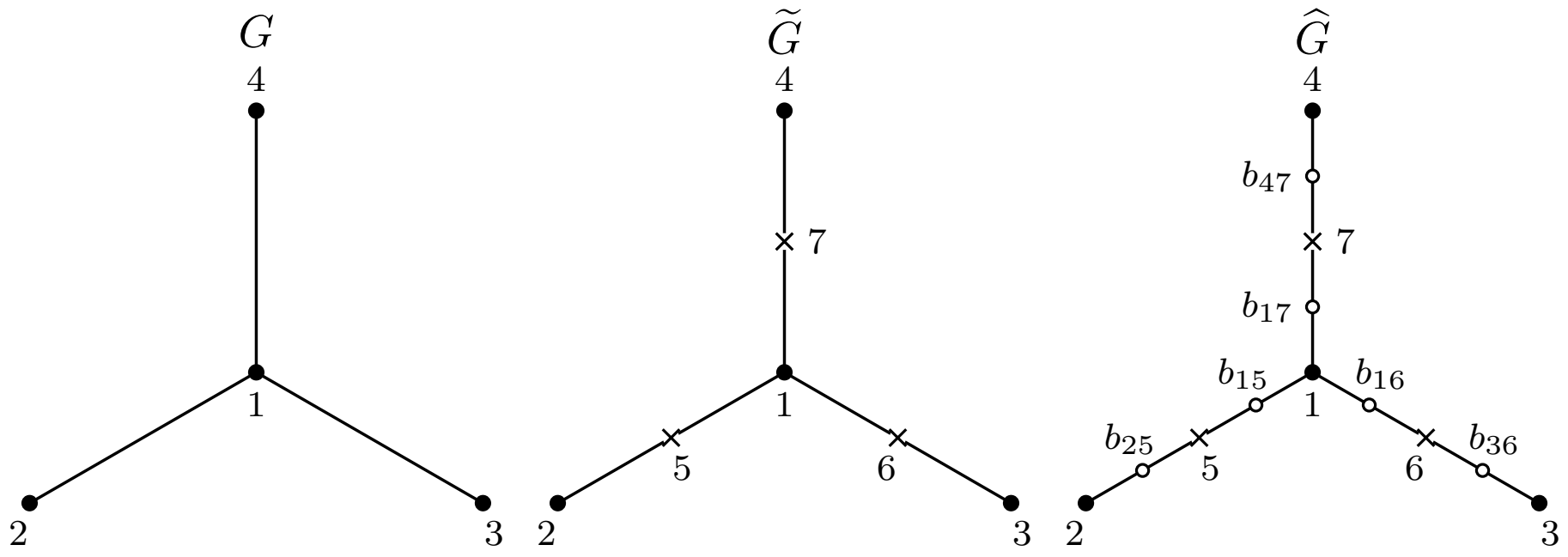

\centering
\SecFourStarGraphs
\caption{The four-site star $G$, its extended graph $\tG$ with seven vertices, and its double extension $\hG$ with thirteen vertices. In $\hG$, each hollow circle marks the auxiliary vertex $b_{ij}$ inserted on the edge $i$--$j$ of $\tG$.}
\label{fig:physical-star-extensions}
\end{figure}

\begin{figure}[!htbp]
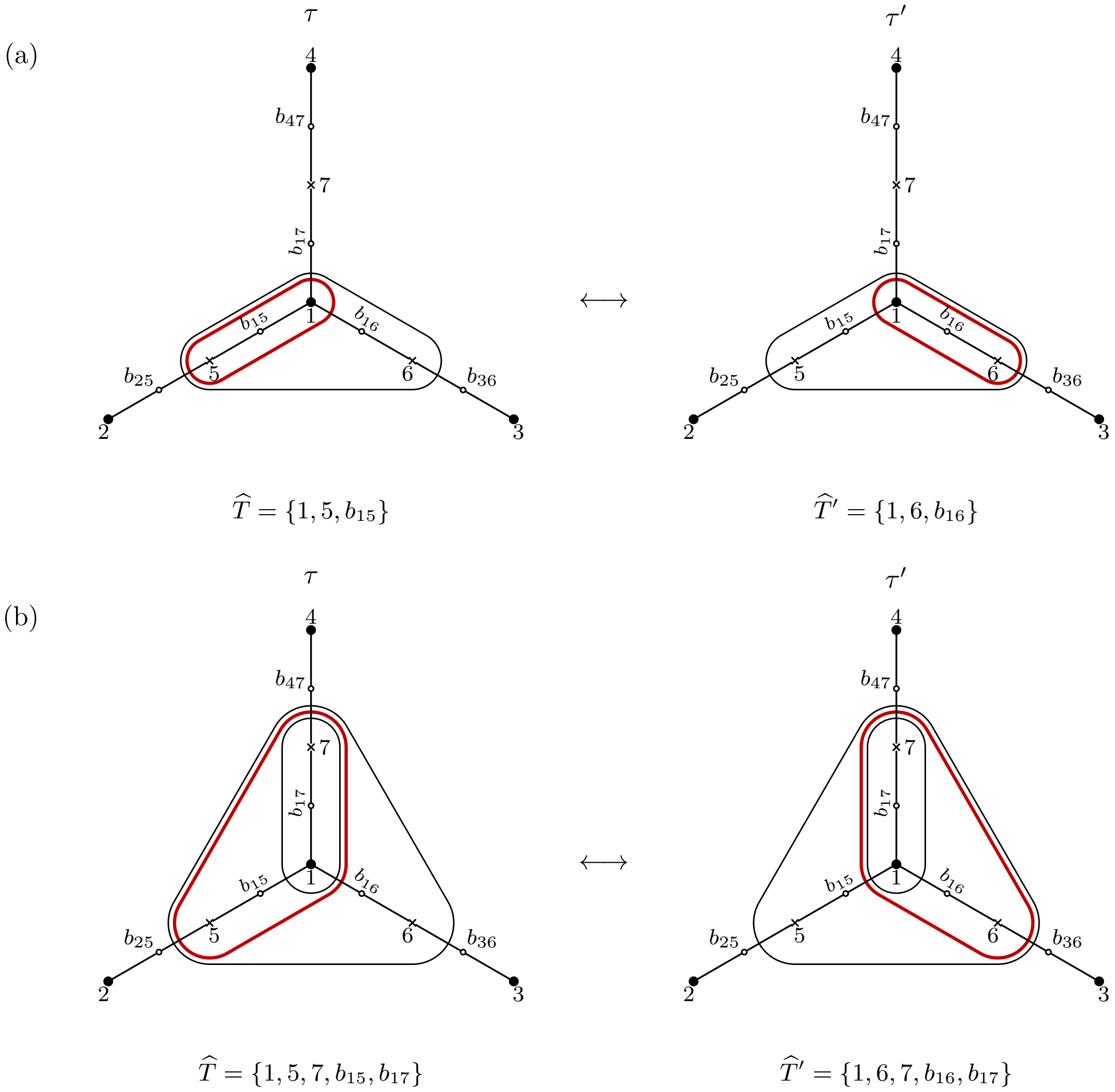

\centering
\SecFourStarTubings
\caption{Two mutations belonging to different classes. Each diagram shows a maximal \uu-tubing of $\hG$, with frozen tubes and mutable tubes irrelevant to the mutation omitted. The thick red contour marks the exchanged \uu-tube. Class (a) has only $r=0$ remainders. In class (b), the two remainders share the $r=1$ component $\{7,b_{17}\}$.}
\label{fig:physical-star-tubings}
\end{figure}

For the four-site star in Fig.~\ref{fig:physical-star-extensions}, the seven XY singlet facets select a five-dimensional face $\mathcal P_G$ of the twelve-dimensional $\operatorname{Asso}(\hG)$. Including the frozen root variable gives eight frozen and five mutable variables in each cluster.
There are two different classes of exchange relations in $\mathcal{A}_{\hG}^{\mathcal F}$, as shown in Fig.~\ref{fig:physical-star-tubings}. Class (a), which is similar to the chain graph case, consists of exchange relations that do not involve branches, {{\it i.e.}} $(\hT\cap\hT^\prime)\setminus\widehat p=\emptyset$ in~\eqref{eq:lptree}, while class (b) involves mutating one \uu-tube to another that intersects on branches. In each pair of maximal \uu-tubings, the thick red contours mark the exchanged \uu-tubes $\hT$ and $\hT^\prime$. In Fig.~\ref{fig:physical-star-tubings}, we omit the frozen tubes and the mutable tubes irrelevant to the mutation. We will now show an example for both types of mutation and how they map to the tube identity \eqref{eq:quaH}.

\paragraph{Class (a):} Let us consider $\tT=\{1,5\}$ and $\tT^\prime=\{1,6\}$. Since $\widehat{p}=\{1\}=\hT\cap\hT^\prime$, the exchange involves only the lifts, as in the chain case:
\begin{equation}
 \hO_{\widehat{15}}\hO_{\widehat{16}}
 =\hO_{1}\hO_{\widehat{156}}
  +\hO_{5}\hO_{6}\,.
 \label{eq:physical-star-r0-lp-exchange}
\end{equation}
Under~\eqref{eq:general-correspondence-map}, this becomes the quadratic relation~\eqref{eq:quaH} for $\tH_{\tT}$ and $\tH_{\tT^\prime}$:
\begin{equation}
    \tH_{15}\tH_{16}=\tH_{1}\tH_{156}+\tH_{5}\tH_{6}\,,
\end{equation}
which can be translated to
\begin{equation}
\begin{aligned}
    &(X_1-Y_{12}+Y_{13}+Y_{14})(X_1+Y_{12}-Y_{13}+Y_{14})\\
    =&(X_1+Y_{12}+Y_{13}+Y_{14})(X_1-Y_{12}-Y_{13}+Y_{14})+(-2Y_{12})(-2Y_{13})\,.
\end{aligned}
\end{equation}

\begin{figure}[htbp]
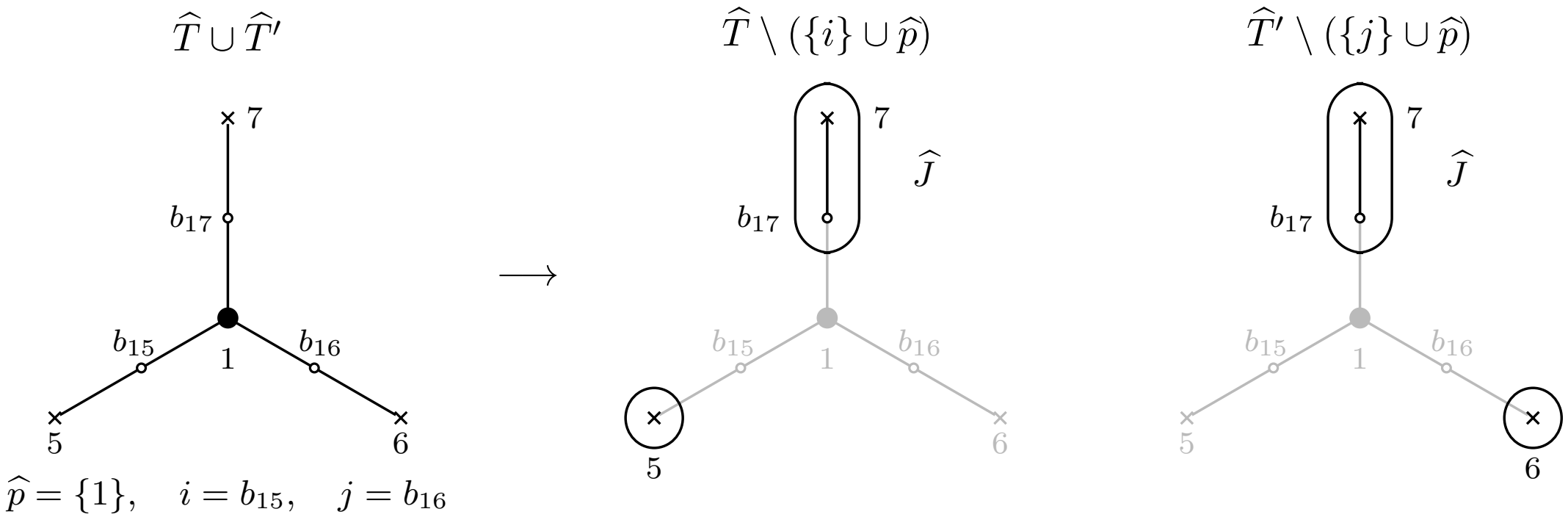

\centering
\SecFourStarRemainders
\caption{The internal path and remainder for~\eqref{eq:physical-star-local-port}.
In the left panel, the enlarged dot marks $\widehat p=\{1\}$, while $i=b_{15}$ and $j=b_{16}$ are the excluded endpoints.
Deleting $\widehat p$ and the corresponding endpoint from each \uu-tube gives the two right panels.
Each contains a singlet and the same common off-path component $\widehat J=\{7,b_{17}\}$.
In each right panel, the surviving vertices and edges appear in black against a faded copy of $\widehat T\cup\widehat T^\prime$.}
\label{fig:physical-star-remainders}
\end{figure}

\paragraph{Class (b):} Let us now consider the \bb-tubes
\begin{equation}
 \tT=\{1,5,7\},\qquad \tT^\prime=\{1,6,7\}\,,
 \label{eq:physical-star-pair}
\end{equation}
with lifts $\hT=\{1,5,7,b_{15},b_{17}\}$ and $\hT^\prime=\{1,6,7,b_{16},b_{17}\}$. They share a branch of the graph. In the left lifted \uu-tubing of Fig.~\ref{fig:physical-star-tubings}(b), the common \uu-tubes $\widehat{\{1,7\}}$ and $\{5\}$ cover $\hT$ except for $i=b_{15}$. In the right lifted \uu-tubing, $\widehat{\{1,7\}}$ and $\{6\}$ cover $\hT^\prime$ except for $j=b_{16}$. These are the vertices associated with the exchanged \uu-tubes under the bijection $\phi_\tau$. The internal path is $\widehat p=\{1\}$, excluding the endpoints $i=b_{15}$ and $j=b_{16}$. The remainder and the common off-path part in~\eqref{eq:lptree} are
\begin{equation}
 \begin{gathered}
 \widehat T\setminus(\{i\}\cup\widehat T^\prime)=\{5\},\qquad
 \widehat T^\prime\setminus(\{j\}\cup\widehat T)=\{6\},\\
 \widehat J=(\widehat T\cap\widehat T^\prime)\setminus\widehat p=\{7,b_{17}\}.
 \end{gathered}
 \label{eq:physical-star-remainders}
\end{equation}
The common off-path part $\{7,b_{17}\}$ has one auxiliary vertex as its leaf, resulting in an $r=1$ \uu-tube in~\eqref{eq:general-correspondence-map}. Applying~\eqref{eq:lptree} to the tubes in Fig.~\ref{fig:physical-star-remainders} gives
\begin{equation}
 \begin{split}
 \hO_{\widehat{157}}\hO_{\widehat{167}}
 ={}&\hO_{\widehat{17}}\hO_{\widehat{1567}}+\hO_{5}\hO_{6}\bigl(\hO_{7,b_{17}}\bigr)^2,
 \end{split}
 \label{eq:physical-star-lp-exchange}
\end{equation}
Since $\widetilde J=\widehat J\cap V_{\tG}$ is the singlet $\{7\}$, the $r=1$ assignment gives
\begin{equation}
 \Phi(\hO_{7,b_{17}})=-1,
 \qquad \bigl[\Phi(\hO_{7,b_{17}})\bigr]^2=1,
 \label{eq:physical-star-local-port}
\end{equation}
while the remaining variables all correspond to the $r=0$ case, and therefore the exchange becomes the quadratic relation~\eqref{eq:quaH} for this pair of \bb-tubes.
\begin{equation}
 \tH_{157}\tH_{167}
 =\tH_{17}\tH_{1567}+\tH_{5}\tH_{6},
 \label{eq:physical-star-exchange}
\end{equation}
which can be written in terms of energy variables
\begin{equation}
\begin{aligned}
    &(X_1-Y_{12}+Y_{13}-Y_{14})(X_1+Y_{12}-Y_{13}-Y_{14})\\
    =&(X_1+Y_{12}+Y_{13}-Y_{14})(X_1-Y_{12}-Y_{13}-Y_{14})+(-2Y_{12})(-2Y_{13})\,.
\end{aligned}
\end{equation}

This example shows a general feature of branching trees: each component of $(\hT\cap\hT^\prime)\setminus\widehat p$ contributes a squared $r=1$ factor in the tree graph exchange relation~\eqref{eq:lptree}. By~\eqref{eq:general-correspondence-map} it is mapped to $\pm1$ and its square is just $1$. Then all exchange relations~\eqref{eq:lptree} reduce to the quadratic relations~\eqref{eq:quaH} among symbol letters. For a tree graph, each common off-path component can attach to $\widehat p$ through at most one boundary auxiliary vertex, {{\it i.e.}} $r\leq 1$. Otherwise, the original graph would contain a cycle. 

\subsubsection{Two-Site Bubble}\label{sec:bub}
\begin{figure}[htbp]
 \centering
 \input{figures/bubble_graphs}
 \caption{The two-site bubble $G$, its extended graph $\widetilde G$, and its double extension $\widehat G$. Solid vertices denote physical sites, crosses denote edge vertices, and hollow vertices denote auxiliary points.}
 \label{fig:bubble-extensions}
\end{figure}
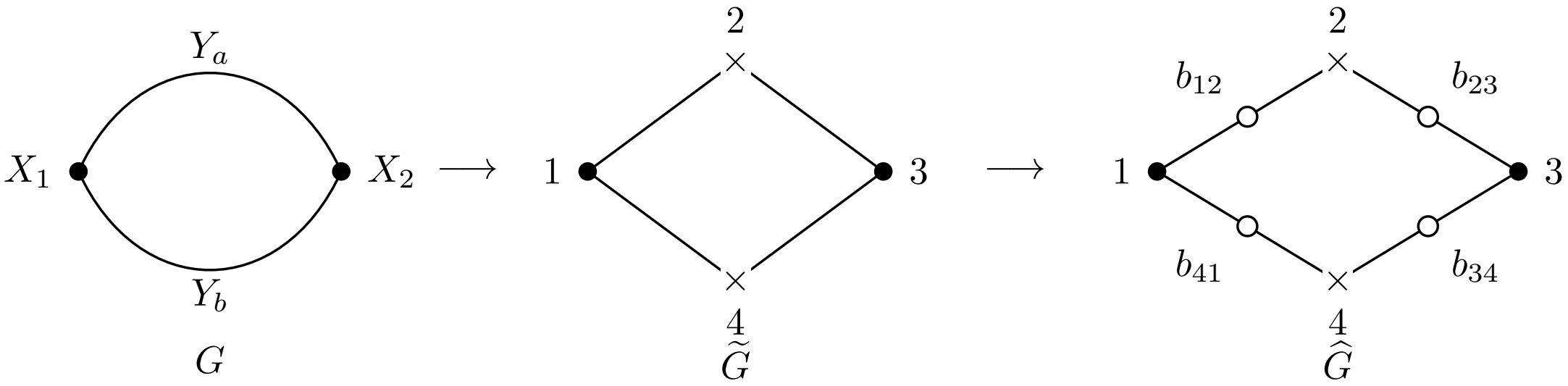

\begin{figure}[htbp]
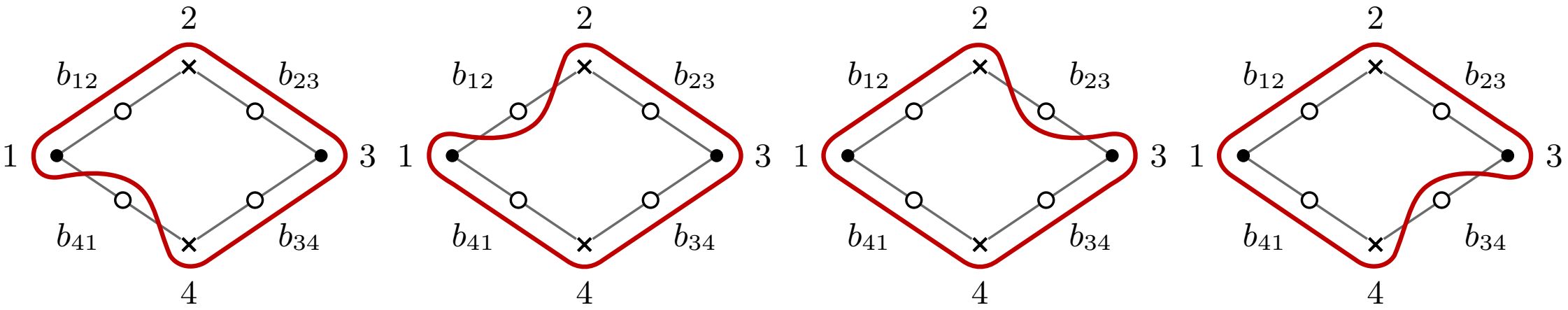

    \centering
    \CutCycle{7}
    \CutCycle{1}
    \CutCycle{3}
    \CutCycle{5}
    \caption{Four incompatible spanning paths giving the same total energy letter.}
    \label{fig:sppath}
\end{figure}

Finally, let us consider the simplest example with a loop, the two-site bubble in Fig.~\ref{fig:bubble-extensions}. For loop diagrams in general, the cluster variable $O_{\hT}$ will be mapped to $0$ if $\hT$ contains cycles according to~\eqref{eq:general-correspondence-map}, and, thus, two different \uu-tubes can have the same kinematic image, even though they are incompatible. Moreover, the exchange relations~\eqref{eq:graph-lp-exchange} will give the linear relation~\eqref{eq:add} when $\widehat{U}=\hT\cup\hT^{\prime}$ contains exactly one cycle. These features, that appear also in the $B_{2n-1}$ cluster algebra for the $n$-gon diagram \cite{Paranjape:2026htn}, can be seen already from the two-site bubble.  
Let us label the graph $\widetilde G$ cyclically by $1-2-3-4-1$. Vertices $1,3$ are the $X$ vertices, and $2,4$ are the edge vertices $y_a,y_b$. Subdividing each edge $\{i,j\}$ inserts $b_{ij}$ and produces the double extension $\hG$. 
The singlet embedding matrix for the double extended graph $\hG=C_8$~\eqref{eq:d-kinematic-matrix} reads
\begin{equation}
\def\z{0}
\mathfrak{Y}^{\Phi}=\begin{pmatrix}
      \tH_1 & \z & \z & \z & -1 & \z & \z & -1 \\
      \z & \tH_2 & \z & \z & -1 & -1 & \z & \z \\
      \z & \z & \tH_3 & \z & \z & -1 & -1 & \z \\
      \z & \z & \z & \tH_4 & \z & \z & -1 & -1 \\
      -1 & -1 & \z & \z & \z & \z & \z & \z \\
      \z & -1 & -1 & \z & \z & \z & \z & \z \\
      \z & \z & -1 & -1 & \z & \z & \z & \z \\
      -1 & \z & \z & -1 & \z & \z & \z & \z
    \end{pmatrix}    .
\end{equation}
Unlike tree graphs, the matrix has a non-zero null vector $(0,0,0,0,1,-1,1,-1)^{\mathsf T}$. Therefore, the root variable $O_{\hG}$ is mapped to zero
\begin{equation}
    \Phi(O_{\hG})=\mathrm{det}\mathfrak{Y}^{\Phi}=0\,.
\end{equation}
In fact, the total energy variable comes from the spanning paths of $\tG$. As shown in Fig.~\ref{fig:sppath}, these are the 4 different paths obtained from $\hG$ by removing one of the auxiliary vertices $b_e$. From~\eqref{eq:PhiOdet}, their images are identical
\begin{equation}
    \Phi(O_{\hG\setminus b_e})=-\tH_{1234}=-(X_1+X_2),\quad \forall b_e\,.
\end{equation}

This example shows an important feature in loop diagrams: two different \uu-tubes can have the same kinematic image, even though they are incompatible. A similar feature occurs in the $B$-type cluster algebra of the $n$-gon wavefunction~\cite{Paranjape:2026htn}. We leave a detailed comparison between these two approaches in Appendix~\ref{app:ngon-btype}.

\begin{figure}[!htbp]
 \centering
 \input{figures/bubble_tree_flip}
 \caption{The bubble mutation with acyclic union. The red contours enclose $\widehat T=\{1,b_{12},2\}$ and $\widehat T'=\{2,b_{23},3\}$. In the right panel the dashed contour encloses $\widehat T\cup\widehat T'=\widehat{123}$, and the blue edges trace the path $b_{12}-2-b_{23}$.}
 \label{fig:bubble-acyclic-flip}
\end{figure}
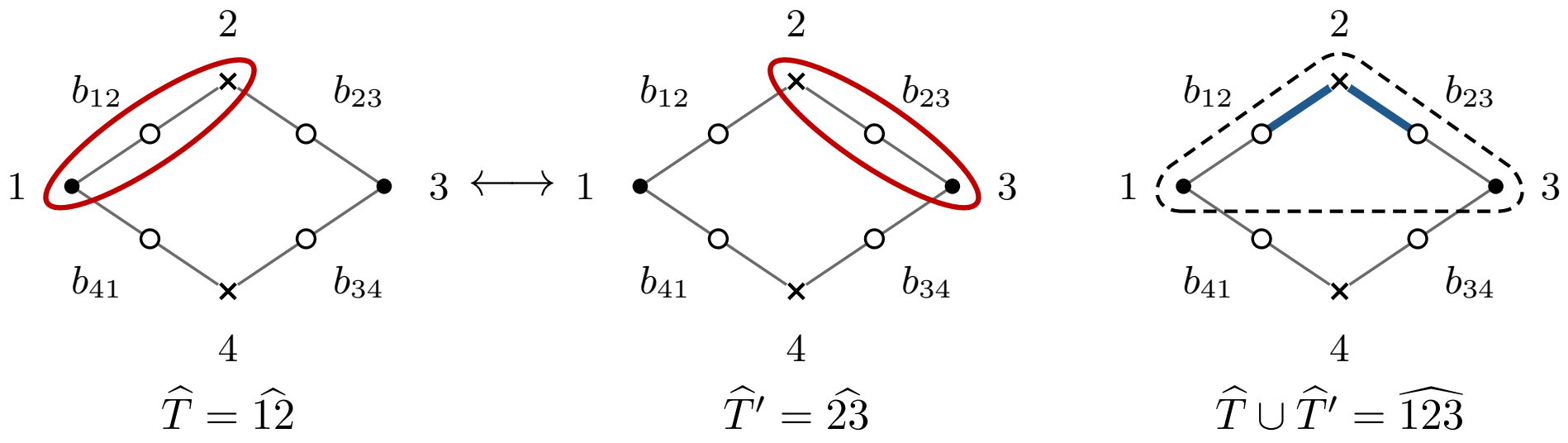

As for the four-site star graph, for this bubble example we identify two classes of mutations in $\mathcal{A}_{\hG}^{\mathcal{F}}$, depending on whether the union of the exchanged tubes $\widehat U=\hT\cup \hT^\prime$ is acyclic or not. The first case, class (a), reduces to the chain graph case; the second, class (b), reduces to squares of the linear relations \eqref{eq:add}. We give an example for each. 
\paragraph{Class (a):}
For the case in which $\widehat U=\hT\cup \hT^\prime$ is acyclic, consider a mutation from $\widehat T=\{1,b_{12},2\}$ to $\widehat T'=\{2,b_{23},3\}$ in Fig.~\ref{fig:bubble-acyclic-flip}. Their associated vertices are $i=\phi_{\tau}(\widehat T)=b_{12}$ and $j=\phi_{\tau'}(\widehat T')=b_{23}$. The unique path from $i$ to $j$ whose internal vertices lie in $\widehat T\cap\widehat T'=\{2\}$ is shown in blue in the right panel of the figure. Equation~\eqref{eq:graph-lp-exchange} gives
\begin{equation}
\hO_{1b_{12}2}\hO_{2b_{23}3}=\hO_{1b_{12}2b_{23}3}\hO_{2}+\hO_{1}\hO_{3},
\end{equation}
Every \textit{u}-tube in this relation is acyclic and has $r=0$, which implies
\begin{equation}
\begin{aligned}
&\Phi(\hO_{1})=\tH_{1}=X_1+Y_{12}+Y_{21},\;\Phi(\hO_{2})=\tH_{2}={-}2Y_{12},\;\Phi(\hO_{3})=\tH_{3}=X_2+Y_{12}+Y_{21},\\
    &\Phi(\hO_{1b_{12}2})=-\tH_{12}=-(X_1-Y_{12}+Y_{21}),\;\Phi(\hO_{2b_{23}3})={-}\tH_{23}=-(X_2-Y_{12}+Y_{21}),\\
&\Phi(\hO_{1b_{12}2b_{23}3})=\tH_{123}=X_{1}{+}X_2{+}2Y_{21}.
\end{aligned}
\end{equation}
Thus~\eqref{eq:general-correspondence-map} gives the quadratic letter identity~\eqref{eq:quaH},
\begin{equation}
    \widetilde H_{12}\widetilde H_{23}=\widetilde H_{123}\widetilde H_2+\widetilde H_1\widetilde H_3\,.
\end{equation}

\paragraph{Class (b):}
For a union $\widehat U$ with cycles, for example, take $\widehat T=\{1,b_{12},2,b_{23},3,b_{34},4\}$ and $\widehat T'=\{2,b_{23},3,b_{34},4,b_{41},1\}$. The associated vertices are $i=b_{12}$ and $j=b_{41}$. Fig.~\ref{fig:bubble-cyclic-flip} shows both paths from $i$ to $j$. Their internal vertices are $1$ on the short path and $2,b_{23},3,b_{34},4$ on the long path. The exchange relation~\eqref{eq:graph-lp-exchange} gives
\begin{equation}
\hO_{\widehat T}\hO_{\widehat T'}=\hO_{1,b_{12},2,b_{23},3,b_{34},4,b_{41}}\hO_{1,2,b_{23},3,b_{34},4}
+\left(\hO_{1}+\hO_{2,b_{23},3,b_{34},4}\right)^2,  
\end{equation}
Both exchanged tubes are spanning paths whose images are identical
\begin{equation}
\Phi(\hO_{\tT})=\Phi(\hO_{\tT^\prime})=-\widetilde H_{1234}=-(X_1+X_2).
 \label{eq:bubble-spanning-paths}
\end{equation}
Thus the exchange becomes the square of the union identity~\eqref{eq:add},
\begin{equation}
    \widetilde H_{1234}^2=\left(\widetilde H_1+\widetilde H_{234}\right)^2\,.
\end{equation}
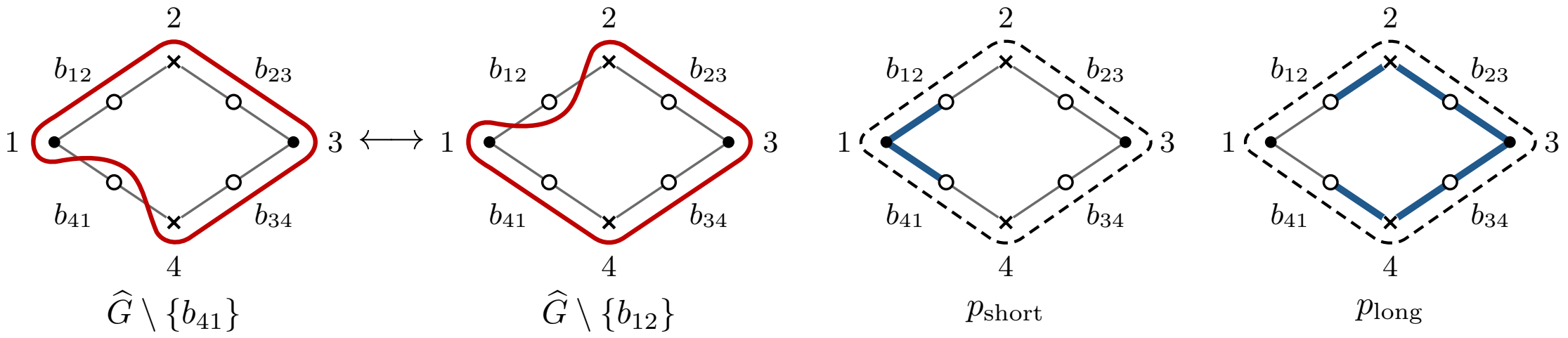
\begin{figure}[!htbp]
 \centering
 \input{figures/bubble_cycle_flip}
 \caption{The bubble mutation with cyclic union. The red contours enclose the spanning tubes that omit $b_{41}$ and $b_{12}$, respectively. In both path panels the dashed contour encloses $\widehat T\cup\widehat T'=\widehat G$. The blue edges trace $p_{\rm short}$ through $1$ and $p_{\rm long}$ around the other side of the cycle. Removing the vertices of each path from either exchanged tube leaves $\widehat{234}$ and $\{1\}$, respectively, giving the path sum $O_{\widehat{234}}+O_1$.}
 \label{fig:bubble-cyclic-flip}
\end{figure}
For a general mutation whose union $\widehat U=\widehat T\cup\widehat T'$ is acyclic, the unique-path exchange relation reduces to~\eqref{eq:quaH} as in the tree graph case. If $\widehat U$ contains one cycle and the associated vertices $i,j$ lie in that cycle, the exchange gives the square of an additive relation. Unions with more than one cycle give the trivial identity $0=0$. We leave a detailed discussion in Appendix~\ref{app:embedding-proof}.

Before proceeding, we briefly comment on the comparison between mutable rank and kinematic degrees of freedom. At fixed $n$, if adding an internal edge $e=\{u,v\}$ encloses a loop on $G$, {\it i.e.}, raises the loop order and the number of independent energies by one, then the mutable rank increases by two. The edge we add in $\hG$ is $u-b_u-y_e-b_v-v$, including two mutable vertices $b_u,b_v$. However, the \uu-tubes involving these vertices can have dependent or identical images. The LP structure contains their individual \uu-tube labels and mutations.

\section{Conclusions and Outlook}
In this work, we explored the mathematical structure underlying the symbol alphabet of wavefunction coefficients for conformally coupled scalars in FRW spacetime. For any wavefunction coefficient, the alphabet admits a natural combinatorial description in terms of \bb-tubes on the extended graph. By lifting \bb-tubes and maximal \bb-tubings to the double extended graph, we established a correspondence between maximal \bb-tubings and the vertices of a $(2n+2L-3)$-dimensional face of the graph associahedron associated with the double extended graph where all XY singlet facets meet, {{\it i.e.}} the graph associahedron of the line graph $\operatorname{Asso}(\mathcal{L}(\tG))$. Seeking the algebraic structure underlying this polytope led us to relate the symbol alphabet to a graph Laurent Phenomenon (LP) algebra, which has rank $2n+2L-3$ for a general $n$-site $L$-loop graph. This structure gives an algebraic interpretation of total compatibility in cosmological symbols as total \emph{LP-cluster} compatibility: all letters in each symbol word must belong to a common LP-algebra cluster.

This work opens several directions for further study. First of all,  Laurent phenomenon algebras could shed new light on the geometric structures underlying wavefunction coefficients. Moreover, it would be interesting to investigate the LP structure underlying the symbol alphabet of the corresponding cosmological correlator, whose alphabet is a strictly smaller subset of the wavefunction alphabet~\cite{Chowdhury:2026dwm}. Furthermore, when considering a theory for massive scalar exchange with conformally coupled external states in de Sitter space, the differential equation~\cite {Baumann:2026atn} implies the physical symbol alphabet still corresponds to tubes on the extended graph, including the $-2Y_e$ letters which are absent in the conformal scalar exchange, which can be embedded into the same LP algebra. However, an understanding of the total compatibility for the massive case is still missing. It is also interesting to study the symbol alphabet and cluster algebra structure for spinning fields.

At the function level, a natural goal is to construct a space of functions in which total compatibility is manifest and whose elements serve as building blocks for both wavefunctions and correlators, as quadrangular polylogarithms do for chain and polygon graphs. By analogy with the chain and polygon cases, the first step would be to investigate suitable cross-ratios for graph LP algebras, including analogues of $\mathcal{X}$ coordinates and \uu-variables~\cite{He:2020BinaryGeometry}.

Our finding also opens some deeper questions beyond cosmology. Laurent phenomenon algebras are natural generalisations of cluster algebras. It would be interesting to investigate whether LP algebras can be applied to quantities in the realm of scattering amplitudes \cite{Carrolo:2025agz,Carrolo:2026qpu,Kaufman:2026zrn,Brandhuber:2021bsf,Brandhuber:2022enp,Chen:2022nei,Cao:2022vou,Chen:2023ekh,Chen:2024gkj,MacDonald:2026kvs}. Such findings would suggest that the structures we see behind the calculations must be related to positivity -- a key property shared by LP and cluster algebras -- in a way that has been, so far, only partially understood \cite{Yang:2022gko,Even-Zohar:2024nvw,Even-Zohar:2025ngd,Hollering:2026rlv,Mazzucchelli:2026joc,williams2026signedseedsggradingscluster}.

\section*{Acknowledgments}
This work was supported in part by the Deutsche Forschungsgemeinschaft (DFG, German Research Foundation) Projektnummer 508889767/FOR5582 ``Modern Foundations of Scattering Amplitudes'' (LF, Y-QZ).
We would like to thank the Pollica Physics Centre for hospitality in the period when this work was completed. 

OpenAI's Astra 6 was used to identify the correct embedding map and signs for $r=1$ in \eqref{eq:general-correspondence-map}. Astra 6,6.2 and 6.3 also helped with figures, language editing, auxiliary files and the website. Astra 6 and Anthropic's Claude Opus together identified an equivalent construction of the LP algebra on the line graph, as explained in Sec \ref{sec:physical-realization}. The authors reviewed and revised all AI-assisted material and take full responsibility for the content.

\appendix
\section{Formal Review of Laurent Phenomenon Algebras}\label{app: LP definitions}
In this appendix, we give in \ref{app:generaldefinitonsoflp} the general definition of Laurent Phenomenon algebras \cite{Lam:2012LP}, and, in \ref{app:graph-lp}, the definition of graph LP algebras and frozen graph LP algebras for undirected graphs \cite{Lam:2012LinearLP}. Finally, we show that, in the latter case, the mutation relations described in \cite{Lam:2012LinearLP} reduce to \eqref{eq:graph-lp-exchange} for general undirected graphs. 

\subsection{Definition of Laurent Phenomenon Algebra}\label{app:generaldefinitonsoflp}
A \textit{seed} $(\mathbf{x},\mathbf{F})$ is a set of $n$ \textit{cluster variables} $\mathbf{x}=(x_1,\dots,x_n)$ equipped with $n$ irreducible \textit{exchange polynomials} $\mathbf{F}=(F_1,\dots,F_n)$ such that $F_i$ does not depend on $x_i$ and is not divisible by any $x\in\mathbf{x}$. The exchange polynomials generically admit coefficients in a ring $R$, such as $\mathbb{Z}[A_1,\dots,A_r]$, the ring of polynomials with integer coefficients in a generic collection of variables $(A_1,\dots,A_r)$.  

For each seed it is possible to define uniquely the set of \textit{exchange Laurent polynomials} $\hat{\mathbf{F}}$, $\hat{F}_j=x_1^{a_1}\dots \hat{x}_j\dots x_n^{a_n}F_j$ where the non-positive integer exponents $a_i$ are determined such that $\hat{F_i}(x_j\to F_j/{x})$ is a Laurent polynomial in $\mathbf{x}$ and it is not divisible by $F_j$.

A \textit{mutation in the direction of $x_i$} gives a mutated seed ($\mathbf{x}^\prime$,$\mathbf{F}^\prime$) where:
\begin{enumerate}
    \item $x_i$ is replaced by $x_i^\prime=\frac{\hat{F}_i}{x_i}$,
    \item $F_i^\prime=F_i$,
    \item if $F_j$ does not depend on $x_i$, $F_j^\prime$ is any polynomial proportional to $F_j$ by an invertible element of the coefficient ring,
    \item If $F_j$ depends on $x_i$, we have
    \begin{equation}\label{eq: mutation of exchange polynomial}
        F_j'=M\frac{F_j\left(x_i\to \frac{\hat{F_i}(x_j\to0)}{x_i'}\right)}{\mathrm{gcd}\left(F_j\left(x_i\to \frac{\hat{F_i}(x_j\to0)}{x_i'}\right),\left. F_i\right(x_j\to 0)\right)},    
    \end{equation}
    where $M$ is a Laurent monomial in the variables that are not mutated such that $F'_j$ is a polynomial that does not depend on $x_j$ and is not divisible by any other variable. 
    Since, by construction, $M$ is defined up to invertible elements in the coefficient ring, the exchange polynomial $F_j'$ is not uniquely defined.
\end{enumerate}   
A Laurent Phenomenon (LP) algebra is the subring of rational functions with coefficients in $R$ generated by all variables in any seed in a collection of seeds $\{(\mathbf{x},\mathbf{F})\}$ related by mutations. See Section 2.2 of \cite{Lam:2012LP} and the website \href{https://yao-qizhang.github.io/LP_algebra/}{LPalgebra} for examples.

\subsection{Definition of Graph Laurent Phenomenon Algebra}\label{app:graph-lp}
We restrict the definition of graph LP algebras to undirected graphs. The original definition \cite{Lam:2012LinearLP} considers generic directed graphs. Let $\Gamma$ be an undirected graph with $N$ vertices. The graph LP algebra $\mathcal{A}_\Gamma$ is the LP algebra generated by the seed $\{Z_1,\dots,Z_N\}$ and the linear exchange polynomials $F_i=A_i+\sum_{i-j}Z_j$, where $A_i$ is a coefficient. $\mathcal{A}_\Gamma$ is a finite LP algebra of rank $N$, whose variables and clusters are related to the \uu-tubings of $\Gamma$. Precisely,
\begin{itemize}
    \item The set of cluster variables comprises the vertex variables $\{Z_1,\dots,Z_N\}$ and of variables that can be associated with a \uu-tube $T$ on $\Gamma$. We denote such variables $O_T$. In particular, $O_i$ is not equal to $Z_i$.
    \item Clusters are collections of $k$ vertex variables $\{Z_{i_1},Z_{i_2},\dots Z_{i_k} \}$ and $N-k$ tube variables $\{O_{T_{i_{k+1}}},O_{T_{i_{k+2}}},\dots,O_{T_{i_{N}}}\}$ such that $\{T_{i_{k+1}},T_{i_{k+2}},\dots,T_{i_{N}}\}$ is a partial \uu-tubing on $\Gamma$ that does not contain tubes with vertices $\{{i_1},\dots {i_k}\}$ in its elements. If $k=0$, a cluster reduces to $N$ tube variables $\{O_{T_1},O_{T_2},\dots,O_{T_N}\}$ such that $\{T_1,T_2,\dots,T_N\}$ is a maximal \uu-tubing of $\Gamma$.
\end{itemize}

For example, consider the $\mathcal{A}_{\Gamma_{\text{DS}}}$, with $\Gamma_{\text{DS}}$ the double star graph in Fig.~\ref{fig:LP_example}. The seed is
\begin{equation}
    \{Z_1,Z_2,Z_3,Z_4,Z_5,Z_6\}
\end{equation}
with linear exchange polynomials 
\begin{equation}\label{eq:LP_example_exchange}
    \{{A_1+Z_2,A_2+Z_1+Z_3+Z_5,A_3+Z_2+Z_4+Z_6, A_4+Z_3,A_5+Z_2, A_6+Z_3}\}    
\end{equation}
A mutation in the direction of $Z_2$ changes the cluster to
\begin{equation}
    \left\{{Z_1},O_2=\frac{A_2+Z_1+Z_3+Z_5}{Z_2},Z_3,Z_4,Z_5,Z_6\right\},
\end{equation}
with exchange polynomials mutating according to rules (2)-(4) to
\begin{equation}
\begin{aligned}
\{O_2 A_1 + A_2 + Z_3 + Z_5, A_2 + Z_1 + Z_3 + Z_5, & O_2(A_3 + Z_4 + Z_6) + A_2 + Z_1 + Z_5, A_4 + Z_3,\\
&O_2 A_5 + A_2 + Z_1 + Z_3, A_6 + Z_3\},
\end{aligned}
\end{equation}
The exchange graph of the unfrozen graph LP algebra $\mathcal{A}_{\Gamma_{\text{DS}}}$ is the vertex-edge graph of the design graph associahedron~\cite{MANNEVILLE201736}, or the so-called graph cubeahedron~\cite{Devadoss2010DeformationsOB}.

The frozen graph LP algebra $\mathcal{A}_\Gamma^\prime$ is the subalgebra of $\mathcal{A}_\Gamma$ generated only by clusters with no vertex variables $Z_i$, {\it i.e.} those clusters which are one-to-one with the maximal \uu-tubings of $\Gamma$. The seeds of this algebra are closed under mutations if the variable $O_\Gamma$ is never mutated. Thus, it has $N-1$ mutable variables, and we say $O_\Gamma$ is frozen.

Exchange relations inside a generic frozen LP algebra can be understood without referring explicitly to exchange polynomials \cite{Lam:2012LinearLP}. Let us consider a mutation in the direction of a generic variable $O_T$ in the cluster $\{O_{T_1},\dots,O_{T_N}\}$. Let $i=\phi_\tau(T)$ be the vertex of $\Gamma$ associated with the tube $T$ in the maximal \uu-tubing $\tau=\{T_1,\dots,T_N\}$ via the bijection map defined in Section \ref{sec: tubes and Tubings}. Let $U$ be the smallest tube in $\tau$ that strictly contains $T$, and set $j=\phi_\tau(U)$. A mutation in direction of $O_{T}$ exchanges it with $O_{T^\prime}$, with $T^\prime=(U\backslash i)\oplus j$, where, for any set of vertices $S$ and a vertex $k$, $S\oplus k$ is the connected component of $S\cup k$ that contains $k$. This is the explicit construction of $T^\prime$ we have mentioned in Section \ref{sec:graph-lp}. Another operation we will need to write down the exchange is $\ominus$, defined from $\oplus$ as $S\ominus k=(S\cup k)\setminus(S \oplus k)$.

Now, let $R=U\backslash\{i,j\}$. We have that $T=R\oplus i$ and $T'=R\oplus j$. Lam and Pylyavskyy showed that the exchange relation for $O_T$ and $O_{T^\prime}$ in the graph LP algebra associated to a generic directed graph is

\begin{equation}\label{eq:origlpmut}
    O_{R\oplus i}O_{R\oplus j}=\frac{O_{R\cup ij}O_R+P_R^{i,j}P_R^{j,i}}{O_{R\ominus i}O_{R\ominus j}},
\end{equation}
where 
\begin{equation}\label{eq:pathpoly}
    P_R^{i,j}=\sum_{p:\,i\;\to_R\; j}O_{R\backslash p},    
\end{equation}
that is the sum of variables $O_{R\backslash p}$ associated with all simple paths from $i$ to $j$ inside $R$.

We now show that for an undirected graph this formula is equivalent to \eqref{eq:graph-lp-exchange}. For an undirected graph, $P_R^{i,j}=P_{R}^{j,i}$ and 
\begin{equation}\label{eq: LP mutation from paper}
P^{i,j}_R=P^{j,i}_R=\sum_{p:\,i\;\to_R\; j}O_{R\backslash p}
\end{equation}
The maximal tubes contained in $U$ are the connected components of $U\setminus\{j\}$, one of which is $T$. Every other component remains connected to $j$ after $i\in T$ is removed and is therefore contained in $T'$. Hence $T\cup T'=U$. Then, the set $R$ is naturally composed of three disjoint subsets, as shown in Fig. \ref{fig:lpg}
\begin{itemize}
    \item The elements of $T\backslash i$ that are not in $T^\prime$, $L_i=T\backslash(T^\prime\cup i)$;
    \item The elements of $T^\prime\backslash j$ that are not in $T$, $L_j=T^\prime\backslash (T\cup j)$;
    \item The elements of $T\backslash i$ that are also in $T^\prime\backslash j$, $T\cap T^\prime$. 
\end{itemize}

The last component can be separated into two other parts, the elements of  $T\cap T^\prime$ inside a certain path $p_k\in\mathcal{P}_{i,j}$ which will be removed from $R$, and the elements outside all paths $p_k$ which gives $O_{(T\cap T^\prime)\setminus p}$. Therefore, the following identifications hold
\begin{equation}
    \begin{aligned}
        &O_{R\oplus i}=O_T, && O_{R\oplus j}=O_{T^\prime},\\
        &O_{R\ominus i}=O_{T^\prime\backslash (T \cup j)}, && O_{R\ominus j}=O_{T\backslash (T^\prime\cup i)},\\
        &O_{R\cup i\cup j}=O_{T\cup T^\prime}, && O_R=O_{T\backslash (T^\prime\cup i)}O_{T^\prime\backslash (T\cup j)}O_{T\cap T^\prime},\\
    &P_{R}^{i,j}=P_{R}^{j,i}=\sum_{p:\,i\;\to_R\; j}O_{R\backslash p}=O_{T\backslash (T^\prime \cup i)}O_{T^\prime\backslash (T\cup j)}&&\!\!\!\!\!\!\!\!\sum_{p:\,i\;\to_R\; j}O_{(T\cap T^\prime)\backslash p}
    \end{aligned}
\end{equation}
Due to the simplicity of the paths $p$, $O_{R\setminus p}$ in~\eqref{eq:pathpoly} is factorised into three pieces, including the ones appearing in the denominator $O_{R\ominus i}$ and $O_{R\ominus j}$. After cancelling out the denominator in~\eqref{eq:origlpmut}, we obtain the exchange relation of the general undirected graph~\eqref{eq:graph-lp-exchange}.

\section{Proof of the General Embedding Formula}\label{app:embedding-proof}
In this appendix, we prove that the kinematic map~\eqref{eq:general-correspondence-map} is consistent with the LP algebra $\mathcal{A}_{\hG}^{\mathcal F}$ and establish its correspondence with the union relation~\eqref{eq:add} and the quadratic relation~\eqref{eq:quaH}. In Appendix~\ref{app:minor-values}, we first prove that the embedding map~\eqref{eq:general-correspondence-map} comes from the principal minors of the singlet embedding matrix~\eqref{eq:Dmat} of $\hG$, so the evaluated cluster variables satisfy all exchange relations in the rank-$(4n+3L-4)$ algebra $\mathcal{A}_{\hG}^\prime$ including the ones that are frozen. We then show that the exchange relations inside $\mathcal{A}_{\hG}^{\mathcal F}$ correspond to the quadratic relations~\eqref{eq:quaH} among symbol letters in Appendix~\ref{app:exchange-correspondence}.

\subsection{Principal Minors and the Kinematic Map}\label{app:minor-values}
Using the principal-minor representation~\eqref{eq:Odet}, we show that~\eqref{eq:general-correspondence-map} is given by the principal minors of singlet embedding matrix~\eqref{eq:d-kinematic-matrix}
\begin{equation}
 \boxed{\Phi(O_S)=\det \mathfrak{Y}^{\Phi}_S,}
 \label{eq:d-minor-map}
\end{equation}
where $S$ is a \uu-tube on $\widehat{G}$. For a disconnected subgraph on $\hG$, the principal submatrix separates into blocks for its connected components, reproducing the product formula~\eqref{eq:dispro}. Following the singlet embedding matrix~\eqref{eq:d-kinematic-matrix} and~\eqref{eq:d-minor-map} , all the exchange relations in $\mathcal{A}_{\hG}^\prime$ are satisfied.

To compute the minor, we use the cycle expansion in the proof of Proposition 4.5 in~\cite{Lam:2012LinearLP}. This method is designed for directed graphs. We first replace every undirected edge by two opposite arrows. Let $\mathcal C(S)$ run over all collections of disjoint directed cycles in $S$ including the empty collection, and let $V_{C}$ be the vertices covered by the collection $C$. Denoting $d_w=(\mathfrak Y^\Phi)_{ww}$ gives
\begin{equation}
 \det \mathfrak{Y}^\Phi_S
 =\sum_{C\in\mathcal C(S)}(-1)^{|\mathcal C|}
       \prod_{w\in S\setminus V_{\mathcal C}}d_w,
 \qquad
 d_w=\begin{cases}\widetilde H_{w},&w\in V_{\widetilde{G}},\\0,&w=b_e.\end{cases}
 \label{eq:cycle-collection-expansion}
\end{equation}
Therefore, a term can survive if and only if $\mathcal C$ covers every auxiliary vertex. For a connected \textit{u}-tube with vertex set $S$ and $V_{\tT}=S\cap V_{\tG}$, write $k=|\tT|$. Let $h$ count internal auxiliary vertices and $r$ count boundary ones. Covering all $h+r$ auxiliary vertices requires at least $h+r$ XY vertices. Hence $h+r>k$ forces the minor to vanish.

\subsubsection{Acyclic Tube}
If $S$ is a tree, $h=k-1$ and the collection of cycles becomes the collection of matchings, which is a set of edges without common vertices. Let $\mathcal M(S)$ denote all matchings on $S$, including the empty matching. 

The non-vanishing condition implies $k\geq k-1+r$, {{\it i.e.}} $r\leq1$. For $r\geq 2$, there are more auxiliary vertices than XY vertices, and all matching contributions vanish, {{\it i.e.}} $\Phi(O_S)=0$. This leaves the two cases below.

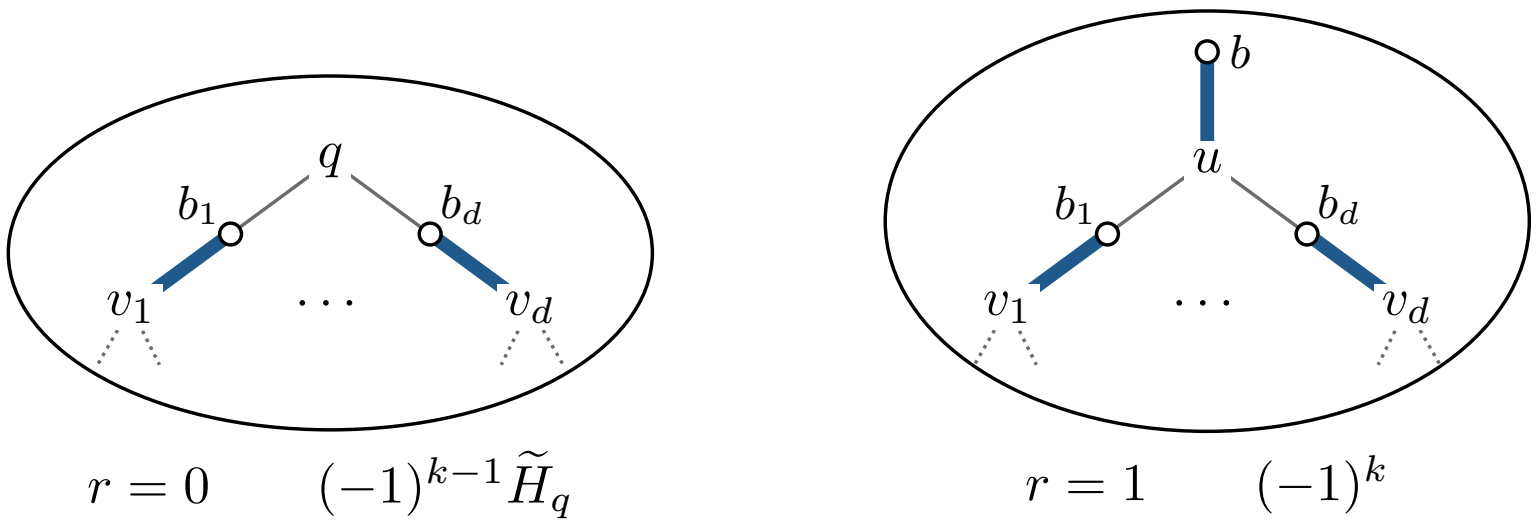
\begin{figure}[!htbp]
 \centering
 \input{figures/minor_tree_matchings}
 \caption{Matchings of a general tree in~\eqref{eq:d-ordinary-minor} and~\eqref{eq:d-one-port-minor}. The oval encloses $S$. At a root of degree $d$ in $\widetilde T$, the diagram shows the first and last branches. Each child $v_i$ pairs with the auxiliary vertex $b_i$ on its parent edge (thick blue segment). The same rule applies throughout its subtree. For $r=0$ the chosen root $q$ is uncovered. For $r=1$ the boundary vertex $b$ must pair with its neighbour $u$, fixing the root.}
 \label{fig:minor-tree-matchings}
\end{figure}

\paragraph{\texorpdfstring{$r=0$}{r=0}:} Write $S=\widehat{T}$. A surviving matching leaves exactly one XY vertex $q$ uncovered and is a perfect matching of $S\setminus\{q\}$. Such a matching exists for every $q$: root $\widetilde T$ at $q$ and pair each non-root XY vertex with the auxiliary vertex on its parent edge. The tree fixes this matching uniquely. The left panel of figure~\ref{fig:minor-tree-matchings} shows the matching for an arbitrary choice of $q$. Thus~\eqref{eq:cycle-collection-expansion} gives
\begin{equation}
 \Phi(O_{S})
 =(-1)^{k-1}\sum_{q\in \widetilde T}\widetilde H_{q}
 =(-1)^{k-1}\widetilde H_{\widetilde T}.
 \label{eq:d-ordinary-minor}
\end{equation}

\paragraph{\texorpdfstring{$r=1$}{r=1}:} Write $S=\widehat T\cup\{b\}$ and let $u\in V_{\tT}$ be the neighbour of $b$. A surviving matching is now a perfect matching of $S$. It exists by first pairing $b$ with $u$. Rooting $\widetilde T$ at $u$, we then pair every other XY vertex with the auxiliary vertex on its parent edge. The tree structure again guarantees uniqueness, as in the right panel of Fig.~\ref{fig:minor-tree-matchings}. There are $k$ matched edges and no uncovered vertices, hence
\begin{equation}
 \Phi(O_S)=(-1)^k.
 \label{eq:d-one-port-minor}
\end{equation}

This proves the embedding map~\eqref{eq:general-correspondence-map} when $S$ is a tree graph, including the vanishing result for $r\geq2$
\begin{equation}
    \boxed{\Phi(O_S)=
 \begin{cases}
 (-1)^{|\widetilde T|-1}\widetilde H_{\widetilde T}, & r=0,\\
 (-1)^{|\widetilde T|}, & r=1,\\
 0, &r\geq 2.
 \end{cases}}
 \label{eq:general-correspondence-map0}
\end{equation}
In particular, when $S=\{b_e\}$ with $\tT=S\cap V_{\tG}=\emptyset$, $\Phi(\hO_S)=- \tH_{\emptyset}=0$. Freezing the XY singlets restricts the allowed mutations without changing the identities preserved by this assignment.

\subsubsection{Cyclic Tube}
If $S$ contains a cycle, then $h\ge k$. The necessary condition $h+r\le k$ leaves only $h=k$ and $r=0$, {\it {\it i.e.} } a \uu-tube $\hT$ from lift involving only one cycle. Successively removing each XY leaf and its adjacent auxiliary vertex leaves the unique cycle. If that cycle has length $\ell$ in $\widetilde{G}$, it has length $2\ell$ in $\widehat{G}$, and the removed pairs contribute $(-1)^{k-\ell}$.

\begin{figure}[!htbp]
 \centering
 \input{figures/minor_cycle_covers}
 \caption{The four covering collections of $C_{2\ell}$ in~\eqref{eq:proof-cycle-cancellation}. Inside each oval the dotted arc continues around the remaining vertices. Write $b_i$ for the auxiliary vertex between $v_i$ and $v_{i+1}$, with indices modulo $\ell$. The two matchings pair every $b_i$ with $v_i$ or every $b_i$ with $v_{i+1}$, respectively. Each has weight $(-1)^\ell$. The two orientations of the full cycle each have weight $-1$.}
 \label{fig:minor-cycle-covers}
\end{figure}
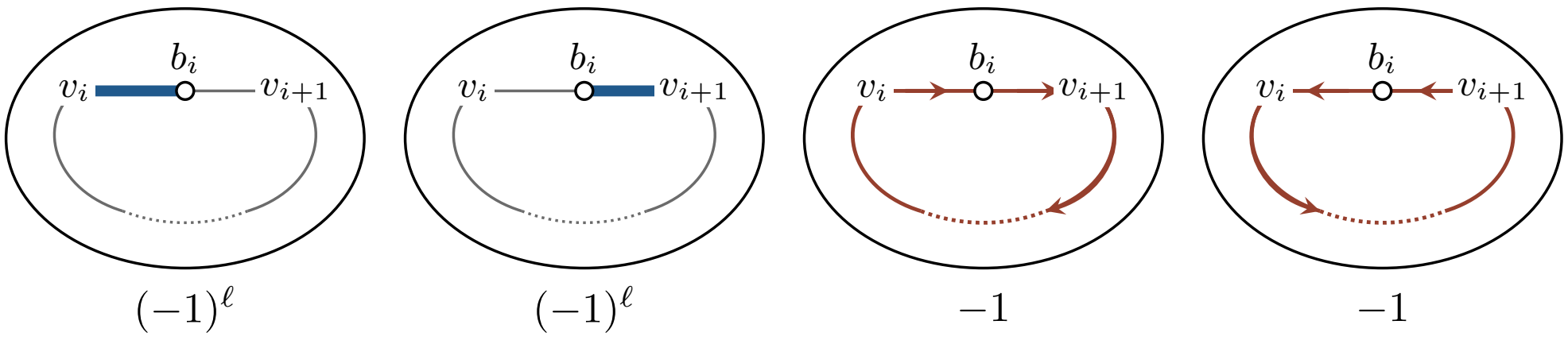

The remaining cycle has exactly four covering collections: its two perfect matchings, each consisting of $\ell$ two-cycles, and its two directed orientations, each consisting of one directed cycle. Fig.~\ref{fig:minor-cycle-covers} shows how each collection covers a typical segment of the cycle. The total contribution is
\begin{equation}
 \det\mathfrak Y^\Phi_S
 =(-1)^{k-\ell}\bigl[2(-1)^\ell-2\bigr]=0.
 \label{eq:proof-cycle-cancellation}
\end{equation}
The last equality follows because every cycle in $\widetilde G$ has even length, as the extended graph is bipartite, with cycles alternating between $X$ and $Y$ vertices. Together with the tree cases and factorization over connected components, this proves~\eqref{eq:general-correspondence-map}.

Before we move on to the correspondence of exchange relations, we comment on the vanishing case for $r\geq2$ and $S$ contains a cycle. In general, by the Laurent phenomenon, no cluster variables should be assigned to 0. Otherwise, these 0s could appear in the denominator of the Laurent expansion. In fact, the embedding map on $\mathcal{A}_{\hG}^\prime$ can be reached from generic values by replacing the zero auxiliary block with $\varepsilon\mathbf 1$:
\begin{equation}
\mathfrak{Y}^\varepsilon=\begin{pmatrix}D_{\tH}&-\mathsf B\\-\mathsf B^{\mathsf T}&\varepsilon\mathbf 1\end{pmatrix},
 \qquad
 \Phi(O_S)=\lim_{\varepsilon\to0}\det \mathfrak{Y}^{\varepsilon}_S.
 \label{eq:common-regular-limit}
\end{equation}
For a set with $f$ auxiliary vertices, the coefficient of $\varepsilon^f$ is $\prod_{w\in \widetilde T}\widetilde H_{w}$, so every \uu-tube has nonzero image. The exchange relations hold for general $\varepsilon$ and survive under the limit. This realises all zero images of~\eqref{eq:d-minor-map} as special values of the same kinematic embedding.

\subsection{Correspondence of Exchange Relations}\label{app:exchange-correspondence}
We now apply~\eqref{eq:graph-lp-exchange} to the allowed exchanges in $\mathcal{A}_{\hG}^{\mathcal F}$ and evaluate their images under~\eqref{eq:general-correspondence-map}. Let $\widehat T\leftrightarrow\widehat T^\prime$ be a mutation between lifted maximal \uu-tubings $\tau$ and $\tau^\prime$, and let $i,j$ be the vertices associated with the two exchanged \uu-tubes in~\eqref{eq:graph-lp-exchange}.

\subsubsection{Acyclic Unions and Quadratic Relations}
\begin{figure}[htbp]
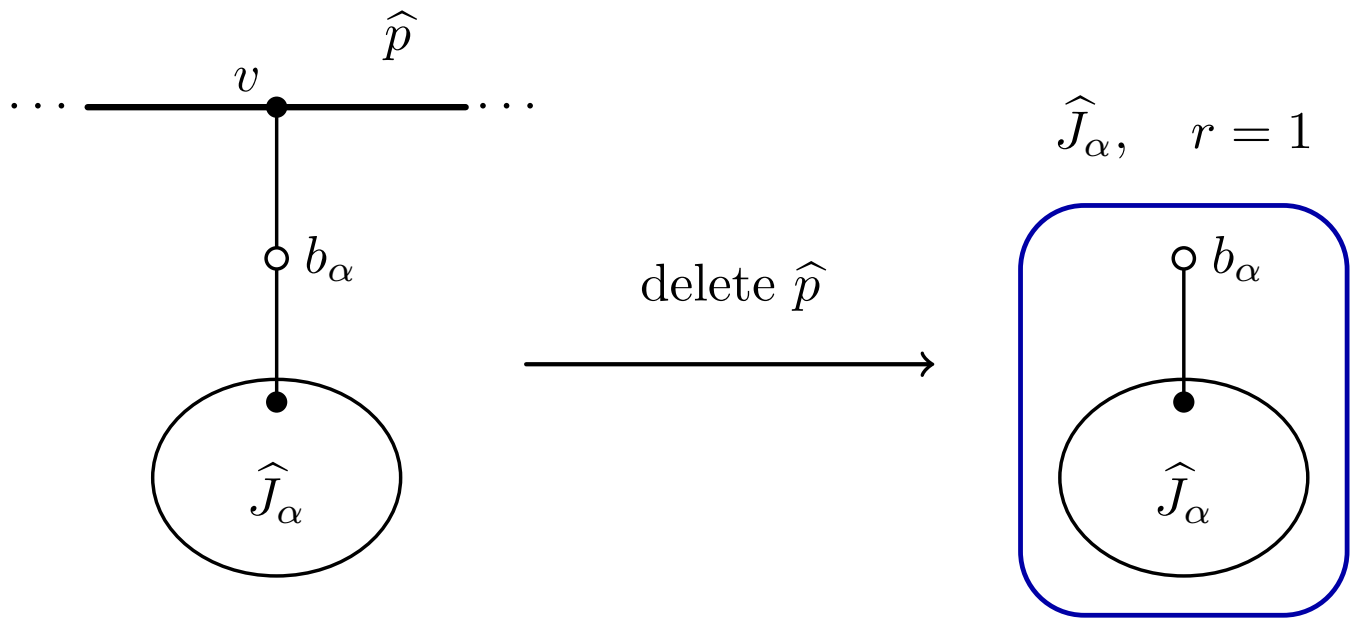

\centering
\SecFourGeneralTreeRemainders
\caption{A local picture of the common off-path part $\widehat J$ in Fig.~\ref{fig: LP mutation proof}. Deleting $\widehat p$ removes the XY attachment vertex $v$ but leaves the auxiliary vertex $b_\alpha$. The surviving connected component $\widehat J_\alpha$ has one auxiliary vertex as its leaf.}
\label{fig:general-tree-remainders}
\end{figure}

We first focus on the case when $\hT\cup\hT^\prime$ is a tree graph. Since all XY singlets are frozen, $i,j$ are auxiliary vertices. Following Fig.~\ref{fig: LP mutation proof}, we have
\begin{equation}
 \begin{gathered}
 \widehat U=\widehat T\cup\widehat T^\prime,\quad
 \widehat L_i=\widehat T\setminus(\widehat T^\prime\cup i),\quad
 \widehat L_j=\widehat T^\prime\setminus(\widehat T\cup j),\quad
 \widehat J=(\widehat T\cap\widehat T^\prime)\setminus\widehat p.
 \end{gathered}
 \label{eq:tree-flip-three-parts}
\end{equation}
Here $\widehat p$ is the internal vertex set of the unique path connecting $i$ and $j$. $\widehat L_i,\widehat L_j$ are the lifts of $\widetilde L_i=\widetilde T\setminus\widetilde T^\prime$ and $\widetilde L_j=\widetilde T^\prime\setminus\widetilde T$. In the maximal \bb-tubing before mutation, $\widetilde T$ has two children $\widetilde L_i$ and $\widetilde T\cap\widetilde T^\prime$, and also one sibling $\widetilde L_j$. The auxiliary vertex $i$ lies on the edge joining the two children, while $j$ lies on the edge joining $\widetilde T\cap\widetilde T^\prime$ to $\widetilde L_j$. Thus $\widehat T\cap\widehat T^\prime$ is the lift of $\widetilde T\cap\widetilde T^\prime$, and $\widehat U$ is the lift of $\widetilde U=\widetilde T\cup\widetilde T^\prime$. Equation~\eqref{eq:lptree} becomes
\begin{equation}
 O_{\widehat T}O_{\widehat T^\prime}
 =O_{\widehat U}O_{\widehat T\cap\widehat T^\prime}
  +O_{\widehat L_i}O_{\widehat L_j}\bigl(O_{\widehat J}\bigr)^2,
 \label{eq:general-tree-lp-exchange}
\end{equation}
where all variables except for $\hO_{\widehat J}$ are $r=0$~\eqref{eq:general-correspondence-map}. To evaluate the factor $\hO_{\widehat J}$, let $\widetilde p$ be the old-vertex path whose lift is $\widehat p$, and let $\widetilde J_\alpha$ be the connected components of $(\widetilde T\cap\widetilde T^\prime)\setminus\widetilde p$. Each component attaches to $\widetilde p$ through exactly one edge because $\widetilde T\cap\widetilde T^\prime$ is a tree. Deleting $\widehat p$ removes the XY attachment vertex but retains the auxiliary vertex $b_\alpha$ on that edge. Hence each connected component of $\widehat J$ is a \uu-tube $\widehat{J}_{\alpha}$ with $r=1$, as shown in Fig.~\ref{fig:general-tree-remainders}. Then~\eqref{eq:general-correspondence-map} gives
\[
 \bigl[\Phi(O_{\widehat J})\bigr]^2
 =\prod_\alpha\bigl[\Phi(O_{\widehat J_\alpha})\bigr]^2
 =\prod_\alpha(-1)^{2|\widetilde J_\alpha|}=1.
\]

It remains to compare the signs of the three terms in~\eqref{eq:general-tree-lp-exchange}. The identity $|\widetilde U|+|\widetilde T\cap\widetilde T^\prime|=|\widetilde T|+|\widetilde T^\prime|$ shows that the $r=0$ assignment gives the same sign $\sigma=(-1)^{|\widetilde T|+|\widetilde T^\prime|-2}$ for the first two products in~\eqref{eq:general-tree-lp-exchange}. The remainder factors also have sign $\sigma$, since $|\widetilde L_i|+|\widetilde L_j|=|\widetilde T|+|\widetilde T^\prime|-2|\widetilde T\cap\widetilde T^\prime|$. Consequently,
\begin{equation}
 \begin{aligned}
 \sigma\widetilde H_{\widetilde T}\widetilde H_{\widetilde T^\prime}
 &=\sigma\bigl(\widetilde H_{\widetilde T\cup\widetilde T^\prime}\widetilde H_{\widetilde T\cap\widetilde T^\prime}
            +\widetilde H_{\widetilde T\setminus\widetilde T^\prime}\widetilde H_{\widetilde T^\prime\setminus\widetilde T}\bigr).
 \end{aligned}
 \label{eq:general-tree-remainder-image}
\end{equation}
Removing the common sign gives the quadratic identity~\eqref{eq:quaH}. This establishes the exchange correspondence for every allowed mutation with acyclic union.

\subsubsection{Cyclic Unions and Linear Relations}
When $\widehat{U}$ contains exactly one cycle $C$, and $i=\phi_{\tau}(\hT),j=\phi_{\tau^\prime}(\hT^\prime)$. There are two different cases, depending on whether $i$ and $j$ both live in the cycle $C$ or not.

In the first case, where $i$ and $j$ live in the cycle $C$, there are two simple paths connecting $i$ and $j$ that lie in $\hT\cap\hT^\prime$. For each path, the remainders in $\widehat T$ and $\widehat T'$ are the same, since $\widehat T$ and $\widehat T'$ differ only at $i,j$. For this reason, under $\Phi$ they evaluate to the same letter $\widetilde H_{\tT\cup \tT'}$. The two paths simply split the intersection into two complementary parts, that are the lifts of the tubes $\widetilde{S}$ and $\overline{\widetilde{S}}$ on $\tG$. The signs for the two paths also agree because the cycle in $\widetilde G$ has even length. Thus, up to a common sign $\sigma=\pm1$,
\begin{equation}
 \begin{aligned}
 &\Phi(\hO_{\widehat T})=\Phi(\hO_{\widehat T'})=(-1)^{|\tT|-1}\widetilde H_{\tT\cup \tT'},\\
 &\Phi\!\left(\sum_{p\in\mathcal P_{ij}}\hO_{\widehat T\setminus(p\cup i)}\right)=\Phi\!\left(\sum_{p\in\mathcal P_{ij}}\hO_{\widehat T^\prime\setminus(p\cup j)}\right)
 =\sigma(\widetilde H_{ \widetilde{S}}+\widetilde H_{\overline{ \widetilde{S}}}).
 \end{aligned}
 \label{eq:cycle-path-image}
\end{equation}

Since $\Phi(\hO_{\widehat U})=0$, equation~\eqref{eq:graph-lp-exchange} becomes
\begin{equation}
 \widetilde H_{\tT\cup \tT^\prime}^2=(\widetilde H_{\widetilde S}+\widetilde H_{\overline{\widetilde S}})^2.
 \label{eq:cycle-exchange-letter-linear}
\end{equation}
Since $\tT\cup\tT^\prime=\widetilde{S}\cup \overline{\widetilde{S}}$, this is the square of the union relation~\eqref{eq:add}.

In the second case, at least one of $\hT$ and $\hT^\prime$ must be cyclic, which means the LHS as well as $O_{\hT\cup\hT^\prime}$ vanishes. Since we proved that the exchange relation holds in general, the path sum must also vanish. Therefore the exchange relation~\eqref{eq:graph-lp-exchange} becomes $0=0$ after applying the embedding map $\Phi$.

When $\widehat{U}$ involves more than one cycle, at least one of the exchanged \textit{u}-tubes contains a cycle. Indeed, both the LHS and the first term on the RHS of~\eqref{eq:graph-lp-exchange} have zero image. Therefore the exchange relation also gives $0=0$.

\section{\texorpdfstring{$n$}{n}-gon Diagram and \texorpdfstring{$B_{2n-1}$}{B2n-1} Cluster Algebra}\label{app:ngon-btype}
As pointed out in~\cite{Paranjape:2026htn}, the symbol alphabet of the $n$-gon diagram $C_n$ has a $B_{2n-1}$ cluster algebra structure, whose exchange graph is also the vertex-edge graph of the $(2n-1)$-dimensional cyclohedron. 
However,~\cite{Lam:2012LinearLP} notes that the graph LP algebra for the $n$-gon diagram is not the $B$-type cluster algebra, although the graph associahedron is the cyclohedron. In this appendix, we explain this caveat by exploring their relationship through cluster variables and exchange relations after the embedding map.

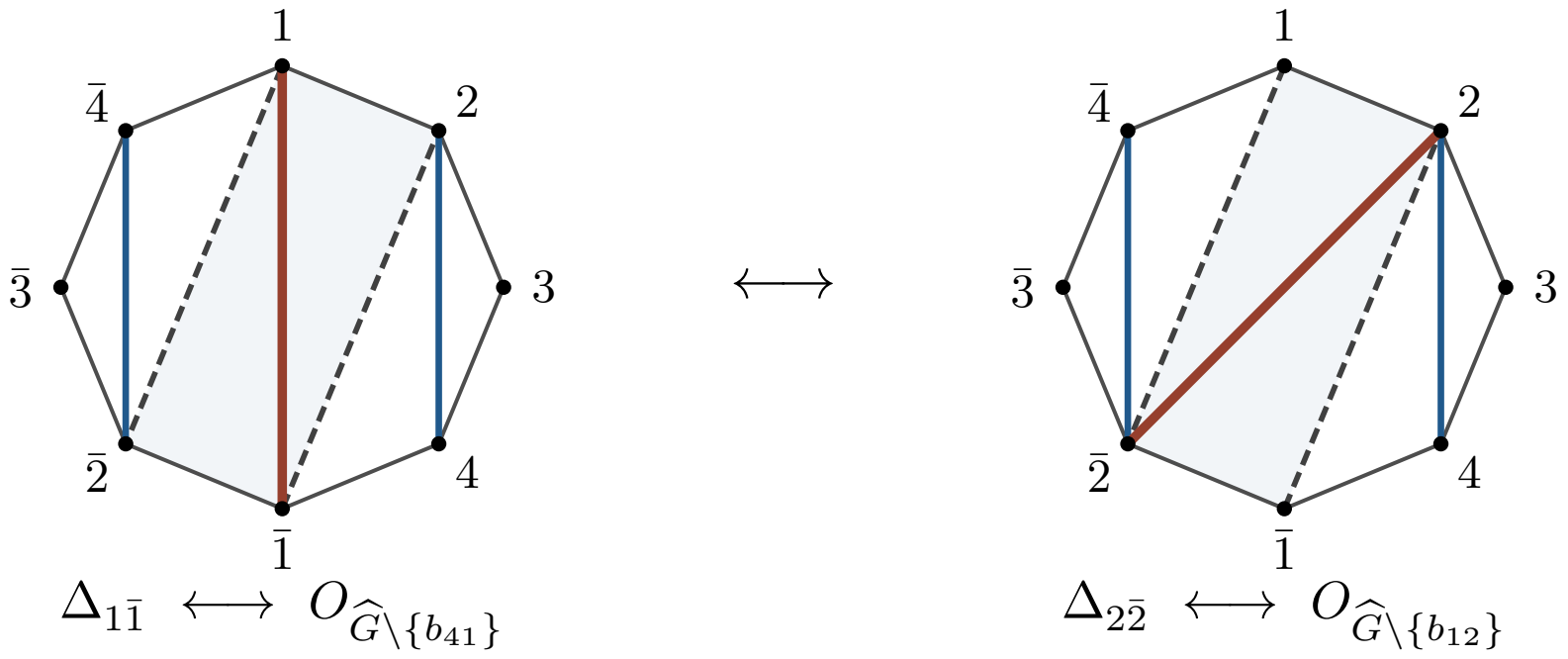
\begin{figure}[!htbp]
 \centering
 \input{figures/b3_symmetric_flip}
 \caption{Two centrally symmetric triangulations of the octagon. Each has three mutable chord orbits. The solid blue pair represents $\Delta_{24}$ and the dashed pair represents $\Delta_{1\bar 2}$. By~\eqref{eq:DH} these give the intervals $23$ and $234$ on $\widetilde G$. Flipping the red diameter exchanges $\Delta_{1\bar 1}$ and $\Delta_{2\bar 2}$, corresponding to the two spanning paths in figure~\ref{fig:bubble-cyclic-flip}.}
 \label{fig:b3-symmetric-flip}
\end{figure}

\paragraph{Review of the $B$-type cluster algebra}
The $B_m$ cluster algebra admits a combinatorial model of \emph{centrally symmetric triangulations} of a regular $(2m+2)$-gon $\mathbf{P}_{2m+2}=(1,2,\ldots,m+1,\overline{1},\overline{2},\ldots,\overline{m+1})$~\cite{Fomin_2003}. A cluster variable corresponds to a chord and its image under a $180^\circ$ rotation: either a main diagonal (diameter), which is invariant under the rotation, or a centrally symmetric pair of non-diameter chords. Each chord $a-b$ is associated with a cluster variable $\Delta_{ab}$. The symmetry implies that $\Delta_{\bar{a}\bar{b}}=\Delta_{ab}$ and $\Delta_{a\bar{b}}=\Delta_{\bar{a}b}$. If $a$ and $b$ are adjacent, then $\Delta_{ab}$ corresponds to a frozen variable; otherwise it corresponds to a mutable variable. Two cluster variables are \emph{compatible}, {\it i.e.} belong to a common cluster, if and only if the corresponding chords do not cross in the interior of the polygon. Clusters are the maximal compatible sets, {\it i.e.} full centrally symmetric triangulations of $\mathbf{P}_{2m+2}$. Fig.~\ref{fig:b3-symmetric-flip} shows two adjacent $B_3$ clusters for the bubble.

The exchange relation reads~\cite{Fomin_2003}
\begin{equation}
\begin{aligned}
\Delta_{ac}\Delta_{bd} &= \Delta_{ab}\Delta_{cd} +\Delta_{ad}\Delta_{bc} \qquad &&(1\leq a<b<c<d\leq m+1), \\
\Delta_{a\bar{c}}\Delta_{bd} &= \Delta_{a\bar{b}}\Delta_{cd} +\Delta_{a\bar{d}}\Delta_{bc} \qquad &&(1\leq a<b<c<d\leq m+1), \\
\Delta_{a\bar{c}}\Delta_{b\bar{d}} &= \Delta_{ab}\Delta_{cd} +\Delta_{a\bar{d}}\Delta_{b\bar{c}} \qquad &&(1\leq a<b<c<d\leq m+1), \\
\Delta_{ac}\Delta_{a\bar{b}} &= \Delta_{ab}\Delta_{a\bar{c}} +\Delta_{a\bar{a}}^{2}\Delta_{bc} \qquad &&(1\leq a<b<c\leq m+1), \\
\Delta_{a\bar{b}}\Delta_{b\bar{c}} &= \Delta_{ab}\Delta_{bc} +\Delta_{b\bar{b}}^{2}\Delta_{a\bar{c}} \qquad &&(1\leq a<b<c\leq m+1), \\
\Delta_{a\bar{a}}\Delta_{b\bar{b}} &= \Delta_{ab}+\Delta_{a\bar{b}} \qquad &&(1\leq a<b\leq m+1).
\end{aligned}
\label{eq: F-Z B C-type exchange relation}
\end{equation}
The first three relations in the interior of half of $\mathbf{P}_{2m+2}$, away from the diameter, are the same as the Ptolemy exchange relations in the $A$-type cluster algebra. The fourth and the fifth involve the diameter. They take a similar form but with the diameter cluster variable being squared. The last one gives the relationship between $\Delta_{ab}$ and $\Delta_{a\bar{b}}$.

\paragraph{Cluster variables in $B_{2n-1}$ and $\mathcal{A}_{C_{4n}}^{\mathcal{F}}$}
For a physical $n$-gon diagram, the extended graph is $C_{2n}$, and its double extension is the $4n$-gon $C_{4n}$. In~\cite{Paranjape:2026htn}, the symbol alphabet including spurious letters $-2Y_e$, {\it i.e.} $\tH_{\tT}$ are mapped to cluster variables in $B_{2n-1}$. The letters are normalized by the total energy $\sum_{i=1}^n X_i$ and the $B$-type cluster variables are specialized by choosing $\Delta_{aa}=0,\Delta_{a\bar{a}}=1$. To be more explicit, label the vertices of the extended graph $\widetilde{C}_n=C_{2n}$ by $1,2,3,\ldots,2n$, then 
\begin{equation}\label{eq:DH}
    \Delta_{ab}=\frac{\tH_{[a,b-1]}}{\sum_{i=1}^n X_i},\quad \Delta_{a\bar{b}}=1-\frac{\tH_{[a,b-1]}}{\sum_{i=1}^n X_i}=\frac{\tH_{[b,a-1]}}{\sum_{i=1}^n X_i},\qquad 1\leq a\leq b\leq 2n
\end{equation}
where $[i,j]$ is the cyclic interval on $C_{2n}$. In particular, the diameters $\Delta_{a\bar a}$ correspond to \bb-tubes $\tT$ on $\tG$ where $\tT$ covers all the vertices but omits one edge in $E_{\tG}$, {\it i.e.} a spanning path of $\tG$.

Through the embedding map~\eqref{eq:general-correspondence-map}, the $B$-type cluster variables are in bijection with cluster variables in $\mathcal{A}_{\widehat{C}_n}^{\mathcal F}$, which is the graph LP algebra constructed on $\widehat{C}_n=C_{4n}$ with the root and all $2n$ XY singlets frozen. In particular, the diameters $\Delta_{a\bar a}$ correspond to \uu-tubes $\hT$ on $\hG$ where $\hT$ only omit one auxiliary vertex $b_e\in V_{\hG}$.

\paragraph{Exchange relations in $B_{2n-1}$ and $\mathcal{A}_{C_{4n}}^{\mathcal{F}}$}
For the flip in Fig.~\ref{fig:b3-symmetric-flip}, the last line of~\eqref{eq: F-Z B C-type exchange relation} gives $\Delta_{1\bar 1}\Delta_{2\bar 2}=\Delta_{12}+\Delta_{1\bar 2}$. Specializing the diameters to $1$ gives the normalized union identity. The corresponding LP exchange in section~\ref{sec:bub} specializes to its square.

In the $B$-type construction~\cite{Paranjape:2026htn}, the first five exchange relations in~\eqref{eq: F-Z B C-type exchange relation} correspond to quadratic relations~\eqref{eq:quaH} after plugging in the map~\eqref{eq:DH}, while the last one $1=\Delta_{ab}+\Delta_{a\bar{b}}$ correspond to the union identity~\eqref{eq:add}.

Therefore, based on the result in Appendix~\ref{app:embedding-proof}, the correspondence of exchange relations in two different (generalized) cluster algebras is also clear. The first five in~\eqref{eq: F-Z B C-type exchange relation} correspond to mutations in $\mathcal{A}_{C_{4n}}^{\mathcal{F}}$ where $\hT\cup\hT^\prime$ is a tree graph, and the last one corresponds to the case when $\hT\cup\hT^\prime$ contains a cycle.

\FloatBarrier
\bibliographystyle{JHEP}
\bibliography{amplitudes_refs}

\end{document}

%% file: figures/section4_figures.tex
\newcommand{\SecFourStarCoordinates}[1]{%
 \coordinate (s1) at (0,0);
 \foreach \ang/\leaf/\old in {210/2/5,330/3/6,90/4/7}{%
  \coordinate (s\leaf) at (\ang:#1);
  \coordinate (s\old) at (\ang:{#1/2});
  \coordinate (b1\old) at (\ang:{#1/4});
  \coordinate (b\leaf\old) at (\ang:{3*#1/4});}}
\newcommand{\SecFourStarEdges}{%
 \draw[line width=.65pt] (s2)--(s1)--(s3) (s1)--(s4);}
\newcommand{\SecFourStarMarks}[1]{%
 \foreach \v in {1,2,3,4} \fill (s\v) circle (1.8pt);
 \ifnum#1>0
  \foreach \v in {5,6,7}{%
   \fill[white] (s\v) circle (.09);
   \draw[line width=.6pt] ($(s\v)+(-.09,-.09)$)--($(s\v)+(.09,.09)$)
                         ($(s\v)+(-.09,.09)$)--($(s\v)+(.09,-.09)$);}
 \fi
 \ifnum#1>1
  \foreach \edge in {15,16,17,25,36,47}
   \draw[fill=white,line width=.6pt] (b\edge) circle (.065);
 \fi}
\newcommand{\SecFourStarAuxLabels}[1]{%
 \foreach \edge/\dx/\dy in {#1}
  \node[font=\scriptsize,inner sep=0pt] at ($(b\edge)+(\dx,\dy)$) {$b_{\edge}$};}
\newcommand{\SecFourStarLabels}[1]{%
 \foreach \v/\dx/\dy in {1/0/-.34,2/-.12/-.32,3/.12/-.32,4/0/.34}
  \node[font=\scriptsize,inner sep=0pt] at ($(s\v)+(\dx,\dy)$) {$\v$};
 \ifnum#1>0
  \foreach \v/\dx/\dy in {5/.12/-.32,6/-.12/-.32,7/.35/0}
   \node[font=\scriptsize,inner sep=0pt] at ($(s\v)+(\dx,\dy)$) {$\v$};
 \fi
 \ifnum#1>1
  \SecFourStarAuxLabels{15/-.13/.34,16/.13/.34,17/-.48/0,25/-.13/.34,36/.13/.34,47/-.48/0}
 \fi}
\newcommand{\SecFourStarGraphs}{%
\begin{tikzpicture}[font=\small,x=.72cm,y=.72cm]
 \foreach \stage/\shift/\heading in {0/0/G,1/5.65/\tG,2/11.3/\hG}{%
  \begin{scope}[shift={(\shift,0)}]
   \SecFourStarCoordinates{2.8}
   \node at (0,3.65) {$\heading$};
   \SecFourStarEdges\SecFourStarMarks{\stage}\SecFourStarLabels{\stage}
  \end{scope}}
\end{tikzpicture}}

\newcommand{\SecFourCommonStarTubes}[1]{%
 \ifnum#1=0
\draw[solid,line width=.55pt] (-2.96808,-0.85914) arc[start angle=-240.00000,end angle=-90.00000,radius=0.74]
 -- (2.59808,-2.24000) arc[start angle=-90.00000,end angle=60.00000,radius=0.74]
 -- (0.37000,0.64086) arc[start angle=60.00000,end angle=120.00000,radius=0.74] -- cycle;
 \else
\draw[solid,line width=.55pt] (0.74000,0.00000) -- (0.74000,3.00000)
 arc[start angle=0.00000,end angle=180.00000,radius=0.74]
 -- (-0.74000,0.00000) arc[start angle=180.00000,end angle=360.00000,radius=0.74] -- cycle;
\draw[solid,line width=.55pt] (-3.51606,-0.97000) arc[start angle=-210.00000,end angle=-90.00000,radius=1.06]
 -- (2.59808,-2.56000) arc[start angle=-90.00000,end angle=30.00000,radius=1.06]
 -- (0.91799,3.53000) arc[start angle=30.00000,end angle=150.00000,radius=1.06] -- cycle;
 \fi
}
\newcommand{\SecFourChangedStarTube}[2]{%
 \begin{scope}[xscale=#2]
  \ifnum#1=0
\draw[solid,draw=red!75!black,line width=1.2pt] (-2.30808,-2.00229) -- (0.29000,-0.50229)
 arc[start angle=-60.00000,end angle=120.00000,radius=0.58]
 -- (-2.88808,-0.99771) arc[start angle=120.00000,end angle=300.00000,radius=0.58] -- cycle;
  \else
\draw[solid,draw=red!75!black,line width=1.2pt] (-3.37750,-1.05000) arc[start angle=-210.00000,end angle=-60.00000,radius=0.9]
 -- (0.45000,-0.77942) arc[start angle=-60.00000,end angle=0.00000,radius=0.9]
 -- (0.90000,3.00000) arc[start angle=0.00000,end angle=150.00000,radius=0.9] -- cycle;
  \fi
 \end{scope}}
\newcommand{\SecFourLiftedStarLabels}{%
 \SecFourStarLabels{1}
 \begin{scope}[every node/.append style={font=\fontsize{7}{8}\selectfont,inner sep=0pt}]
  \node[rotate=30]  at ($(b15)+(-.17,.32)$) {$b_{15}$};
  \node[rotate=-30] at ($(b16)+(.17,.32)$) {$b_{16}$};
  \node[rotate=90] at ($(b17)+(-.37,.08)$) {$b_{17}$};
 \end{scope}
 \SecFourStarAuxLabels{25/-.50/.35,36/.50/.35,47/-.52/.25}}
\newcommand{\SecFourStarTubings}{%
\begin{tikzpicture}[font=\small,x=.50cm,y=.50cm]
 \foreach \k/\row/\letter/\aset/\bset in {
  0/0/a/{1,5,b_{15}}/{1,6,b_{16}},
  1/-14.4/b/{1,5,7,b_{15},b_{17}}/{1,6,7,b_{16},b_{17}}}{%
  \begin{scope}[shift={(0,\row)}]
   \node[anchor=east] at (-14.2,6.3) {(\letter)};
   \begin{scope}[shift={(-7.5,0)}]
    \SecFourStarCoordinates{6}
    \node at (0,7.35) {$\tau$};
    \SecFourCommonStarTubes{\k}\SecFourChangedStarTube{\k}{1}
    \SecFourStarEdges\SecFourStarMarks{2}\SecFourLiftedStarLabels
    \node[font=\footnotesize] at (0,-5.3) {$\widehat T=\{\aset\}$};
   \end{scope}
   \node at (0,0) {$\longleftrightarrow$};
   \begin{scope}[shift={(7.5,0)}]
    \SecFourStarCoordinates{6}
    \node at (0,7.35) {$\tau^\prime$};
    \SecFourCommonStarTubes{\k}\SecFourChangedStarTube{\k}{-1}
    \SecFourStarEdges\SecFourStarMarks{2}\SecFourLiftedStarLabels
    \node[font=\footnotesize] at (0,-5.3) {$\widehat T^\prime=\{\bset\}$};
   \end{scope}
  \end{scope}}
\end{tikzpicture}}

\newcommand{\SecFourStarRemainders}{%
\begin{tikzpicture}[font=\small,x=.60cm,y=.60cm]
 \def\drawStarUnion##1##2{%
  \draw[line width=.65pt] (s5)--(s1)--(s6) (s1)--(s7);
  \fill (s1) circle (2.7pt);
  \node[font=\scriptsize,below=4pt] at (s1) {$1$};
  \foreach \v in {5,6,7}{%
   \fill[white] (s\v) circle (.09);
   \draw[line width=.6pt] ($(s\v)+(-.09,-.09)$)--($(s\v)+(.09,.09)$)
                         ($(s\v)+(-.09,.09)$)--($(s\v)+(.09,-.09)$);}
  \foreach \edge in {15,16,17}
   \draw[fill=white,line width=.6pt] (b\edge) circle (.065);
  \foreach \v/\dx/\dy in {##1}
   \node[font=\scriptsize,inner sep=0pt] at ($(s\v)+(\dx,\dy)$) {$\v$};
  \SecFourStarAuxLabels{##2}}
 \begin{scope}
  \SecFourStarCoordinates{6}
  \node at (0,4.3) {$\widehat T\cup\widehat T^\prime$};
  \drawStarUnion{5/0/-.38,6/0/-.38,7/.40/0}{15/-.10/.38,16/.10/.38,17/-.54/0}
  \node[font=\footnotesize] at (0,-2.65) {$\widehat p=\{1\},\quad i=b_{15},\quad j=b_{16}$};
 \end{scope}
 \node at (4.5,.6) {$\longrightarrow$};
 \foreach \shift/\side/\exclusive/\omitted in {8/0/5/6,16/1/6/5}{%
  \begin{scope}[shift={(\shift+1,0)}]
   \SecFourStarCoordinates{6}
   \ifnum\side=0
    \node at (0,4.3) {$\widehat T\setminus(\{i\}\cup\widehat p)$};
   \else
    \node at (0,4.3) {$\widehat T^\prime\setminus(\{j\}\cup\widehat p)$};
   \fi
   \begin{scope}[color=black!27]
    \drawStarUnion{\omitted/0/-.38}{15/-.10/.38,16/.10/.38}
   \end{scope}
   \draw[line width=.65pt] (b17)--(s7);
   \draw[solid,line width=.65pt,rounded corners=9pt]
    (-.48,.98) rectangle (.48,3.52);
   \draw[solid,line width=.65pt] (s\exclusive) ellipse (.43 and .45);
   \foreach \v in {\exclusive,7}{%
    \draw[line width=.6pt] ($(s\v)+(-.09,-.09)$)--($(s\v)+(.09,.09)$)
                          ($(s\v)+(-.09,.09)$)--($(s\v)+(.09,-.09)$);}
   \draw[fill=white,line width=.6pt] (b17) circle (.065);
   \node[font=\scriptsize,below=10pt,inner sep=0pt] at (s\exclusive) {$\exclusive$};
   \node[font=\scriptsize,inner sep=0pt] at ($(s7)+(.82,0)$) {$7$};
   \SecFourStarAuxLabels{17/-1.02/0}
   \node[font=\footnotesize] at (1.45,2.25) {$\widehat J$};
  \end{scope}}
\end{tikzpicture}}

\newcommand{\SecFourGeneralTreeRemainders}{%
\begin{tikzpicture}[font=\small,line cap=round,line join=round]
 \begin{scope}[xshift=-3cm]
  \draw[line width=1.2pt] (-1.25,1.8)--(1.25,1.8);
  \node at (-1.55,1.8) {$\cdots$};
  \node at (1.55,1.8) {$\cdots$};
  \node[above=5pt] at (.80,1.8) {$\widehat p$};
  \draw[line width=.65pt] (0,1.8)--(0,-.15);
  \fill (0,1.8) circle (2pt);
  \node[above left=4pt,inner sep=0pt] at (0,1.8) {$v$};
  \draw[fill=white,line width=.65pt] (0,.8) circle (.07);
  \node[right=5pt,inner sep=0pt] at (0,.8) {$b_\alpha$};
  \draw[fill=white,line width=.65pt] (0,-.65) ellipse (.82 and .65);
  \draw[line width=.65pt] (0,0)--(0,-.15);
  \fill (0,-.15) circle (2pt);
  \node at (0,-.75) {$\widehat J_\alpha$};
 \end{scope}
 \draw[->,line width=.8pt] (-1.35,.10)--(1.35,.10)
  node[midway,above=6pt] {delete $\widehat p$};
 \begin{scope}[xshift=3cm]
  \draw[blue!65!black,line width=.9pt,rounded corners=12pt]
   (-1.08,1.15) rectangle (1.08,-1.56);
  \node[above=5pt] at (0,1.15) {$\widehat J_\alpha,\quad r=1$};
  \draw[line width=.65pt] (0,.8)--(0,-.15);
  \draw[fill=white,line width=.65pt] (0,.8) circle (.07);
  \node[right=5pt,inner sep=0pt] at (0,.8) {$b_\alpha$};
  \draw[fill=white,line width=.65pt] (0,-.65) ellipse (.82 and .65);
  \draw[line width=.65pt] (0,0)--(0,-.15);
  \fill (0,-.15) circle (2pt);
  \node at (0,-.75) {$\widehat J_\alpha$};
 \end{scope}
\end{tikzpicture}}

\newcommand{\SecFourChainRemainders}{%
\begin{tikzpicture}[font=\small,
 intervalblock/.style={draw=blue!65!black,line width=.65pt,
  rounded corners=6pt,minimum height=8mm,minimum width=30mm,
  inner sep=3pt},
 changedinterval/.style={draw=red!75!black,line width=1.1pt,
  rounded corners=10pt},
 unioninterval/.style={draw=black!65,line width=.65pt,
  rounded corners=12pt}]
 \foreach \stage/\row/\heading in {0/0/\tau,1/-4.0/\tau^\prime}{%
  \begin{scope}[yshift=\row cm]
   \node[anchor=east] at (-6.5,0) {$\heading$};
   \draw[unioninterval] (-6.2,-1.12) rectangle (6.2,1.80);
   \node at (0,1.42) {$\widehat{[a,e]}$};
   \ifnum\stage=0
    \draw[changedinterval] (-6.0,-.90) rectangle (1.72,1.02);
    \node[text=red!75!black] at (-2.2,.65)
     {$\widehat T=\widehat{[a,d]}$};
   \else
    \draw[changedinterval] (-1.72,-.90) rectangle (6.0,1.02);
    \node[text=red!75!black] at (2.2,.65)
     {$\widehat T^\prime=\widehat{[c,e]}$};
   \fi
   \node[intervalblock] (left) at (-4.4,0) {$\widehat{[a,c-1]}$};
   \node[intervalblock] (common) at (0,0) {$\widehat{[c,d]}$};
   \node[intervalblock] (right) at (4.4,0) {$\widehat{[d+1,e]}$};
   \draw[line width=.65pt] (left.east)--(common.west)
    (common.east)--(right.west);
   \foreach \x in {-2.2,2.2}
    \draw[fill=white,line width=.65pt] (\x,0) circle (.065);
   \node[font=\footnotesize] at (-2.2,-.56) {$i$};
   \node[font=\footnotesize] at (2.2,-.56) {$j$};
   \node[font=\footnotesize] at (0,-.66) {$\widehat p$};
  \end{scope}}
 \draw[<->,line width=.75pt] (0,-1.42)--(0,-1.97);
\end{tikzpicture}}

%% file: figures/loop_diagram_styles.tex
\tikzset{
  lp context/.style={draw=black!58,line width=.65pt},
  lp tube/.style={draw=black,solid,line width=.65pt,line join=round},
  lp exchanged tube/.style={lp tube,draw=red!75!black,line width=1.2pt},
  lp union/.style={lp tube,dash pattern=on 3pt off 1.8pt,line width=.8pt},
  lp union path/.style={draw=oldblue,solid,line width=1.85pt,line cap=round,line join=round},
  lp route/.style={draw=auxred,line width=1.15pt,dash pattern=on 3pt off 1.6pt,line cap=round,line join=round},
  lp match/.style={draw=oldblue,line width=2.6pt,line cap=round},
  lp panel label/.style={font=\small,inner sep=1pt},
  lp site label/.style={font=\footnotesize,inner sep=1pt}}
\newcommand{\LPFigMark}[2]{%
  \ifcase#2\relax
    \fill (#1) circle (1.75pt);
  \or
    \fill[white] (#1) circle (2.7pt);
    \draw[line width=.8pt] ($(#1)+(-1.75pt,-1.75pt)$)--($(#1)+(1.75pt,1.75pt)$)
                          ($(#1)+(-1.75pt,1.75pt)$)--($(#1)+(1.75pt,-1.75pt)$);
  \or
    \draw[fill=white,line width=.65pt] (#1) circle (2.05pt);
  \fi}
\newcommand{\LPFigCycle}{%
  \foreach \i/\xx/\yy in {0/-1.25/0,1/-.625/.42,2/0/.84,3/.625/.42,
                            4/1.25/0,5/.625/-.42,6/0/-.84,7/-.625/-.42}
    \coordinate (c\i) at (\xx,\yy);
  \draw[lp context] (c0)--(c2)--(c4)--(c6)--cycle;}
\newcommand{\LPFigCycleMarks}{%
  \foreach \i/\kind in {0/0,1/2,2/1,3/2,4/0,5/2,6/1,7/2}
    {\LPFigMark{c\i}{\kind}}}
\newcommand{\LPFigAuxLabels}{%
  \foreach \i/\n/\pos in {1/12/above left,3/23/above right,5/34/below right,7/41/below left}
    \node[lp site label,\pos=7pt] at (c\i) {$b_{\n}$};}
\newcommand{\LPFigCycleLabels}{%
  \foreach \i/\n/\pos in {0/1/left,2/2/above,4/3/right,6/4/below}
    \node[lp site label,\pos=9pt] at (c\i) {$\n$};
  \LPFigAuxLabels}
\newcommand{\LPFigSpanningTube}[1]{%
  \begin{scope}[yscale=#1]
    \draw[lp exchanged tube] (-1.47,0)
      .. controls (-1.47,.12) and (-1.39,.18) .. (-1.24,.27)
      -- (-.17,.99) .. controls (-.06,1.07) and (.06,1.07) .. (.17,.99)
      -- (1.36,.19) .. controls (1.52,.08) and (1.52,-.08) .. (1.36,-.19)
      -- (.18,-.99) .. controls (.06,-1.08) and (-.11,-1.06) .. (-.18,-.94)
      .. controls (-.29,-.68) and (-.32,-.43) .. (-.47,-.30)
      .. controls (-.66,-.14) and (-.96,-.15) .. (-1.21,-.20)
      .. controls (-1.38,-.23) and (-1.47,-.14) .. (-1.47,0) -- cycle;
  \end{scope}}
\providecommand{\LPFigWeightH}{\widetilde H}

%% file: figures/lp-examples.tex
\newcommand{\LoopMutationDiagram}{%
\begin{tikzpicture}[font=\small,line width=.65pt]
  \coordinate (i) at (-1.5,0);
  \coordinate (j) at (1.5,0);
  \draw (i)--(-2.1,.8) (j)--(2.1,.8);
  \draw[fill=white] (-2.1,.8) ellipse (.46 and .28);
  \draw[fill=white] (2.1,.8) ellipse (.46 and .28);
  \node at (-2.1,.8) {$L_i$};
  \node at (2.1,.8) {$L_j$};

  \draw[line width=1.4pt] (i) .. controls (-.75,.58) and (.75,.58) ..
    (j) coordinate[midway] (upper);
  \draw[line width=1.4pt] (i) .. controls (-.75,-.58) and (.75,-.58) ..
    (j) coordinate[midway] (lower);
  \draw (lower)--(0,-1.08);
  \draw[fill=white] (0,-1.08) ellipse (.48 and .28);
  \node at (0,-1.08) {$J_\alpha$};
  \fill (upper) circle (1.65pt) (lower) circle (1.65pt);
  \node[above=2pt,inner sep=.6pt] at (upper) {$p_1$};
  \node[anchor=north east,xshift=-5pt,yshift=-2pt,inner sep=1pt] at (lower) {$p_2$};
  \node at (0,.03) {$\vdots$};
  \node at (i) {$\bullet$};
  \node at (j) {$\bullet$};
  \node[below] at (i) {$i$};
  \node[below] at (j) {$j$};

  \draw[solid,rounded corners=10pt] (-.98,-1.49) rectangle (.98,.93);
  \node at (0,1.12) {$T\cap T'$};
  \draw[solid,rounded corners=10pt,red] (-2.7,-1.81) rectangle (1.2,1.35);
  \node[red] at (-2.3,1.60) {$T$};
  \draw[solid,rounded corners=10pt,blue] (-1.2,-1.64) rectangle (2.7,1.55);
  \node[blue] at (2.5,-1.84) {$T^\prime$};
  \draw[solid,rounded corners=10pt] (-3,-2.10) rectangle (3,2);
  \node[right] at (3,2) {$U=T\cup T'$};

  \node[anchor=west] at (4.05,0) {$\begin{aligned}
    &L_i=T\backslash(T^\prime\cup i),\\
    &L_j=T^\prime\backslash(T\cup j),\\
    &\textstyle \bigcup_\alpha J_\alpha
      =(T\cap T^\prime)\backslash\bigl(\bigcup_k p_k\bigr),\\
    &\textstyle R=L_i\cup L_j\cup\bigl(\bigcup_k p_k\bigr)
      \cup\bigl(\bigcup_\alpha J_\alpha\bigr).
  \end{aligned}$};
\end{tikzpicture}}

%% file: figures/talk-diagrams.tex
\newcommand{\CutCycle}[1]{%
  \begin{tikzpicture}
    \LPFigCycle
    \ifnum#1=7 \LPFigSpanningTube{1}\fi
    \ifnum#1=1 \LPFigSpanningTube{-1}\fi
    \ifnum#1=3 \begin{scope}[xscale=-1]\LPFigSpanningTube{-1}\end{scope}\fi
    \ifnum#1=5 \begin{scope}[xscale=-1]\LPFigSpanningTube{1}\end{scope}\fi
    \LPFigCycleMarks\LPFigCycleLabels
  \end{tikzpicture}}

%% file: figures/section2_bubble_tubes.tex
\ExplSyntaxOn
\NewDocumentCommand \Bu { } { \__bubble_read:nn { } }
\cs_new_protected:Npn \__bubble_read:nn #1#2
  {
    \peek_regex:nTF { [0-9] }
      { \__bubble_read:nn {#1#2} }
      { \BubbleTubePicture { \pic {bubble-#1#2}; } }
  }
\ExplSyntaxOff

\newcommand{\BubbleTubePicture}[1]{%
  \ensuremath{\vcenter{\hbox{%
    \begin{tikzpicture}[thick]
      \begin{scope}[scale=.4,transform shape]
        \coordinate (v1) at (-1.25,0);
        \coordinate (v2) at (0,.84);
        \coordinate (v3) at (1.25,0);
        \coordinate (v4) at (0,-.84);
        \draw[black!58,line width=.65pt] (v1)--(v2)--(v3)--(v4)--cycle;
        #1
      \end{scope}
      \foreach \i in {1,3}
        \fill (v\i) circle (1.25pt);
      \foreach \i in {2,4}{
        \fill[white] (v\i) circle (2.7pt);
        \draw[line width=.8pt] (v\i) ++(-1.75pt,-1.75pt) -- ++(3.5pt,3.5pt)
                              (v\i) ++(-1.75pt,1.75pt) -- ++(3.5pt,-3.5pt);
      }
      \foreach \i/\pos in {1/left,2/above,3/right,4/below}
        \node[font=\footnotesize,inner sep=0.7pt,\pos=4pt] at (v\i) {$\i$};
    \end{tikzpicture}%
  }}}}

\tikzset{
  bubble-1/.pic={\draw (v1) circle (.22);},
  bubble-2/.pic={\draw (v2) circle (.22);},
  bubble-3/.pic={\draw (v3) circle (.22);},
  bubble-4/.pic={\draw (v4) circle (.22);},
  bubble-12/.pic={
    \draw[rotate around={33.9:(-.625,.42)}]
      (-.625,.42) ellipse (.98 and .30);},
  bubble-23/.pic={\pic[xscale=-1] {bubble-12};},
  bubble-34/.pic={\pic[rotate=180] {bubble-12};},
  bubble-41/.pic={\pic[yscale=-1] {bubble-12};},
  bubble-123/.pic={
    \draw (-1.37,.18) -- (-.15,1)
      .. controls (-.05,1.07) and (.05,1.07) .. (.15,1)
      -- (1.37,.18) .. controls (1.61,.02) and (1.37,-.34) .. (1.13,-.18)
      -- (.13,.49) .. controls (.05,.55) and (-.05,.55) .. (-.13,.49)
      -- (-1.13,-.18) .. controls (-1.37,-.34) and (-1.61,.02) .. (-1.37,.18)
      -- cycle;},
  bubble-234/.pic={
    \draw (-.12,.66) .. controls (-.36,.82) and (-.12,1.18) .. (.12,1.02)
      -- (1.37,.18) .. controls (1.51,.09) and (1.51,-.09) .. (1.37,-.18)
      -- (.12,-1.02) .. controls (-.12,-1.18) and (-.36,-.82) .. (-.12,-.66)
      -- (.74,-.08) .. controls (.82,-.03) and (.82,.03) .. (.74,.08)
      -- cycle;},
  bubble-341/.pic={\pic[yscale=-1] {bubble-123};},
  bubble-412/.pic={\pic[xscale=-1] {bubble-234};},
  bubble-1234/.pic={
    \draw[rounded corners=5pt] (-1.64,0) -- (0,1.10) -- (1.64,0) -- (0,-1.10) -- cycle;}
}

\newcommand{\BuPaths}{%
  \ensuremath{%
    \tikzset{bubble-spanning/.pic={%
      \draw[black,thick] (-1.47,0)
        .. controls (-1.47,.12) and (-1.39,.18) .. (-1.24,.27)
        -- (-.17,.99) .. controls (-.06,1.07) and (.06,1.07) .. (.17,.99)
        -- (1.36,.19) .. controls (1.52,.08) and (1.52,-.08) .. (1.36,-.19)
        -- (.18,-.99) .. controls (.06,-1.08) and (-.11,-1.06) .. (-.18,-.94)
        .. controls (-.29,-.68) and (-.32,-.43) .. (-.47,-.30)
        .. controls (-.66,-.14) and (-.96,-.15) .. (-1.21,-.20)
        .. controls (-1.38,-.23) and (-1.47,-.14) .. (-1.47,0) -- cycle;}}%
    \BubbleTubePicture{\pic {bubble-spanning};},\text{         }
    \BubbleTubePicture{\pic[yscale=-1] {bubble-spanning};} ,\text{         }
    \BubbleTubePicture{\pic[xscale=-1,yscale=-1] {bubble-spanning};} ,\text{         }
    \BubbleTubePicture{\pic[xscale=-1] {bubble-spanning};}}}

%% file: figures/section2_figures.tex
\newcommand{\SecTwoPath}[4][1]{%
  \draw[line width=.6pt] (0,0)--({.62*(#2-1)},0);
  \foreach \a/\b in {#3}{%
    \pgfmathsetmacro{\h}{.17+.105*(\b-\a)}
    \pgfmathsetmacro{\m}{.20+.04*(\b-\a)}
    \ifnum#1=0 \pgfmathsetmacro{\m}{.13+.09*(\b-\a)}\fi
    \ifnum\a=\b
      \draw[solid,line width=.65pt] ({.62*(\a-1)},0) circle (.17);
    \else
      \draw[solid,line width=.65pt,rounded corners=6pt]
        ({.62*(\a-1)-\m},-\h) rectangle ({.62*(\b-1)+\m},\h);
    \fi
  }
  \ifnum#4=1
    \draw[red!75!black,line width=.75pt,rounded corners=13pt]
      (-.29,{-.20-.105*#2}) rectangle ({.62*(#2-1)+.29},{.20+.105*#2});
  \fi
  \foreach \k in {1,...,#2}{%
    \ifodd\k
      \fill ({.62*(\k-1)},0) circle (1.7pt);
    \else
      \fill[white] ({.62*(\k-1)},0) circle (.08);
      \draw[solid,line width=.55pt] ({.62*(\k-1)-.10},-.10)--({.62*(\k-1)+.10},.10)
                                  ({.62*(\k-1)-.10},.10)--({.62*(\k-1)+.10},-.10);
    \fi
    \ifnum#1=1 \node[font=\scriptsize,inner sep=0pt] at ({.62*(\k-1)},-.67) {$\k$}; \fi
  }
}

\newcommand{\SecTwoPathSimple}[4][1]{%
  \draw[line width=.6pt] (0,0)--({.62*(#2-1)},0);
  \foreach \a/\b in {#3}{%
    \pgfmathsetmacro{\h}{.17+.105*(\b-\a)}
    \pgfmathsetmacro{\m}{.20+.04*(\b-\a)}
    \ifnum#1=0 \pgfmathsetmacro{\m}{.13+.09*(\b-\a)}\fi
    \ifnum\a=\b
      \draw[solid,line width=.65pt] ({.62*(\a-1)},0) circle (.17);
    \else
      \draw[solid,line width=.65pt,rounded corners=6pt]
        ({.62*(\a-1)-\m},-\h) rectangle ({.62*(\b-1)+\m},\h);
    \fi
  }
  \ifnum#4=1
    \draw[red!75!black,line width=.75pt,rounded corners=13pt]
      (-.29,{-.20-.105*#2}) rectangle ({.62*(#2-1)+.29},{.20+.105*#2});
  \fi
  \foreach \k in {1,...,#2}{%
    \fill ({.62*(\k-1)},0) circle (1.7pt);
    \ifnum#1=1 \node[font=\scriptsize,inner sep=0pt] at ({.62*(\k-1)},-.67) {$\k$}; \fi
  }
}

\newcommand{\SecTwoLiftPath}[3]{%
  \draw[solid,line width=.6pt] (0,0)--({1.24*(#1-1)},0);
  \foreach \a/\b in {#2}{%
    \ifnum\a=\b
      \draw[solid,line width=.65pt] ({1.24*(\a-1)},0) circle (.17);
    \else
      \pgfmathsetmacro{\h}{.23+.12*(\b-\a)}
      \pgfmathsetmacro{\m}{.21+.10*(\b-\a)}
      \draw[solid,line width=.65pt,rounded corners=8pt]
        ({1.24*(\a-1)-\m},-\h) rectangle ({1.24*(\b-1)+\m},\h);
    \fi
  }
  \ifnum#3=1
    \draw[solid,red!75!black,line width=.75pt,rounded corners=13pt]
      (-.64,{-.36-.12*#1}) rectangle ({1.24*(#1-1)+.64},{.36+.12*#1});
  \fi
  \foreach \k in {1,...,#1}{%
    \ifodd\k
      \fill ({1.24*(\k-1)},0) circle (1.7pt);
    \else
      \fill[white] ({1.24*(\k-1)},0) circle (.08);
      \draw[solid,line width=.55pt] ({1.24*(\k-1)-.10},-.10)--({1.24*(\k-1)+.10},.10)
                                  ({1.24*(\k-1)-.10},.10)--({1.24*(\k-1)+.10},-.10);
    \fi
    \node[font=\scriptsize,inner sep=0pt] at ({1.24*(\k-1)},{-.54-.12*#1}) {$\k$};
    \ifnum\k<#1
      \pgfmathtruncatemacro{\nextk}{\k+1}
      \draw[solid,fill=white,line width=.6pt] ({1.24*(\k-1)+.62},0) circle (.065);
      \node[font=\scriptsize,inner sep=0pt] at ({1.24*(\k-1)+.62},{-.54-.12*#1}) {$b_{\k\nextk}$};
    \fi
  }
}

\newcommand{\SecTwoLift}{%
\begin{tikzpicture}[font=\small]
  \begin{scope} \SecTwoPath{3}{1/2,3/3}{0}
    \node at (.62,.80) {$\widetilde G$}; \end{scope}
  \node at (3,0) {$\longrightarrow$};
  \begin{scope}[xshift=4.7cm] \SecTwoLiftPath{3}{1/2,3/3}{0}
    \node at (1.24,.80) {$\widehat G$}; \end{scope}
\end{tikzpicture}}

\newcommand{\SecTwoInterval}{%
\begin{tikzpicture}[font=\small]
  \draw[thick] (0,0)--(6.4,0);
  \fill (0,0) circle (2pt); \fill (6.4,0) circle (2pt);
  \node[above=5pt] at (0,0) {$\tau$};
  \node[above=5pt] at (6.4,0) {$\tau^\prime$};
  \begin{scope}[shift={(-.62,-1.05)}] \SecTwoPath{3}{1/1,2/2,3/3,1/2}{1} \end{scope}
  \begin{scope}[shift={(5.78,-1.05)}] \SecTwoPath{3}{1/1,2/2,3/3,2/3}{1} \end{scope}
  \node at (3.2,-1.05) {\textit{b}-tubings on $\widetilde G$};
  \node at (0,-2.1) {$\big\downarrow$};
  \node at (6.4,-2.1) {$\big\downarrow$};
  \begin{scope}[shift={(-1.24,-3.15)}] \SecTwoLiftPath{3}{1/1,2/2,3/3,1/2}{1} \end{scope}
  \begin{scope}[shift={(5.16,-3.15)}] \SecTwoLiftPath{3}{1/1,2/2,3/3,2/3}{1} \end{scope}
  \node[align=center] at (3.2,-3.15) {\textit{u}-tubings\\on $\widehat G$};
\end{tikzpicture}}

%% file: figures/Feynman1.tex
\begin{tikzpicture}[scale=1.2]
    \coordinate (A1) at (0,0);
    \coordinate (B1) at (2,0);
    \draw[thick] (A1) -- (B1);
    \fill[black] (A1) circle (2pt) node[below] {$X_1$};
    \fill[black] (B1) circle (2pt) node[below] {$X_2$};
        \node at ($(A1)!0.5!(B1)$) [below] {$Y_{12}$};
    
        \coordinate (A2) at (-1,1);
    \coordinate (B2) at (3,1);
    \draw[thick,gray] (A2) -- (B2);
    
            \coordinate (A3) at (-1/2,1);
    \coordinate (B3) at (0,1);
        \coordinate (C3) at (1/2,1);
    \draw[thick,gray] (A1) -- (A3);
        \draw[thick,gray] (A1) -- (B3);
            \draw[thick,gray] (A1) -- (C3);
            
                        \coordinate (A4) at (3/2,1);
    \coordinate (B4) at (2,1);
        \coordinate (C4) at (5/2,1);
    \draw[thick,gray] (B1) -- (A4);
        \draw[thick,gray] (B1) -- (B4);
            \draw[thick,gray] (B1) -- (C4);

\end{tikzpicture}

%% file: figures/Feynman2.tex
\begin{tikzpicture}[scale=1.2]
    \coordinate (A1) at (0,0);
    \coordinate (B1) at (2,0);

	\draw[thick] (A1) to [bend left=30] (B1);
    \draw[thick] (A1) to [bend right=30] (B1);

        \coordinate (A2) at (-1,1);
    \coordinate (B2) at (3,1);
    \draw[thick,gray] (A2) -- (B2);
    
            \coordinate (A3) at (-1/2,1);
    \coordinate (B3) at (0,1);
        \coordinate (C3) at (1/2,1);
    \draw[thick,gray] (A1) -- (A3);
        \draw[thick,gray] (A1) -- (B3);
            \draw[thick,gray] (A1) -- (C3);
            
                        \coordinate (A4) at (3/2,1);
    \coordinate (B4) at (2,1);
        \coordinate (C4) at (5/2,1);
    \draw[thick,gray] (B1) -- (A4);
        \draw[thick,gray] (B1) -- (B4);
            \draw[thick,gray] (B1) -- (C4);
                    \node[] at (1,0.6) {$Y_{12}$};
            \node[] at (1,-0.56) {$Y_{21}$};
                \fill[black] (A1) circle (2pt) node[below] {$X_1$};
    \fill[black] (B1) circle (2pt) node[below] {$X_2$};

\end{tikzpicture}

%% file: figures/section3_vertex_order.tex
\begin{tikzpicture}[font=\small]
 \node at (-3.1,2.15) {Maximal u-tubing};
 \draw[draw=auxred,line width=.8pt,rounded corners=12pt]
  (-6.18,-.78) rectangle (-.02,1.14);
 \draw[draw=tubeblue,line width=.8pt,rounded corners=10pt]
  (-5.95,-.50) rectangle (-2.45,.82);
 \foreach \x in {-5.4,-3.0,-.6}
  \draw[draw=tubepurple,line width=.8pt] (\x,.15) ellipse (.32 and .45);
 \draw[line width=.65pt] (-5.4,.15)--(-.6,.15);
 \foreach \x/\v in {-5.4/1,-4.2/2,-3.0/3,-1.8/4,-.6/5}{
  \fill (\x,.15) circle (1.8pt);
  \node[below=3pt,inner sep=0pt] at (\x,.15) {$\v$};}
 \node at (3.2,2.15) {Bijection $\phi_\tau$};
 \node[inner sep=0pt] at (3.2,.12) {%
  \begin{tabular}{c@{\qquad}c@{\qquad}c}
   \toprule
   $T$ & $\phi_\tau(T)$\\
   \midrule
   $\{1\}$ & $1$\\
   $\{1,2,3\}$ & $2$\\
   $\{3\}$ & $3$\\
   $\{1,2,3,4,5\}$ & $4$\\
   $\{5\}$ & $5$\\
   \bottomrule
  \end{tabular}};
\end{tikzpicture}

%% file: figures/section2_uvsb.tex
\begin{tikzpicture}
  \begin{scope}[xshift=0cm] \SecTwoPathSimple{3}{1/2}{1}
    \node[font=\small] at (.62,-1.02) {(a) \textit{u}-tubing}; \end{scope}
  \begin{scope}[xshift=3.05cm] \SecTwoPathSimple{3}{1/1,1/2}{1}
    \node[font=\small] at (.62,-1.02) {(b) maximal \textit{u}}; \end{scope}
  \begin{scope}[xshift=6.1cm] \SecTwoPathSimple{3}{1/2,3/3}{1}
    \node[font=\small] at (.62,-1.02) {(c) \textit{b}-tubing}; \end{scope}
  \begin{scope}[xshift=9.15cm] \SecTwoPathSimple{3}{1/1,2/2,3/3,1/2}{1}
    \node[font=\small] at (.62,-1.02) {(d) maximal \textit{b}}; \end{scope}
\end{tikzpicture}

%% file: figures/extend2.tex
\begin{tikzpicture}[scale=1.2]
    \coordinate (A1) at (0,0);
    \coordinate (B1) at (1,0);
    \coordinate (C1) at (2,0);
    \draw[thick] (A1) -- (B1)-- (C1);
    \draw (B1) node[line width=1pt] {$\times$};
    \fill[black] (A1) circle (2pt);
    \fill[black] (C1) circle (2pt);
    \node[] at (0,-0.23) {$1$};
    \node[] at(1,-0.23) {$(12)$};
    \node[] at (2,-0.23) {$2$};
\end{tikzpicture}

%% file: figures/extend21.tex
\begin{tikzpicture}[scale=1]
    \coordinate (A1) at (0,0);
    \coordinate (B1) at (1,0);
    \coordinate (C1) at (2,0);
    \draw[thick] (A1) -- (B1)-- (C1);
    \draw[thick, black] (0,0) ellipse (0.15cm and 0.15cm);
    \draw (B1) node[line width=1pt] {$\times$};
    \fill[black] (A1) circle (2pt);
    \fill[black] (C1) circle (2pt);
\end{tikzpicture}

%% file: figures/extend23.tex
\begin{tikzpicture}[scale=1]
    \coordinate (A1) at (0,0);
    \coordinate (B1) at (1,0);
    \coordinate (C1) at (2,0);
    \draw[thick] (A1) -- (B1)-- (C1);
    
    \draw[thick, black] (B1) ellipse (0.15cm and 0.15cm);
  
    \draw (B1) node[line width=1pt] {$\times$};
    \fill[black] (A1) circle (2pt);
    \fill[black] (C1) circle (2pt);
\end{tikzpicture}

%% file: figures/extend22.tex
\begin{tikzpicture}[scale=1]
    \coordinate (A1) at (0,0);
    \coordinate (B1) at (1,0);
    \coordinate (C1) at (2,0);
    \draw[thick] (A1) -- (B1)-- (C1);

    \draw[thick, black] (C1) ellipse (0.15cm and 0.15cm);

    \draw (B1) node[line width=1pt] {$\times$};
    \fill[black] (A1) circle (2pt);
    \fill[black] (C1) circle (2pt);
\end{tikzpicture}

%% file: figures/extend213.tex
\begin{tikzpicture}[scale=1]
    \coordinate (A1) at (0,0);
    \coordinate (B1) at (1,0);
    \coordinate (C1) at (2,0);
    \draw[thick] (A1) -- (B1)-- (C1);
    \draw[thick, black] (1/2,0) ellipse (0.75cm and 0.25cm);

    \draw (B1) node[line width=1pt] {$\times$};
    \fill[black] (A1) circle (2pt);
    \fill[black] (C1) circle (2pt);
\end{tikzpicture}

%% file: figures/extend223.tex
\begin{tikzpicture}[scale=1]
    \coordinate (A1) at (0,0);
    \coordinate (B1) at (1,0);
    \coordinate (C1) at (2,0);
    \draw[thick] (A1) -- (B1)-- (C1);
    \draw[thick, black] (3/2,0) ellipse (0.75cm and 0.25cm);
    \draw (B1) node[line width=1pt] {$\times$};
    \fill[black] (A1) circle (2pt);
    \fill[black] (C1) circle (2pt);
\end{tikzpicture}

%% file: figures/extend2123.tex
\begin{tikzpicture}[scale=1]
    \coordinate (A1) at (0,0);
    \coordinate (B1) at (1,0);
    \coordinate (C1) at (2,0);
    \draw[thick] (A1) -- (B1)-- (C1);
    \draw[thick, black] (B1) ellipse (1.25 cm and 0.25 cm);
    \draw (B1) node[line width=1pt] {$\times$};
    \fill[black] (A1) circle (2pt);
    \fill[black] (C1) circle (2pt);
\end{tikzpicture}

%% file: figures/section3_tree_graph_example.tex
\begin{tikzpicture}[font=\small] 
\begin{scope}[xshift=-5.5cm]
    \node[circle, fill, inner sep=1pt] (A) at (0,0) {};
    \node[circle, fill, inner sep=1pt] (B) at (1,0) {};
    \node[circle, fill, inner sep=1pt] (C) at (2,0) {};
    \node[circle, fill, inner sep=1pt] (D) at (3,0) {};
    \node[circle, fill, inner sep=1pt] (F) at (2,1) {};
    \node[circle, fill, inner sep=1pt] (E) at (1,1) {};

    \node [below] at (A) {$1$};
    \node [below] at (B) {$2$};
    \node [below] at (C) {$3$};
    \node [below] at (D) {$4$};
    \node [above] at (E) {$5$};
    \node [above] at (F) {$6$};
    \draw[gray, thick] (A) -- (B) -- (C) -- (D); 
    \draw[gray, thick] (E) -- (B);
    \draw[gray, thick] (F) -- (C);
\end{scope}

\begin{scope}
    \node[circle, fill, inner sep=1pt] (A) at (0,0) {};
    \node[circle, fill, inner sep=1pt] (B) at (1,0) {};
    \node[circle, fill, inner sep=1pt] (C) at (2,0) {};
    \node[circle, fill, inner sep=1pt] (D) at (3,0) {};
    \node[circle, fill, inner sep=1pt] (F) at (2,1) {};
    \node[circle, fill, inner sep=1pt] (E) at (1,1) {};

    \node [below] at (A) {$1$};
    \node [below] at (B) {$2$};
    \node [below] at (C) {$3$};
    \node [below] at (D) {$4$};
    \node [above] at (E) {$5$};
    \node [above] at (F) {$6$};
    \draw[gray, thick] (A) -- (B) -- (C) -- (D); 
    \draw[gray, thick] (E) -- (B);
    \draw[gray, thick] (F) -- (C);
    \draw (A) circle [radius=0.1cm];
    \draw (C) circle [radius=0.1cm];
    \draw (E) circle [radius=0.1cm];
    \draw (2.3,-0.2) arc (0:-180:0.3cm);
    \draw (2.3,-0.2) -- (2.3,1.2);
    \draw (1.7,-0.2) -- (1.7,1.2);
    
    \draw (2.3,1.2) arc (0:180:0.3cm);

    \draw[red] (1.4,1) arc (180:60:0.6cm) coordinate (G);
    \draw[red] (1.4,1) -- (1.4,0) arc (-180:-90:0.6cm) -- (2,-0.6) -- (3,-0.6) arc (-90:30:0.5cm) -- (G);
\end{scope}    

\begin{scope}[xshift=5.5cm]
    \node[circle, fill, inner sep=1pt] (A) at (0,0) {};
    \node[circle, fill, inner sep=1pt] (B) at (1,0) {};
    \node[circle, fill, inner sep=1pt] (C) at (2,0) {};
    \node[circle, fill, inner sep=1pt] (D) at (3,0) {};
    \node[circle, fill, inner sep=1pt] (F) at (2,1) {};
    \node[circle, fill, inner sep=1pt] (E) at (1,1) {};

    \node [below] at (A) {$1$};
    \node [below] at (B) {$2$};
    \node [below] at (C) {$3$};
    \node [below] at (D) {$4$};
    \node [above] at (E) {$5$};
    \node [above] at (F) {$6$};
    \draw[gray, thick] (A) -- (B) -- (C) -- (D); 
    \draw[gray, thick] (E) -- (B);
    \draw[gray, thick] (F) -- (C);
    \draw (A) circle [radius=0.1cm];
    \draw (C) circle [radius=0.1cm];
    \draw (E) circle [radius=0.1cm];
    \draw (2.3,-0.2) arc (0:-180:0.3cm);
    \draw (2.3,-0.2) -- (2.3,1.2);
    \draw (1.7,-0.2) -- (1.7,1.2);
    
    \draw (2.3,1.2) arc (0:180:0.3cm);

    \draw[red, rounded corners] (-0.2, -0.55) rectangle (2.5, 1.55);
\end{scope}    
\end{tikzpicture}

%% file: figures/app_proofLP.tex
\begin{tikzpicture}[font=\small,line width=.65pt]

 \begin{scope}[xshift=-3.1cm]
  \draw[line width=1.4pt] (-1.5,0)--(1.5,0);
  \draw (-1.5,0)--(-2.05,.7) (1.5,0)--(2.05,.7) (0,0)--(0,-.7);
  \draw[fill=white] (-2.1,.8) ellipse (.46 and .28);
  \draw[fill=white] (2.1,.8) ellipse (.46 and .28);
  \draw[fill=white] (0,-.9) ellipse (.48 and .28);
  
  \node at (-2.1,.8) {$L_i$};
  \node at (2.1,.8) {$L_j$};
  \node at (0,-.9) {$J$};
  \node at (-1.5,0) {$\bullet$};
  \node at (1.5,0) {${\bullet}$};
  \node[below] at (-1.5,0) {$i$};
  \node[below] at (1.5,0) {$j$};
  
  \fill (0,0) circle (1.65pt);
  \node[fill=white,inner sep=1pt] at (-.63,0) {$\cdots$};
  \node[fill=white,inner sep=1pt] at (.63,0) {$\cdots$};
  \node at (0,.25) {$p$};
  
  \draw[solid,rounded corners=10pt] (-.98,-1.3) rectangle (.98,.54);
  \draw[solid,rounded corners=10pt,red] (-2.7,-1.7) rectangle (1.2,1.25);
  \node[red] at (-2.3,1.5){$T$};

  \draw[solid,rounded corners=10pt,blue] (-1.2,-1.5) rectangle (2.7,1.5);
  \node[blue] at (2.5,-1.7){$T^\prime$};

  \draw[solid,rounded corners=10pt] (-3,-2) rectangle (3,2);
  \node at (3.2,2) {$U$};

  \node at (6,0) {
  $\begin{aligned}
      &L_i=T\backslash (T^\prime\cup i),\\
      &L_j=T^\prime\backslash (T\cup j),\\
      &J=(T\cap T')\backslash p,\\
      &R=L_i\cup L_j\cup p\cup J
  \end{aligned}$
  };

 \end{scope}
 \end{tikzpicture}

%% file: figures/section3_P3_example.tex
\begin{tikzpicture}[font=\small]

    \node[circle, fill, inner sep=1pt] (A) at ({4*cos(72+90)},{4*sin(72+90)}) {};
    \node[circle, fill, inner sep=1pt] (B) at ({4*cos(2*72+90)},{4*sin(2*72+90)}) {};
    \node[circle, fill, inner sep=1pt] (C) at ({4*cos(3*72+90)},{4*sin(3*72+90)}) {};
    \node[circle, fill, inner sep=1pt] (D) at ({4*cos(4*72+90)},{4*sin(4*72+90)}) {};
    \node[circle, fill, inner sep=1pt] (E) at ({4*cos(5*72+90)},{4*sin(5*72+90)}) {};
    \draw (A) -- (B) -- (C) -- (D) -- (E) -- (A);
    
    \begin{scope}[xshift=-3.2cm, yshift=-3.9cm]
    \SecTwoPathSimple{3}{1/1,1/2}{1}
    \end{scope}

    \begin{scope}[xshift=2.2cm, yshift=-3.9cm]
    \SecTwoPathSimple{3}{2/2,1/2}{1}
    \end{scope}

    \begin{scope}[xshift=4.2 cm, yshift=1.3cm]
    \SecTwoPathSimple{3}{2/2,2/3}{1}
    \end{scope}

    \begin{scope}[xshift=-0.6cm, yshift=4.9cm]
    \SecTwoPathSimple{3}{3/3,2/3}{1}
    \end{scope}
    
    \begin{scope}[xshift=-5.5cm, yshift=1.3cm]
    \SecTwoPathSimple{3}{3/3,1/1}{1}
    \end{scope}
    
\end{tikzpicture}

%% file: figures/triangle_cluster_hexagon.tex
\begin{tikzpicture}[font=\small,scale=0.8,
  clusterframe/.style={minimum width=22mm,minimum height=23mm,inner sep=0pt},
  cvertex/.style={fill=white,inner sep=.4pt,font=\small},
  singlet/.style={draw=red!85!black,line width=.9pt},
  pairtube/.style={draw=red!85!black,line width=.9pt},
  cfulltube/.style={draw=red!85!black,fill=white,line width=.8pt},
  mutation/.style={draw=black!65,line width=.75pt}]
 \def\CThreeTubing#1#2#3#4{%
  \coordinate (v1) at (0,.42);
  \coordinate (v2) at (-.5,-.38);
  \coordinate (v3) at (.5,-.38);
  \draw[cfulltube] (0,.02) ellipse[x radius=1.02cm,y radius=.88cm];
  \draw[black!70] (v1)--(v2)--(v3)--cycle;
  \ifnum#2>0
   \coordinate (pairmid) at ($(v#2)!.5!(v#3)$);
   \begin{scope}[shift={(pairmid)},rotate=#4]
    \draw[pairtube] (-.47,-.26)--(.47,-.26)
      arc[start angle=-90,end angle=90,radius=.26cm]
      --(-.47,.26) arc[start angle=90,end angle=270,radius=.26cm]--cycle;
   \end{scope}
  \fi
  \ifnum#1>0
   \draw[singlet] (v#1) circle[radius=.18cm];
  \fi
  \foreach \v in {1,2,3}{\node[cvertex] at (v\v) {$\v$};}
 }
 \node[clusterframe] (c1) at (0,4) {};
 \node[clusterframe] (c2) at (3.9,2) {};
 \node[clusterframe] (c3) at (3.9,-2) {};
 \node[clusterframe] (c4) at (0,-4) {};
 \node[clusterframe] (c5) at (-3.9,-2) {};
 \node[clusterframe] (c6) at (-3.9,2) {};
 \draw[mutation] (c1)--(c2);
 \draw[mutation] (c2)--(c3);
 \draw[mutation] (c3)--(c4);
 \draw[mutation] (c4)--(c5);
 \draw[mutation] (c5)--(c6);
 \draw[mutation] (c6)--(c1);
 \foreach \from/\to/\s/\a/\b/\ang/\dx/\dy in {c1/c2/0/1/2/58/.35/.75,c2/c3/2/0/0/0/.9/0,c3/c4/0/2/3/0/.35/-.75,c4/c5/3/0/0/0/-.35/-.75,c5/c6/0/1/3/-58/-.9/0,c6/c1/1/0/0/0/-.35/.75}{
  \path (\from)--(\to) coordinate[midway] (edgemid);
  \coordinate (edgelabel) at ($(edgemid)+(\dx,\dy)$);
  \begin{scope}[shift={(edgelabel)},scale=.55,
    singlet/.append style={draw=blue!80!black},
    pairtube/.append style={draw=blue!80!black},
    cfulltube/.append style={draw=blue!80!black},
    cvertex/.append style={font=\fontsize{6}{7}\selectfont,inner sep=.15pt}]
   \CThreeTubing{\s}{\a}{\b}{\ang}
  \end{scope}
 }
 \begin{scope}[yshift=2mm,cfulltube/.append style={draw=violet!85!black}]
  \CThreeTubing{0}{0}{0}{0}
  \node[font=\small] at (0,-1.1) {$O_{123}$};
 \end{scope}
 \foreach \c/\s/\a/\b/\ang in {c1/1/1/2/58,c2/2/1/2/58,c3/2/2/3/0,c4/3/2/3/0,c5/3/1/3/-58,c6/1/1/3/-58}{
  \begin{scope}[shift={(\c)},yshift=2mm]
   \CThreeTubing{\s}{\a}{\b}{\ang}
   \node[font=\small] at (0,-1.1) {$\{O_{\s},O_{\a\b};O_{123}\}$};
  \end{scope}
 }
\end{tikzpicture}

%% file: figures/bubble_graphs.tex
\begin{tikzpicture}[font=\small,line width=.65pt,
  physical/.style={circle,fill=black,inner sep=1.7pt},
  edgepoint/.style={inner sep=0pt,fill=white},
  auxiliary/.style={circle,draw,fill=white,inner sep=1.8pt}]
 \begin{scope}
  \coordinate (u) at (0,0);
  \coordinate (v) at (2.4,0);
  \draw (u) .. controls (.55,1.2) and (1.85,1.2) .. (v);
  \draw (u) .. controls (.55,-1.2) and (1.85,-1.2) .. (v);
  \node[physical,label=left:$X_1$] at (u) {};
  \node[physical,label=right:$X_2$] at (v) {};
  \node at (1.2,1.13) {$Y_a$};
  \node at (1.2,-1.13) {$Y_b$};
  \node at (1.2,-1.72) {$G$};
 \end{scope}
 \node at (3.55,0) {$\longrightarrow$};
 \begin{scope}[xshift=4.65cm]
  \coordinate (a1) at (0,0);
  \coordinate (a2) at (1.35,1);
  \coordinate (a3) at (2.7,0);
  \coordinate (a4) at (1.35,-1);
  \draw (a1)--(a2)--(a3)--(a4)--cycle;
  \node[physical,label=left:$1$] at (a1) {};
  \node[edgepoint,label=above:$2$] at (a2) {$\times$};
  \node[physical,label=right:$3$] at (a3) {};
  \node[edgepoint,label=below:$4$] at (a4) {$\times$};
  \node at (1.35,-1.72) {$\widetilde G$};
 \end{scope}
 \node at (8.55,0) {$\longrightarrow$};
 \begin{scope}[xshift=9.85cm]
  \coordinate (c1) at (0,0);
  \coordinate (c2) at (1.65,1);
  \coordinate (c3) at (3.3,0);
  \coordinate (c4) at (1.65,-1);
  \draw (c1)--(c2)--(c3)--(c4)--cycle;
  \node[physical,label=left:$1$] at (c1) {};
  \node[edgepoint,label=above:$2$] at (c2) {$\times$};
  \node[physical,label=right:$3$] at (c3) {};
  \node[edgepoint,label=below:$4$] at (c4) {$\times$};
  \node[auxiliary,label=above left:$b_{12}$] at (.825,.5) {};
  \node[auxiliary,label=above right:$b_{23}$] at (2.475,.5) {};
  \node[auxiliary,label=below right:$b_{34}$] at (2.475,-.5) {};
  \node[auxiliary,label=below left:$b_{41}$] at (.825,-.5) {};
  \node at (1.65,-1.72) {$\widehat G$};
 \end{scope}
\end{tikzpicture}

%% file: figures/bubble_tree_flip.tex
\begin{tikzpicture}
  \foreach \shiftx/\mid/\angle/\lab in {0/1/33.9/{\widehat T=\widehat{12}},
                                         4.55/3/-33.9/{\widehat T'=\widehat{23}}}{
    \begin{scope}[xshift=\shiftx cm]
      \LPFigCycle
      \begin{scope}[shift={(c\mid)},rotate=\angle]
        \draw[lp exchanged tube] (0,0) ellipse [x radius=.99cm,y radius=.255cm];
      \end{scope}
      \LPFigCycleMarks\LPFigCycleLabels
      \node[lp panel label] at (0,-1.77) {$\lab$};
    \end{scope}}
  \node at (2.275,0) {$\longleftrightarrow$};
  \begin{scope}[xshift=8.90cm]
    \LPFigCycle
    \draw[lp union] (-1.26,-.20) -- (1.26,-.20)
      .. controls (1.48,-.20) and (1.53,-.01) .. (1.36,.16)
      -- (.17,1.00) .. controls (.06,1.08) and (-.06,1.08) .. (-.17,1.00)
      -- (-1.36,.16) .. controls (-1.53,-.01) and (-1.48,-.20) .. (-1.26,-.20)
      -- cycle;
    \draw[lp union path] (c1)--(c2)--(c3);
    \LPFigCycleMarks\LPFigCycleLabels
    \node[lp panel label] at (0,-1.77) {$\widehat T\cup\widehat T'=\widehat{123}$};
  \end{scope}
\end{tikzpicture}

%% file: figures/bubble_cycle_flip.tex
\begin{tikzpicture}[scale=.90,transform shape]
  \foreach \panel/\shiftx in {1/0,2/4.55,3/8.70,4/12.72}{
    \begin{scope}[xshift=\shiftx cm]
      \LPFigCycle
      \ifcase\panel\relax
      \or
        \LPFigSpanningTube{1}
        \node[lp panel label] at (0,-1.77) {$\widehat G\setminus\{b_{41}\}$};
      \or
        \LPFigSpanningTube{-1}
        \node[lp panel label] at (0,-1.77) {$\widehat G\setminus\{b_{12}\}$};
      \else
        \draw[lp union,rounded corners=5pt] (0,1.12)--(1.61,0)--(0,-1.12)--(-1.61,0)--cycle;
        \ifnum\panel=3\relax
          \draw[lp union path] (c1)--(c0)--(c7);
          \node[lp panel label] at (0,-1.77) {$p_{\rm short}$};
        \else
          \draw[lp union path] (c1)--(c2)--(c3)--(c4)--(c5)--(c6)--(c7);
          \node[lp panel label] at (0,-1.77) {$p_{\rm long}$};
        \fi
      \fi
      \LPFigCycleMarks\LPFigCycleLabels
    \end{scope}}
  \node at (2.275,0) {$\longleftrightarrow$};
\end{tikzpicture}

%% file: figures/minor_tree_matchings.tex
\begin{tikzpicture}[font=\small]
  \foreach \r/\shiftx/\root in {0/0/q,1/5.8/u}{
    \begin{scope}[xshift=\shiftx cm]
      \coordinate (root) at (0,.54);
      \coordinate (boundary) at (0,1.26);
      \ifnum\r=0
        \draw[lp tube] (0,-.07) ellipse [x radius=2.13cm,y radius=1.17cm];
      \else
        \draw[lp tube] (0,.14) ellipse [x radius=2.13cm,y radius=1.39cm];
        \draw[lp match] (boundary)--(root);
        \LPFigMark{boundary}{2}
        \node[right=3pt,lp site label] at (boundary) {$b$};
      \fi
      \foreach \side/\idx/\pos in {-1/1/above left,1/d/above right}{
        \coordinate (child) at ({1.32*\side},-.43);
        \coordinate (aux) at ($(root)!.50!(child)$);
        \draw[lp context] (root)--(aux);
        \draw[lp match] (aux)--(child);
        \LPFigMark{aux}{2}
        \node[\pos=1pt,lp site label] at (aux) {$b_{\idx}$};
        \draw[lp context,densely dotted] (child)--++({.22*\side},-.38)
                                         (child)--++({-.19*\side},-.38);
        \node[fill=white,inner sep=1.4pt] at (child) {$v_{\idx}$};
      }
      \node[fill=white,inner sep=1.5pt] at (root) {$\root$};
      \node at (0,-.41) {$\cdots$};
      \ifnum\r=0
        \node[lp panel label] at (0,-1.60) {$r=0\qquad (-1)^{k-1}\LPFigWeightH_q$};
      \else
        \node[lp panel label] at (0,-1.60) {$r=1\qquad (-1)^k$};
      \fi
    \end{scope}}
\end{tikzpicture}

%% file: figures/minor_cycle_covers.tex
\begin{tikzpicture}[font=\footnotesize]
  \foreach \panel/\shiftx in {1/0,2/3.32,3/6.64,4/9.96}{
    \begin{scope}[xshift=\shiftx cm]
      \coordinate (L) at (-.92,.36); \coordinate (B) at (0,.36);
      \coordinate (R) at (.92,.36);
      \draw[lp tube] (0,-.035) ellipse [x radius=1.49cm,y radius=1.08cm];
      \ifnum\panel<3
        \tikzset{cycle edge/.style={lp context}}
      \else
        \tikzset{cycle edge/.style={draw=auxred,line width=.9pt}}
      \fi
      \draw[cycle edge] (L)--(R)
        (R) .. controls (1.25,.06) and (1.08,-.47) .. (.52,-.64)
        (L) .. controls (-1.25,.06) and (-1.08,-.47) .. (-.52,-.64);
      \draw[cycle edge,densely dotted] (-.52,-.64)
        .. controls (-.19,-.77) and (.19,-.77) .. (.52,-.64);
      \ifnum\panel=1 \draw[lp match] (L)--(B);\fi
      \ifnum\panel=2 \draw[lp match] (B)--(R);\fi
      \ifnum\panel=3
        \draw[->,>=stealth,auxred,line width=.95pt] (-.65,.36)--(-.29,.36);
        \draw[->,>=stealth,auxred,line width=.95pt] (.28,.36)--(.64,.36);
        \draw[->,>=stealth,auxred,line width=.9pt] (R) .. controls (1.25,.06) and (1.08,-.47) .. (.52,-.64);
      \fi
      \ifnum\panel=4
        \draw[->,>=stealth,auxred,line width=.95pt] (-.28,.36)--(-.64,.36);
        \draw[->,>=stealth,auxred,line width=.95pt] (.65,.36)--(.29,.36);
        \draw[->,>=stealth,auxred,line width=.9pt] (L) .. controls (-1.25,.06) and (-1.08,-.47) .. (-.52,-.64);
      \fi
      \node[fill=white,inner sep=1pt] at (L) {$v_i$};
      \node[fill=white,inner sep=1pt] at (R) {$v_{i+1}$};
      \LPFigMark{B}{2}
      \node[above=3pt,lp site label] at (B) {$b_i$};
      \ifnum\panel<3
        \node[lp panel label] at (0,-1.46) {$(-1)^\ell$};
      \else
        \node[lp panel label] at (0,-1.46) {$-1$};
      \fi
    \end{scope}}
\end{tikzpicture}

%% file: figures/b3_symmetric_flip.tex
\begin{tikzpicture}
  \foreach \panel/\shiftx in {1/0,2/6.7}{
    \begin{scope}[xshift=\shiftx cm]
      \foreach \i/\lab in {1/1,2/2,3/3,4/4,5/{\bar 1},6/{\bar 2},7/{\bar 3},8/{\bar 4}}{
        \coordinate (p\i) at ({90-45*(\i-1)}:1.48);
        \node[lp site label] at ({90-45*(\i-1)}:1.75) {$\lab$};}
      \fill[oldblue!6] (p1)--(p2)--(p5)--(p6)--cycle;
      \draw[black!70,line width=.75pt] (p1)--(p2)--(p3)--(p4)--(p5)--(p6)--(p7)--(p8)--cycle;
      \draw[oldblue,line width=1.25pt] (p2)--(p4) (p6)--(p8);
      \draw[black!75,line width=1.05pt,dash pattern=on 3pt off 1.5pt] (p1)--(p6) (p5)--(p2);
      \ifnum\panel=1
        \draw[auxred,line width=1.8pt] (p1)--(p5);
        \node[lp panel label] at (0,-2.19) {$\Delta_{1\bar 1}\ \longleftrightarrow\ O_{\widehat G\setminus\{b_{41}\}}$};
      \else
        \draw[auxred,line width=1.8pt] (p2)--(p6);
        \node[lp panel label] at (0,-2.19) {$\Delta_{2\bar 2}\ \longleftrightarrow\ O_{\widehat G\setminus\{b_{12}\}}$};
      \fi
      \foreach \i in {1,...,8} \fill (p\i) circle (1.45pt);
    \end{scope}}
  \node at (3.35,0) {$\longleftrightarrow$};
\end{tikzpicture}

%% file: amplitudes_refs.bib
@article{Mazzucchelli:2026joc,
    author = "Mazzucchelli, Elia",
    title = "{Positive Singularities and Volumes in Scattering Amplitudes}",
    eprint = "2608.15606",
    archivePrefix = "arXiv",
    primaryClass = "hep-th",
    month = "8",
    year = "2026"
}

@article{MacDonald:2026kvs,
    author = "MacDonald, S{\'e}bastien",
    title = "{Geometry of classical Magnus amplitudes}",
    eprint = "2612.17555",
    archivePrefix = "arXiv",
    primaryClass = "hep-th",
    reportNumber = "QMUL-PH-26-46",
    month = "12",
    year = "2026"
}

@article{Dixon:2026sjg,
    author = "Dixon, Lance J. and Dulat, Falko",
    title = "{The Seven-Loop Six-Gluon NMHV Amplitude in Planar ${\cal N}=4$ Super-Yang-Mills Theory}",
    eprint = "2612.16365",
    archivePrefix = "arXiv",
    primaryClass = "hep-th",
    reportNumber = "SLAC--PUB--17551",
    month = "12",
    year = "2026"
}

@article{He:2026rpw,
    author = "He, Song and Li, Xiang and Su, Yong-Xiang and Zhu, Fan",
    title = "{Tropical and Stringy Integrals for In-In Correlators}",
    eprint = "2608.19720",
    archivePrefix = "arXiv",
    primaryClass = "hep-th",
    month = "8",
    year = "2026"
}

@article{Devadoss2010DeformationsOB,
  title={Deformations of bordered Riemann surfaces and associahedral polytopes},
  author={Satyan L. Devadoss and Timothy Heath and Cid Vipismakul},
  journal={arXiv: Algebraic Geometry},
  year={2010},
  eprint={1002.1676},
  url={https://api.semanticscholar.org/CorpusID:115159404}
}

@article{gross2016canonicalbasesclusteralgebras,
      title={Canonical bases for cluster algebras}, 
      author={Mark Gross and Paul Hacking and Sean Keel and Maxim Kontsevich},
      year={2016},
      eprint={1411.1394},
      archivePrefix={arXiv},
      primaryClass={math.AG},
      url={https://arxiv.org/abs/1411.1394}, 
}

@article{glew2026positivitygraphlaurentphenomenon,
      title={Positivity for graph Laurent phenomenon algebras}, 
      author={Ross Glew},
      year={2026},
      eprint={2610.08914},
      archivePrefix={arXiv},
      primaryClass={math.CO},
      url={https://arxiv.org/abs/2610.08914}, 
}

@article{daisey2026linearlaurentphenomenonalgebras,
      title={Linear Laurent phenomenon algebras are of finite type}, 
      author={Oliver Daisey},
      year={2026},
      eprint={2610.17441},
      archivePrefix={arXiv},
      primaryClass={math.CO},
      url={https://arxiv.org/abs/2610.17441}, 
}

@article{Kaufman:2026zrn,
    author = "Kaufman, Dani and Spradlin, Marcus and Volovich, Anastasia and Yan, Kai",
    title = "{Cluster Algebras, Cube Roots, and Energy Correlators in $\mathcal{N}=4$ SYM}",
    eprint = "2608.03717",
    archivePrefix = "arXiv",
    primaryClass = "hep-th",
    month = "8",
    year = "2026"
}

@article{Hollering:2026rlv,
    author = "Hollering, Benjamin and Mazzucchelli, Elia and Parisi, Matteo and Sturmfels, Bernd",
    title = "{Positivity and cluster structures in Landau analysis}",
    eprint = "2603.25493",
    archivePrefix = "arXiv",
    primaryClass = "hep-th",
    doi = "10.1103/cgg7-wyg7",
    journal = "Phys. Rev. D",
    volume = "114",
    number = "6",
    pages = "066014",
    year = "2026"
}

@article{He:2020BinaryGeometry,
  author = {He, Song and Li, Zhenjie and Raman, Prashanth and Zhang, Chi},
  title = {{Stringy canonical forms and binary geometries from associahedra, cyclohedra and generalized permutohedra}},
  eprint = {2005.07395},
  archiveprefix = {arXiv},
  primaryclass = {hep-th},
  doi = {10.1007/JHEP10(2020)054},
  journal = {JHEP},
  volume = {10},
  pages = {054},
  year = {2020},
}

@article{Capuano:2026GCA,
  author = "Capuano, Mattia and Ferro, Livia and Lukowski, Tomasz and Palazio, Alessandro and Zhang, Yao-Qi",
  title = {{Generalised Cluster Adjacency for Cosmology}},
  eprint = {2603.09965},
  archiveprefix = {arXiv},
  primaryclass = {hep-th},
  year = {2026},
  month = {11},
  doi = "10.1007/JHEP11(2026)010",
  journal = "JHEP",
  volume = "11",
  pages = "010",
}

@article{Dixon:2023kop,
    author = "Dixon, Lance J. and Liu, Yu-Ting",
    title = "{An eight loop amplitude via antipodal duality}",
    eprint = "2308.08199",
    archivePrefix = "arXiv",
    primaryClass = "hep-th",
    reportNumber = "SLAC-PUB-17693",
    doi = "10.1007/JHEP09(2023)098",
    journal = "JHEP",
    volume = "09",
    pages = "098",
    year = "2023"
}

@article{He:2025tyv,
    author = "He, Song and Jiang, Xuhang and Li, Xiang and Liu, Jiahao",
    title = "{Heptagon Symbols at Five Loops and All-Loop Sequences}",
    eprint = "2511.09669",
    archivePrefix = "arXiv",
    primaryClass = "hep-th",
    month = "11",
    year = "2025"
}

@article{ward2021masseyproductsgraphhomology,
      title={Massey products for graph homology}, 
      author={Benjamin C. Ward},
      year={2021},
      eprint={1903.12055},
      archivePrefix={arXiv},
      primaryClass={math.AT},
      url={https://arxiv.org/abs/1903.12055}, 
}

@article{Capuano:2025ehm,
  author = "Capuano, Mattia and Ferro, Livia and Lukowski, Tomasz and Palazio, Alessandro",
  title = {{Canonical Differential Equations for Cosmology from Positive Geometries}},
  eprint = {2505.14609},
  archiveprefix = {arXiv},
  primaryclass = {hep-th},
  year = {2025},
  month = "5",
}

@article{Carr:2004GA,
  author = {Carr, Michael and Devadoss, Satyan L.},
  title = {{Coxeter Complexes and Graph-Associahedra}},
  journal = {Topology Appl.},
  volume = {153},
  pages = {2155--2168},
  year = {2006},
  doi = {10.1016/j.topol.2005.08.010},
  eprint = {math/0407229},
  archiveprefix = {arXiv},
  number = {12},
  issn = {0166-8641},
  url = {https://www.sciencedirect.com/science/article/pii/S016686410500249X},
}

@article{Lam:2012LinearLP,
  author = {Lam, Thomas and Pylyavskyy, Pavlo},
  title = {{Linear Laurent Phenomenon Algebras}},
  journal = {Int. Math. Res. Not.},
  volume = {2016},
  number = {10},
  pages = {3163--3203},
  year = {2016},
  doi = {10.1093/imrn/rnv237},
  eprint = {1206.2612},
  archiveprefix = {arXiv},
  primaryclass = {math.RT},
}

@article{Drummond:2017ssj,
  archiveprefix = {arXiv},
  author = {Drummond, James and Foster, Jack and G{\"u}rdo{\u{g}}an, {\"O}mer},
  doi = {10.1103/PhysRevLett.120.161601},
  eprint = {1710.10953},
  journal = {Phys. Rev. Lett.},
  number = {16},
  pages = {161601},
  primaryclass = {hep-th},
  slaccitation = {%%CITATION = ARXIV:1710.10953;%%},
  title = {{Cluster Adjacency Properties of Scattering Amplitudes in $N=4$ Supersymmetric Yang-Mills Theory}},
  volume = {120},
  year = {2018},
}

@article{Dixon:2016nkn,
  archiveprefix = {arXiv},
  author = {Dixon, Lance J. and Drummond, James and Harrington, Thomas and McLeod, Andrew J. and Papathanasiou, Georgios and Spradlin, Marcus},
  doi = {10.1007/JHEP02(2017)137},
  eprint = {1612.08976},
  journal = {JHEP},
  pages = {137},
  primaryclass = {hep-th},
  slaccitation = {%%CITATION = ARXIV:1612.08976;%%},
  title = {{Heptagons from the Steinmann Cluster Bootstrap}},
  volume = {02},
  year = {2017},
}

@article{Chen:2024gkj,
    author = "Chen, Gang and Rodina, Laurentiu and Wen, Congkao",
    title = "{Kinematic Hopf algebra and Bern-Carrasco-Johansson numerators at finite {\ensuremath{\alpha}}'}",
    eprint = "2403.04614",
    archivePrefix = "arXiv",
    primaryClass = "hep-th",
    reportNumber = "QMUL-PH-24-04",
    doi = "10.1103/PhysRevD.110.L041902",
    journal = "Phys. Rev. D",
    volume = "110",
    number = "4",
    pages = "L041902",
    year = "2024"
}

@article{Chen:2023ekh,
    author = "Chen, Gang and Rodina, Laurentiu and Wen, Congkao",
    title = "{Kinematic Hopf algebra for amplitudes from higher-derivative operators}",
    eprint = "2310.11943",
    archivePrefix = "arXiv",
    primaryClass = "hep-th",
    reportNumber = "QMUL-PH-23-22",
    doi = "10.1007/JHEP02(2024)096",
    journal = "JHEP",
    volume = "02",
    pages = "096",
    year = "2024"
}

@article{Chen:2022nei,
    author = "Chen, Gang and Lin, Guanda and Wen, Congkao",
    title = "{Kinematic Hopf algebra for amplitudes and form factors}",
    eprint = "2208.05519",
    archivePrefix = "arXiv",
    primaryClass = "hep-th",
    reportNumber = "QMUL-PH-22-22",
    doi = "10.1103/PhysRevD.107.L081701",
    journal = "Phys. Rev. D",
    volume = "107",
    number = "8",
    pages = "L081701",
    year = "2023"
}

@article{Brandhuber:2022enp,
    author = "Brandhuber, Andreas and Brown, Graham R. and Chen, Gang and Gowdy, Joshua and Travaglini, Gabriele and Wen, Congkao",
    title = "{Amplitudes, Hopf algebras and the colour-kinematics duality}",
    eprint = "2208.05886",
    archivePrefix = "arXiv",
    primaryClass = "hep-th",
    reportNumber = "QMUL-PH-22-18, SAGEX-22-27",
    doi = "10.1007/JHEP12(2022)101",
    journal = "JHEP",
    volume = "12",
    pages = "101",
    year = "2022"
}

@article{Brandhuber:2021bsf,
    author = "Brandhuber, Andreas and Chen, Gang and Johansson, Henrik and Travaglini, Gabriele and Wen, Congkao",
    title = "{Kinematic Hopf Algebra for Bern-Carrasco-Johansson Numerators in Heavy-Mass Effective Field Theory and Yang-Mills Theory}",
    eprint = "2111.15649",
    archivePrefix = "arXiv",
    primaryClass = "hep-th",
    reportNumber = "NORDITA 2021-091, QMUL-PH-21-45, SAGEX-21-34, UUITP-60/21",
    doi = "10.1103/PhysRevLett.128.121601",
    journal = "Phys. Rev. Lett.",
    volume = "128",
    number = "12",
    pages = "121601",
    year = "2022"
}

@article{Golden:2013xva,
  archiveprefix = {arXiv},
  author = {Golden, John and Goncharov, Alexander B. and Spradlin, Marcus and Vergu, Cristian and Volovich, Anastasia},
  doi = {10.1007/JHEP01(2014)091},
  eprint = {1305.1617},
  journal = {JHEP},
  pages = {091},
  primaryclass = {hep-th},
  slaccitation = {%%CITATION = ARXIV:1305.1617;%%},
  title = {{Motivic Amplitudes and Cluster Coordinates}},
  volume = "01",
  year = {2014},
}

@article{Postnikov2009permutohedra,
  archiveprefix = {arXiv},
  author = {Postnikov, Alexander},
  doi = {10.1093/imrn/rnn153},
  eprint = {math/0507163},
  primaryclass = {math.CO},
  journal = {International Mathematics Research Notices},
  number = {6},
  pages = {1026--1106},
  publisher = {Oxford University Press},
  title = {{Permutohedra, Associahedra, and Beyond}},
  volume = {2009},
  year = {2009},
}

@article{Even-Zohar:2024nvw,
    author = "Even-Zohar, Chaim and Lakrec, Tsviqa and Parisi, Matteo and Sherman-Bennett, Melissa and Tessler, Ran and Williams, Lauren",
    title = "{A cluster of results on amplituhedron tiles}",
    eprint = "2402.15568",
    archivePrefix = "arXiv",
    primaryClass = "math.CO",
    doi = "10.1007/s11005-024-01854-4",
    journal = "Lett. Math. Phys.",
    volume = "114",
    number = "5",
    pages = "111",
    year = "2024"
}

@article{Even-Zohar:2025ngd,
    author = "Even-Zohar, Chaim and Parisi, Matteo and Sherman-Bennett, Melissa and Tessler, Ran and Williams, Lauren",
    title = "{Plabic tangles and cluster promotion maps}",
    eprint = "2508.02891",
    archivePrefix = "arXiv",
    primaryClass = "math.CO",
    doi = "10.1016/j.jalgebra.2026.01.027",
    journal = "J. Algebra",
    volume = "695",
    pages = "14--102",
    year = "2026"
}

@article{Dixon:2011pw,
  archiveprefix = {arXiv},
  author = {Dixon, Lance J. and Drummond, James M. and Henn, Johannes M.},
  doi = {10.1007/JHEP11(2011)023},
  eprint = {1108.4461},
  journal = {JHEP},
  pages = {023},
  primaryclass = {hep-th},
  reportnumber = {SLAC-PUB-14528, CERN-PH-TH-2011-189, LAPTH-029-11, HU-EP-11-38, NSF-KITP-11-176},
  slaccitation = {%%CITATION = ARXIV:1108.4461;%%},
  title = {{Bootstrapping the Three-Loop Hexagon}},
  volume = {1111},
  year = {2011},
}

@article{FZ,
  archiveprefix = {arXiv},
  author = {Fomin, Sergey and Zelevinsky, Andrei},
  eprint = {math/0104151},
  journal = {J. Amer. Math. Soc.},
  number = {2},
  pages = {497-529},
  title = {{Cluster Algebras. I. Foundations}},
  volume = {15},
  year = {2002},
  url = {https://doi.org/10.1090/s0894-0347-01-00385-x},
  doi = {10.1090/s0894-0347-01-00385-x},
}

@article{T,
  archiveprefix = {arXiv},
  author = {Thurston, D.},
  eprint = {math/0405482},
  title = {{From Dominoes to Hexagons}},
  year = {2004},
}

@incollection{K,
  address = {Providence, RI},
  author = {Kenyon, R.},
  booktitle = {Statistical Mechanics},
  pages = {191-230},
  publisher = {Amer. Math. Soc.},
  series = {IAS/Park City Math. Ser.},
  title = {{Lectures on Dimers}},
  year = {2009},
}

@article{Goncharov:2010jf,
  archiveprefix = {arXiv},
  author = {Goncharov, Alexander B. and Spradlin, Marcus and Vergu, C. and Volovich, Anastasia},
  doi = {10.1103/PhysRevLett.105.151605},
  eprint = {1006.5703},
  journal = {Phys. Rev. Lett.},
  pages = {151605},
  primaryclass = {hep-th},
  reportnumber = {BROWN-HET-1602},
  title = {{Classical Polylogarithms for Amplitudes and Wilson Loops}},
  volume = {105},
  year = {2010},
}

@article{Arkani-Hamed:2017fdk,
  archiveprefix = {arXiv},
  author = {Arkani-Hamed, Nima and Benincasa, Paolo and Postnikov, Alexander},
  eprint = {1709.02813},
  month = {9},
  primaryclass = {hep-th},
  title = {{Cosmological Polytopes and the Wavefunction of the Universe}},
  year = {2017},
}

@article{Ferro:2026rrf,
  author = "Ferro, Livia and Lukowski, Tomasz and Paranjape, Shruti and Ren, Lecheng and Spradlin, Marcus and Volovich, Anastasia and Weng, He-Chen and Zhang, Yao-Qi",
  title = "{de Sitter Wavefunction from Quadrangular Polylogarithms: Polygon Graphs}",
  eprint = "2610.06772",
  archiveprefix = "arXiv",
  primaryclass = "hep-th",
  month = "10",
  year = "2026",
}

@article{Albayrak:2026auu,
    author = "Albayrak, Soner and Kharel, Savan",
    title = "{Cosmological Correlators from Scattering Amplitudes: A Review}",
    eprint = "2609.19252",
    archivePrefix = "arXiv",
    primaryClass = "hep-th",
    month = "9",
    year = "2026"
}

@article{Fomin_2003,
  author = {Fomin, Sergey and Zelevinsky, Andrei},
  title = {Cluster algebras {II}: Finite type classification},
  eprint = {math/0208229},
  archivePrefix = {arXiv},
  journal = {Invent. Math.},
  volume = {154},
  number = {1},
  pages = {63--121},
  year = {2003},
  doi = {10.1007/s00222-003-0302-y},
}

@article{Ferro:2026oph,
  author = "Ferro, Livia and Lukowski, Tomasz and Ren, Lecheng and Spradlin, Marcus and Volovich, Anastasia and Weng, He-Chen and Zhang, Yao-Qi",
  title = "{de Sitter Wavefunction from Quadrangular Polylogarithms: Chain Graphs}",
  eprint = "2605.06542",
  archiveprefix = "arXiv",
  primaryclass = "hep-th",
  month = "5",
  year = "2026",
}

@article{matveiakin2022cluster,
  title = {Cluster Polylogarithms {I}: Quadrangular Polylogarithms},
  author = {Matveiakin, Andrei and Rudenko, Daniil},
  archiveprefix = "arXiv",
  eprint = "2208.01564",
  year = {2022},
}

@article{Mazloumi:2025pmx,
  author = "Mazloumi, Pouria and Xu, Xiaofeng",
  title = "{Cluster algebras for cosmological correlators}",
  eprint = "2512.14854",
  archiveprefix = "arXiv",
  primaryclass = "hep-th",
  reportnumber = "MITP-25-081",
  month = "12",
  year = "2025",
}

@article{Capuano:2025myy,
  author = "Capuano, Mattia and Ferro, Livia and Lukowski, Tomasz and Palazio, Alessandro",
  title = "{Cosmology meets cluster algebra}",
  eprint = "2512.14859",
  archiveprefix = "arXiv",
  primaryclass = "hep-th",
  month = "12",
  year = "2025",
}

@article{rudenko2023goncharov,
  title = {On the Goncharov depth conjecture and a formula for volumes of orthoschemes},
  author = {Rudenko, Daniil},
  journal = {Journal of the American Mathematical Society},
  volume = {36},
  number = {4},
  pages = {1003--1060},
  year = {2023},
  archiveprefix = "arXiv",
  eprint = "2012.05599",
}

@article{He:2024olr,
  author = "He, Song and Jiang, Xuhang and Liu, Jiahao and Yang, Qinglin and Zhang, Yao-Qi",
  title = "{Differential equations and recursive solutions for cosmological amplitudes}",
  eprint = "2407.17715",
  archiveprefix = "arXiv",
  primaryclass = "hep-th",
  doi = "10.1007/JHEP01(2025)001",
  journal = "JHEP",
  volume = "01",
  pages = "001",
  year = "2025",
}

@article{Arkani-Hamed:2023bsv,
    author = "Arkani-Hamed, Nima and Baumann, Daniel and Hillman, Aaron and Joyce, Austin and Lee, Hayden and Pimentel, Guilherme L.",
    title = "{Kinematic Flow and the Emergence of Time}",
    eprint = "2312.05300",
    archivePrefix = "arXiv",
    primaryClass = "hep-th",
    doi = "10.1103/dsjm-tckw",
    journal = "Phys. Rev. Lett.",
    volume = "135",
    number = "3",
    pages = "031602",
    year = "2025"
}

@article{Ardila-Mantilla:2026cbo,
    author = "Ardila{\nobreakdash-}Mantilla, Federico and Arkani{\nobreakdash-}Hamed, Nima and Figueiredo, Carolina and Vaz{\~a}o, Francisco",
    title = "{Combinatorics of the Cosmohedron}",
    eprint = "2603.03425",
    archivePrefix = "arXiv",
    primaryClass = "math.CO",
    month = "3",
    year = "2026"
}

@article{Carrolo:2026qpu,
    author = "Carr{\^o}lo, S{\'e}rgio and Chicherin, Dmitry and Henn, Johannes and Yang, Qinglin and Zhang, Yang",
    title = "{QCD scattering amplitudes and prescriptive unitarity}",
    eprint = "2602.02783",
    archivePrefix = "arXiv",
    primaryClass = "hep-th",
    reportNumber = "LAPTH-005/26, MPP-2026-2, USTC-ICTS/PCFT-26-09",
    doi = "10.1007/JHEP08(2026)100",
    journal = "JHEP",
    volume = "08",
    pages = "100",
    year = "2026"
}

@article{Carrolo:2025agz,
    author = "Carr{\^o}lo, S{\'e}rgio and Chicherin, Dmitry and Henn, Johannes and Yang, Qinglin and Zhang, Yang",
    title = "{Bootstrapping Six-Gluon QCD Amplitudes}",
    eprint = "2510.20565",
    archivePrefix = "arXiv",
    primaryClass = "hep-th",
    reportNumber = "LAPTH-035/25, MPP-2025-196, USTC-ICTS/PCFT-25-48",
    doi = "10.1103/k237-8ccq",
    journal = "Phys. Rev. Lett.",
    volume = "136",
    number = "18",
    pages = "181602",
    year = "2026"
}

@article{glew2026cyclepoppingpositivitylinear,
      title={Cycle popping and positivity in linear Laurent phenomenon algebras}, 
      author={Ross Glew and Pavlo Pylyavskyy},
      year={2026},
      eprint={2611.31443},
      archivePrefix={arXiv},
      primaryClass={math.CO},
      url={https://arxiv.org/abs/2611.31443}, 
}

@article{williams2026signedseedsggradingscluster,
      title={Signed seeds and G-gradings on cluster algebras}, 
      author={Lauren Williams and Alan Yan},
      year={2026},
      eprint={2610.03612},
      archivePrefix={arXiv},
      primaryClass={math.CO},
      url={https://arxiv.org/abs/2610.03612}, 
}

@article{McLeod:2026egr,
    author = "McLeod, Andrew J. and Pokraka, Andrzej and Ren, Lecheng",
    title = "{An Exact Formula for Near-de Sitter Wavefunction Symbols}",
    eprint = "2612.00489",
    archivePrefix = "arXiv",
    primaryClass = "hep-th",
    reportNumber = "QMUL-PH-26-43",
    month = "11",
    year = "2026"
}

@article{Cao:2022vou,
    author = "Cao, Qu and Dong, Jin and He, Song and Zhang, Yao-Qi",
    title = "{Covariant color-kinematics duality, Hopf algebras, and permutohedra}",
    eprint = "2211.05404",
    archivePrefix = "arXiv",
    primaryClass = "hep-th",
    doi = "10.1103/PhysRevD.107.026022",
    journal = "Phys. Rev. D",
    volume = "107",
    number = "2",
    pages = "026022",
    year = "2023"
}

@article{Larkin:2026ayy,
    author = "Larkin, Craig and McLeod, Andrew J. and Pokraka, Andrzej and Ren, Lecheng",
    title = "{Direct-to-Symbol Integration from Landau Analysis}",
    eprint = "2609.15952",
    archivePrefix = "arXiv",
    primaryClass = "hep-th",
    reportNumber = "QMUL-PH-26-34",
    month = "9",
    year = "2026"
}

@article{McLeod:2026kpo,
    author = "McLeod, Andrew J. and Pokraka, Andrzej and Ren, Lecheng",
    title = "{A Graphical Coaction for FRW Integrals from Partial/Relative Twisted (Co)homology}",
    eprint = "2606.13627",
    archivePrefix = "arXiv",
    primaryClass = "hep-th",
    reportNumber = "QMUL-PH-26-22",
    month = "6",
    year = "2026"
}

@article{Chowdhury:2026dwm,
    author = "Chowdhury, Chandramouli and He, Song and Su, Yong-Xiang and Yang, Dongyu",
    title = "{On the simplicity of de Sitter correlators}",
    eprint = "2604.26421",
    archivePrefix = "arXiv",
    primaryClass = "hep-th",
    doi = "10.1007/JHEP08(2026)205",
    journal = "JHEP",
    volume = "08",
    pages = "205",
    year = "2026"
}

@article{Baumann:2026atn,
    author = "Baumann, Daniel and Joyce, Austin and Lee, Hayden and Salehi Vaziri, Kamran",
    title = "{Differential Equations for Massive Correlators}",
    eprint = "2604.08658",
    archivePrefix = "arXiv",
    primaryClass = "hep-th",
    month = "4",
    year = "2026"
}

@article{McLeod:2026jpz,
    author = "McLeod, Andrew and Pokraka, Andrzej and Ren, Lecheng",
    title = "{A Graphical Coaction for FRW Wavefunction Coefficients}",
    eprint = "2603.25703",
    archivePrefix = "arXiv",
    primaryClass = "hep-th",
    month = "3",
    year = "2026"
}

@article{Baumann:2025qjx,
    author = "Baumann, Daniel and Goodhew, Harry and Joyce, Austin and Lee, Hayden and Pimentel, Guilherme L. and Westerdijk, Tom",
    title = "{Geometry of kinematic flow}",
    eprint = "2504.14890",
    archivePrefix = "arXiv",
    primaryClass = "hep-th",
    doi = "10.1007/JHEP05(2026)211",
    journal = "JHEP",
    volume = "05",
    pages = "211",
    year = "2026"
}

@article{De:2023xue,
    author = "De, Shounak and Pokraka, Andrzej",
    title = "{Cosmology meets cohomology}",
    eprint = "2308.03753",
    archivePrefix = "arXiv",
    primaryClass = "hep-th",
    doi = "10.1007/JHEP03(2024)156",
    journal = "JHEP",
    volume = "03",
    pages = "156",
    year = "2024"
}

@article{Benincasa:2020aoj,
    author = "Benincasa, Paolo and McLeod, Andrew J. and Vergu, Cristian",
    title = "{Steinmann Relations and the Wavefunction of the Universe}",
    eprint = "2009.03047",
    archivePrefix = "arXiv",
    primaryClass = "hep-th",
    doi = "10.1103/PhysRevD.102.125004",
    journal = "Phys. Rev. D",
    volume = "102",
    pages = "125004",
    year = "2020"
}

@article{Balduf:2023tls,
    author = "Balduf, Paul-Hermann and Cantwell, Amelia and Ebrahimi-Fard, Kurusch and Nabergall, Lukas and Olson-Harris, Nicholas and Yeats, Karen",
    title = "{Tubings, chord diagrams, and Dyson{\textendash}Schwinger equations}",
    eprint = "2302.02019",
    archivePrefix = "arXiv",
    primaryClass = "math.CO",
    doi = "10.1112/jlms.70006",
    journal = "J. Lond. Math. Soc.",
    volume = "110",
    number = "5",
    pages = "e70006",
    year = "2024"
}

@article{MANNEVILLE201736,
title = {Compatibility fans for graphical nested complexes},
journal = {Journal of Combinatorial Theory, Series A},
volume = {150},
pages = {36-107},
year = {2017},
issn = {0097-3165},
doi = {https://doi.org/10.1016/j.jcta.2017.02.004},
url = {https://www.sciencedirect.com/science/article/pii/S009731651730016X},
author = {Thibault Manneville and Vincent Pilaud}
}

@article{Glew:2025ugf,
    author = "Glew, Ross",
    title = "{Wavefunction coefficients from amplitubes}",
    eprint = "2503.13596",
    archivePrefix = "arXiv",
    primaryClass = "hep-th",
    doi = "10.1007/JHEP07(2025)064",
    journal = "JHEP",
    volume = "07",
    pages = "064",
    year = "2025"
}

@article{Glazer:2026whh,
    author = "Glazer, Daniel and Joyce, Austin",
    title = "{Cosmology, Cluster Algebras, and $\boldsymbol{u}$}",
    eprint = "2609.05606",
    archivePrefix = "arXiv",
    primaryClass = "hep-th",
    month = "9",
    year = "2026"
}

@article{Hillman:2019wgh,
    author = "Hillman, Aaron",
    title = "{Symbol Recursion for the dS Wave Function}",
    eprint = "1912.09450",
    archivePrefix = "arXiv",
    primaryClass = "hep-th",
    month = "12",
    year = "2019"
}

@article{Paranjape:2026htn,
  author = "Paranjape, Shruti and Skowronek, Marcos and Spradlin, Marcus and Volovich, Anastasia and Weng, He-Chen",
  title = "{Cluster Bootstrap for Cosmological Correlators}",
  eprint = "2603.08670",
  archiveprefix = "arXiv",
  primaryclass = "hep-th",
  month = "3",
  year = "2026",
}

@article{Arkani-Hamed:2023kig,
  author = "Arkani-Hamed, Nima and Baumann, Daniel and Hillman, Aaron and Joyce, Austin and Lee, Hayden and Pimentel, Guilherme L.",
  title = "{Differential equations for cosmological correlators}",
  eprint = "2312.05303",
  archiveprefix = "arXiv",
  primaryclass = "hep-th",
  doi = "10.1007/JHEP09(2025)009",
  journal = "JHEP",
  volume = "09",
  pages = "009",
  year = "2025",
}

@article{Drummond:2018dfd,
  author = {Drummond, James and Foster, Jack and G{\"u}rdo{\u{g}}an, {\"O}mer},
  title = "{Cluster adjacency beyond MHV}",
  eprint = "1810.08149",
  archiveprefix = "arXiv",
  primaryclass = "hep-th",
  doi = "10.1007/JHEP03(2019)086",
  journal = "JHEP",
  volume = "03",
  pages = "086",
  year = "2019",
}

@article{Baumann:2024mvm,
  author = "Baumann, Daniel and Goodhew, Harry and Lee, Hayden",
  title = "{Kinematic flow for cosmological loop integrands}",
  eprint = "2410.17994",
  archiveprefix = "arXiv",
  primaryclass = "hep-th",
  doi = "10.1007/JHEP07(2025)131",
  journal = "JHEP",
  volume = "07",
  pages = "131",
  year = "2025",
}

@article{Caron-Huot:2020bkp,
    author = {Caron-Huot, Simon and Dixon, Lance J. and Drummond, James M. and Dulat, Falko and Foster, Jack and G{\"u}rdo{\u{g}}an, {\"O}mer and von Hippel, Matt and McLeod, Andrew J. and Papathanasiou, Georgios},
    title = "{The Steinmann Cluster Bootstrap for $N$ = 4 Super Yang-Mills Amplitudes}",
    eprint = "2005.06735",
    archivePrefix = "arXiv",
    primaryClass = "hep-th",
    reportNumber = "DESY-20-087",
    doi = "10.22323/1.376.0003",
    journal = "PoS",
    volume = "CORFU2019",
    pages = "003",
    year = "2020"
}

@article{Arkani-Hamed:2024jbp,
    author = "Arkani-Hamed, Nima and Figueiredo, Carolina and Vaz{\~a}o, Francisco",
    title = "{Cosmohedra}",
    eprint = "2412.19881",
    archivePrefix = "arXiv",
    primaryClass = "hep-th",
    doi = "10.1007/JHEP11(2025)029",
    journal = "JHEP",
    volume = "11",
    pages = "029",
    year = "2025"
}

@article{Glew:2025otn,
    author = "Glew, Ross and Lukowski, Tomasz",
    title = "{Amplitubes: graph cosmohedra}",
    eprint = "2502.17564",
    archivePrefix = "arXiv",
    primaryClass = "hep-th",
    doi = "10.1007/JHEP09(2025)074",
    journal = "JHEP",
    volume = "09",
    pages = "074",
    year = "2025"
}

@article{De:2024zic,
    author = "De, Shounak and Pokraka, Andrzej",
    title = "{A physical basis for cosmological correlators from cuts}",
    eprint = "2411.09695",
    archivePrefix = "arXiv",
    primaryClass = "hep-th",
    doi = "10.1007/JHEP03(2025)040",
    journal = "JHEP",
    volume = "03",
    pages = "040",
    year = "2025"
}

@article{Lam:2012LP,
  author = {Lam, Thomas and Pylyavskyy, Pavlo},
  title = {{Laurent phenomenon algebras}},
  eprint = {1206.2611},
  archivePrefix = {arXiv},
  primaryClass = {math.RT},
  journal = {Cambridge Journal of Mathematics},
  volume = {4},
  number = {1},
  pages = {121--162},
  year = {2016}
}

@article{Steinmann:1960soa,
  author  = "Steinmann, O",
  title   = "Uber den Zusammenhang zwischen den Wightmanfunktionen und den retardierten Kommutatoren",
  journal = "Helv. Physica Acta",
  year    = 1960,
  volume  = "33",
  pages  = "257--"
}

@article{Steinmann:1960sob,
  author  = "Steinmann, O",
  title   = "Wightman-Funktionen und retardierten Kommutatoren. II",
  journal = "Helv. Physica Acta",
  year    = 1960,
  volume  = "33",
  number  = "347",
  pages   = "347--"
}

@article{Caron-Huot:2019bsq,
    author = "Caron-Huot, Simon and Dixon, Lance J. and Dulat, Falko and Von Hippel, Matt and McLeod, Andrew J. and Papathanasiou, Georgios",
    title = "{The Cosmic Galois Group and Extended Steinmann Relations for Planar $\mathcal{N} = 4$ SYM Amplitudes}",
    eprint = "1906.07116",
    archivePrefix = "arXiv",
    primaryClass = "hep-th",
    reportNumber = "DESY 19-062, DESY-19-062, HU-EP-19/05, SLAC--PUB--17414",
    doi = "10.1007/JHEP09(2019)061",
    journal = "JHEP",
    volume = "09",
    pages = "061",
    year = "2019"
}

@article{Yang:2022gko,
  author = "Yang, Qinglin",
  title = "{Schubert problems, positivity and symbol letters}",
  eprint = "2203.16112",
  archiveprefix = "arXiv",
  primaryclass = "hep-th",
  doi = "10.1007/JHEP08(2022)168",
  journal = "JHEP",
  volume = "08",
  pages = "168",
  year = "2022",
}
